\documentclass[10pt,oneside,a4paper]{article}
\usepackage{graphicx} 
\usepackage[left=2.5cm,
right=2.5cm,
top=3cm,
bottom=3cm]{geometry}
\usepackage{amsmath}
\usepackage{mathtools}
\usepackage{amssymb}
\usepackage{esvect}
\usepackage{hyperref}
\hypersetup{
	citecolor=purple,
	colorlinks=true,
	linkcolor=blue,
	urlcolor=cyan}
\usepackage{cancel}
\usepackage[english]{babel}
\usepackage[autostyle, english = american]{csquotes}
\MakeOuterQuote{"}
\usepackage{amsthm}
\newtheorem{theorem}{Theorem}[section]

\newtheorem{remark}{Remark}[section]
\newtheorem{lemma}{Lemma}[section]
\newtheorem{proposition}{Proposition}[section]
\newtheorem{corollary}{Corollary}[section]

\newtheoremstyle{named}{}{}{\itshape}{}{\bfseries}{.}{.5em}{\thmnote{#3's }#1}
\theoremstyle{named}

\newtheorem*{maintheorem}{Main Theorem}
\usepackage{gensymb}

\usepackage[affil-it]{authblk}

\usepackage{tikz}
\usetikzlibrary{patterns}
\usepackage{mathrsfs} 
\usepackage{xfp}
\usepackage{float}
\usepackage{pgfplots}
\usetikzlibrary{arrows.meta,bending, calc, positioning}
\usetikzlibrary{decorations.markings,decorations.pathmorphing}
\usetikzlibrary{fillbetween}

\usepackage[outline]{contour} 
\usetikzlibrary{angles,quotes} 
\usetikzlibrary{intersections,through,backgrounds}

\usepackage{euscript}

\usepackage{bbold}
\DeclareMathAlphabet{\pazocal}{OMS}{zplm}{m}{n}

\newcommand{\hirami}{\text{\usefont{U}{min}{m}{n}\symbol{'077}}}
\DeclareFontFamily{U}{min}{}
\DeclareFontShape{U}{min}{m}{n}{<-> dmjhira}{}

\usepackage{dsfont}

\usepackage{empheq}

\usepackage{comment}

\usepackage{enumerate}

\usepackage{import}

\usepackage{slashed}

\usepackage{relsize}

\newcommand{\dn}{\mathfrak{D}_{\mathcal{N}}}
\newcommand{\sg}{\slashed{ g}}
\newcommand{\vol}{\slashed{\varepsilon}}
\newcommand{\grad}{\mathrel{\slashed{\nabla}}}
\newcommand{\di}{\mathrel{\slashed{\textup{div}}}}
\newcommand{\rot}{\mathrel{\slashed{\textup{curl}}}}

\newcommand{\ab}{\mathrel{\underline{\alpha}}}
\newcommand{\UL}{\underline{L}}
\newcommand{\cs}{\mathrel{\chi_{\square}}}
\newcommand{\ch}{\mathrel{\hat{\chi}}}
\newcommand{\cbs}{\mathrel{\underline{\chi}_{\square}}}
\newcommand{\cbh}{\mathrel{\underline{\hat{\chi}}}}
\newcommand{\tc}{\mathrel{\textup{tr}\chi}}
\newcommand{\tcb}{\mathrel{\textup{tr}\underline{\chi}}}
\newcommand{\eb}{\mathrel{\underline{\eta}}}

\newcommand{\nal}{\mathrel{\grad_{L}}}
\newcommand{\nalb}{\mathrel{\grad_{\UL}}}
\newcommand{\nat}{\mathrel{\grad_{3}}}
\newcommand{\naq}{\mathrel{\grad_{4}}}

\newcommand{\wo}{\mathlarger{\Box}_{\mathsmaller{\dn}}}

\title{The Maxwell equations on Myers--Perry spacetimes:\\The Schwarzschild--Tangherlini case}
\author{Pierfrancesco Martini}

\affil{\small Gran Sasso Science Institute, Viale Francesco Crispi 7, L'Aquila (AQ), 67100, Italy}

\date{\today}

\DeclareUnicodeCharacter{2009}{\,} 

\begin{document}
	
	\maketitle

	\begin{abstract}
		The present work initiates a series of papers proving uniform boundedness and decay of solutions to the Maxwell equations on $(4+1)$-dimensional Myers--Perry black hole exteriors. 
		
		In this first work of the series, we derive the Maxwell equations on Myers--Perry spacetimes, whose geometry is characterised by their mass $\mu$ and rotational parameters $a,b$. The equations are formulated for components of the Maxwell tensor relative to the algebraically special frame of the Myers--Perry metric, with the unknowns treated as tensorial quantities associated with a non-integrable horizontal distribution. Contrary to Kerr spacetimes, on which the extremal Maxwell components decouple into Teukolsky equations, none of the Maxwell components is known to decouple from the rest of the system. The analytical difficulties originating from the lack of decoupling are the main novelty of the problem and will be addressed in the sequel of the series. As a primer, in this work we specialise the derived system of equations to the Schwarzschild--Tangherlini ($a=b=0$) case and prove uniform boundedness and decay of solutions. While the decoupling of the extremal Maxwell components already fails in this case, the middle Maxwell components decouple into wave-like equations and can be analysed independently from the rest of the system.

	\end{abstract}
	
	\tableofcontents

	\section{Introduction}\label{Sec.Introduction}
	
	The $(4+1)$-dimensional Myers--Perry spacetimes form a three-parameter family of stationary, bi-axially symmetric, asymptotically flat black hole solutions to the vacuum Einstein equations
	\begin{equation} \label{EVE}
		\text{Ric}(g)=0
	\end{equation}
	in $(4+1)$ dimensions, such solutions being completely characterized by their mass $\mu$ and rotational parameters $a$ and $b$ \cite{MP86}. For $a=b=0$, the Myers--Perry spacetimes reduce to the one-parameter family of $(4+1)$-dimensional Schwarzschild--Tangherlini spacetimes \cite{Tangherlini1963}, which are static and spherically symmetric solutions to \eqref{EVE}. The Myers--Perry spacetimes may be thought as the higher dimensional generalisation of Kerr spacetimes, with the Schwarzschild--Tangherlini spacetimes corresponding to higher dimensional Schwarzschild spacetimes. For an introduction to these solutions, the reader may refer to the reviews \cite{Horowitz:2012nnc, EmparanReall2008}.

	In this paper, we derive the source-free Maxwell equations
	\begin{align}\label{eq:MAXWELL}
		&d F = 0, & &\delta F = 0 
	\end{align}
	on the exterior region of fixed $(4+1)$-dimensional Myers--Perry spacetimes and prove uniform boundedness and decay of solutions to \eqref{eq:MAXWELL} in the Schwarzschild--Tangherlini ($a=b=0$) case. The analysis of the derived system of Maxwell equations in the Myers--Perry ($a\neq 0$ and/or $b\neq 0$) case will be addressed in future work.

	Beyond their intrinsic interest, the results presented in this work, as well as our approach to the problem, are motivated by the long-term goal of understanding the dynamics of Myers--Perry spacetimes under gravitational perturbations. In the subextremal range of parameters $a^2 + b^2 + 2|ab| <\mu$, the $(4+1)$-dimensional Myers--Perry exterior spacetimes are expected to be non-linearly stable as solutions to \eqref{EVE} \cite{Kunduri:2006qa, Murata:2008yx}.\footnote{We point out that Myers--Perry solutions also exist in number of dimensions higher than $4+1$, but with conjecturally very different dynamical properties.} While a mathematically rigorous approach to the nonlinear stability problem for higher dimensional rotating black holes remains, at the present time, out of reach, one may consider the stability analysis of linear hyperbolic (systems of) PDEs, like the Maxwell equations in this work, as simpler models to study. Linear models \cite{DafRodShlap14,Blue2008,AnderssonBlue2015,Pasqualotto2016,GR2025,DafHolRod19,Benomio:2022tpq,ABBM, HHV2025} have already proven successful in capturing the key conceptual difficulties of the much more mature Kerr stability problem, which has been the subject of major breakthroughs in recent years \cite{ScharzStab21,Klain23,Hintz2026,Szeftel2026}. We refer the reader to Section \ref{Subsec:Overview of the analysis} for a further elaboration on the contributions and insights coming from linear models.

	\subsection{The Maxwell equations on Myers--Perry spacetimes}\label{Subsec.The Maxwell  equations}

	In the first part of the paper, we derive the Maxwell equations on Myers--Perry spacetimes. To this end, we formulate the equations \eqref{eq:MAXWELL} as a first-order system of partial differential equations for components of the Faraday--Maxwell tensor $F$ relative to the (explicit) algebraically special null frame 
	\begin{equation}
		\mathcal{N}=(e_3,e_4,e_0,e_1,e_2)  
	\end{equation}
	of the Myers--Perry metric. The frame vectors $(e_3,e_4)$ are null and generate the principal null directions of Myers--Perry spacetimes, whereas the frame vectors $(e_0,e_1,e_2)$ are spacelike and form a local basis of the $3$-dimensional non-integrable horizontal distribution $\mathfrak{D}_{\mathcal{N}}=\left\langle e_3,e_4\right\rangle^{\perp}$. The unknowns of the system of equations are the quantities\footnote{We use the Latin letters $A,\, B,\, ...$ to denote horizontal frame indices (i.e. running from $0$ to $2$). We denote by $\cancel{\varepsilon}$ the induced volume form over the horizontal distribution $\mathfrak{D}_{\mathcal{N}}$ (see Section \ref{Subsec.Preliminaries} for more details).}
	\begin{align*}
		&\alpha_A \coloneqq  F(e_A,e_4) ,     &      &\underline{\alpha}_A \coloneqq  F(e_A,e_3),   &    &\Sigma_A \coloneqq \frac{1}{2}\vol_{A}^{\;\; BC}F(e_B,e_C) , &  &\rho \coloneqq \frac{1}{2} F(e_3,e_4)
	\end{align*} defined as $1$-forms over $\mathfrak{D}_{\mathcal{N}}$ and, in the case of $\rho$, as a scalar function. We refer to $\alpha, \,\ab$ as the \emph{extremal Maxwell components} and to $\Sigma$ and $\rho$ as the \emph{middle Maxwell components}. The resulting system of equations is coupled and, by only taking into account the top-order terms for each of the unknowns appearing in the equations, it takes the schematic form
	\begin{align}
		\grad_3\alpha  &= \grad\Sigma + \grad\rho  + \boxed{\Gamma \cdot \underline{\alpha}},  & \grad_4\underline{\alpha}  &= \grad\Sigma + \grad\rho + \boxed{\Gamma \cdot \alpha} ,
		\label{intro_transp_eqn_first} \\
		\grad_4\Sigma  &= \grad\alpha + \Gamma \cdot \rho ,  &
		\grad_4\rho  &= \grad\alpha + \Gamma \cdot  \Sigma,  \label{intro_transp_eqn_mid}\\
		\grad_3\Sigma  &= \grad\underline{\alpha} + \Gamma \cdot \rho ,  &
		\grad_3\rho  &= \grad\underline{\alpha} + \Gamma \cdot  \Sigma , \label{intro_transp_eqn_last}
	\end{align}
	where $\grad$ is the induced connection over $\dn$ (see Section \ref{Subsec.Preliminaries} for more details), and $\Gamma$ denotes connection coefficients of the background Myers--Perry metric. The system is augmented with an additional equation of the form
	\begin{equation} \label{intro_additional_Maxwell_eqn}
		\grad\Sigma = \Gamma \cdot (\alpha + \underline{\alpha}) \, .
	\end{equation}
	We view the equations \eqref{intro_transp_eqn_first}--\eqref{intro_transp_eqn_last} as a system of transport equations along the null directions, whereas equation \eqref{intro_additional_Maxwell_eqn} is intrinsic to the horizontal distribution $\mathfrak{D}_{\mathcal{N}}$. See Section \ref{Sec.The Maxwell equations on a general $(4+1)$-dimensional spacetime} for the complete form of the system of equations. We remark that the non-integrability of the horizontal distribution $\mathfrak{D}_{\mathcal{N}}$ introduces the main technical difficulty in the derivation of the equations.

	Our choice of the algebraically special frame to formulate the Maxwell equations is primarily inspired by the recent work \cite{GR2025} on the Maxwell equations on Kerr spacetimes, where the system of equations is formulated (and analysed) for components of the Faraday--Maxwell tensor relative to the algebraically special frame of the Kerr metric. More generally, the analysis of the Maxwell equations adopting null frames dates back to work  \cite{ChristodoulouKlainerman1990}\footnote{In the Newman--Penrose formalism, the Faraday--Maxwell tensor is decomposed relative to null tetrads and the unknowns of the system are defined as spin-weighted functions.} and is, in part, motivated by treating the Maxwell problem as a step towards studying the more complicated Einstein equations (see, for instance, the connection between \cite{ChristodoulouKlainerman1990} and the nonlinear stability problem for Minkowski space \cite{CKMinkowski}). See Section \ref{Subsec:Overview of the analysis} for a related discussion on our approach to the problem.

	\subsection{Main result}\label{Subsec.Main Result: Energy Boundedness and Decay}

	The second part of the paper is dedicated to the statement and proof of our main result. The main theorem is a uniform boundedness and decay statement for solutions to the derived system of Maxwell equations on Schwarzschild--Tangherlini exterior spacetimes, i.e for background rotational parameters $a=b=0$. We provide here a loose version of the statement. For a precise formulation of the result, the reader may refer to Section \ref{Sec.Main Result: Statement and Comments}.
	
	\begin{maintheorem}
		Let $a=b=0$, i.e. consider the derived system of Maxwell equations on Schwarzschild--Tangherlini exterior spacetimes. Then, any solution to the Maxwell equations arising from suitably regular initial data 
		\begin{enumerate}[(i)]
			\item remains uniformly bounded in time in terms of its initial data, and
			\item decays polynomially in time in terms of its initial data, upon subtracting a suitable stationary solution which can be read off from the initial data.
		\end{enumerate}		
	\end{maintheorem}

	We remark that the uniform boundedness result stated in the main theorem can be formulated as an orbital stability statement (i.e. uniform boundedness without loss of derivatives) for suitable (explicit) energy norms of the solution, making the result directly applicable to nonlinear problems (as, for instance, the nonlinear Maxwell--Born--Infeld model considered in \cite{Pasqualotto2019}).

	\subsection{Overview of the analysis}\label{Subsec:Overview of the analysis}

	As already mentioned, our approach to the analysis of the Maxwell equations on Myers--Perry exterior spacetimes is primarily inspired by the recent work \cite{GR2025} on uniform boundedness and decay for solutions to the Maxwell equations on Kerr exterior spacetimes. There, the equations are formulated for components of the Faraday--Maxwell tensor relative to the algebraically special frame of the Kerr metric, with the unknowns of the equations defined as tensorial quantities associated with a non-integrable horizontal distribution. By virtue of the use of such frame, the extremal Maxwell components exhibit the well-known decoupling into spin $\pm 1$ Teukolsky equations \cite{Teukolsky1973}, and can therefore be analysed independently from the rest of the system. The Teukolsky equations are wave-like equations which are fully separable on Kerr spacetimes and whose solutions have been proven to uniformly decay in time in the full subextremal range $|a|<M$ of Kerr parameters \cite{Shlapentokh-Rothman:2020vpj, Shlapentokh-Rothman:2023bwo}.\footnote{In fact, work \cite{GR2025} derives a tensorial version of the spin $\pm 1$ Teukolsky equations, which allow to import the decay results \cite{Shlapentokh-Rothman:2020vpj, Shlapentokh-Rothman:2023bwo} where the spin-weighted version of the equations is analysed. We also point out that mode stability for the Teukolsky equations was originally established in the seminal work \cite{Whiting:1988vc} and that uniform decay for the spin $0$ Teukolsky equations, i.e. the wave equation, is first established in \cite{DafRodShlap14} in the full subextremal range $|a|<M$ of Kerr parameters.} By exploiting the control over the extremal Maxwell components and the transport equations present in the remaining part of the system, work \cite{GR2025} proves decay for the middle Maxwell components, again in the full subextremal range $|a|<M$ of Kerr parameters. An analogous formulation of the equations and the decoupling of the extremal Maxwell components into Teukolsky equations was exploited in earlier work \cite{Pasqualotto2016} to prove, with a similar scheme, uniform boundedness and decay for the Maxwell equations in the Schwarzschild $a=0$ case. We note that, in the Schwarzschild case, the middle Maxwell components also decouple into a tensorial version of the so-called Fackerell--Ipser equation \cite{FackerellIpser1972},\footnote{The original Fackerell--Ipser equation \cite{FackerellIpser1972} is formulated for spin-weighted functions.} which can be analysed independently from the rest of the system (and with significantly less intricacies than in the Kerr case). 
	
	The approach to the analysis of the Maxwell equations in \cite{GR2025, Pasqualotto2016} directly connects to the linear stability problem for Schwarzschild and Kerr exterior spacetimes under gravitational perturbations when the Einstein equations are formulated for connection coefficients and curvature components of the metric relative to a null frame and are linearised around the algebraically special frame of the reference metric \cite{DafHolRod19, Benomio:2020dma, Benomio2025, Benomio:2022tpq}. For alternative approaches to the Maxwell problem, see \cite{Blue2008, Ghanem2024} for Schwarzschild spacetimes and \cite{AnderssonBlue2015, ABB2016, Ma2020} for slowly rotating $|a|\ll M$ Kerr spacetimes (see also \cite{SterbenzTataru2015, MetcalfeTataruTohaneanu2017} for more general black hole spacetimes). Recent works \cite{Ma2020, Ma2022} prove sharp asymptotics in the full subextremal range $|a|<M$ of Kerr parameters. In the extremal $|a|=M$ case, \cite{GR2025} proves a conditional uniform boundedness and decay statement. 
	
	In a similar vein to \cite{GR2025}, we formulated the Maxwell equations for components of the Faraday--Maxwell tensor relative to the algebraically special frame of the Myers--Perry metric. However, contrary to the Kerr problem in \cite{GR2025}, \textbf{none of the Maxwell components exhibit any known decoupling from the rest of the system nor can be recombined into decoupling quantities} (see Appendix \ref{Subsec.The Myers--Perry case}, and works \cite{GHP2010, DurkeeReall2010, Godazgar2012} for a discussion of this fact in the Newman--Penrose formalism). The failure of decoupling originates from the stronger (than in the Kerr case) coupling of the equations, an example being the boxed coupling terms in \eqref{intro_transp_eqn_first} which are absent in the system of \cite{GR2025}. As a new element in the future analysis, one will thus have to dispense with a hierarchical scheme which estimates one unknown after the other and instead prove estimates for all the unknowns in the system at the same time.
	
	We remark that, despite the complete failure of decoupling, the use of the algebraically special frame remains convenient, in that the vanishing of certain background connection and curvature quantities introduces simplifications in the system of equations and commutation formulae. An additional advantage becomes apparent if one considers the Maxwell analysis in relation to the linear stability problem for Myers--Perry exterior spacetimes under gravitational perturbations, when in the latter the Einstein equations are formulated for connection coefficients and curvature components of the metric relative to a null frame and are linearised around the algebraically special frame of the Myers--Perry metric. While the failure of decoupling of any of the quantities in the system of equations persists \cite{GHP2010, DurkeeReall2010, Godazgar2012} (contrary to the Kerr case, where the extremal curvature components, once linearised around the algebraically special frame, decouple into spin $\pm 2$ Teukolsky equations \cite{Teukolsky1973}), the linearised extremal curvature components remain gauge invariant (as in the Kerr case, once linearised around the algebraically special frame \cite{Wald:1973wwa}). The existence of gauge invariant quantities typically plays a key role in the stability analysis (e.g. \cite{DafHolRod19,ScharzStab21}).
	
	While the failure of the decoupling of the extremal Maxwell components still occurs in the $a=b=0$ case (see again Appendix \ref{Appendix D}, and note that the boxed terms in \eqref{intro_transp_eqn_first} still appear in this case),\footnote{In fact, the extremal Maxwell components fail to decouple even on $(4+1)$-dimensional Minkowski space! The boxed terms in \eqref{intro_transp_eqn_first} still appear in the $\mu=a=b=0$ case, the background connection coefficients $\Gamma$ in those terms  being the expansion of the null geodesic congruences generated by the frame vectors $(e_3,e_4)$.} the middle Maxwell components decouple into wave-like equations of the form
	\begin{align}
		( -\grad_3\grad_4 + \slashed{\Delta} - V_1(r) ) (r^{5/2}\Sigma) &= 0, & ( -\grad_3\grad_4 + \slashed{\Delta} - V_2(r) ) (r\grad(r^{5/2}\rho)) &= 0 \label{intro_higher_FI}
	\end{align}
	on Schwarzschild--Tangherlini spacetimes, with $V_{1}(r),V_2(r)$ positive radial potentials. Our analysis crucially exploits this residual decoupling to prove uniform boundedness and decay for the middle Maxwell components independently from the rest of the system. The analysis of the middle Maxwell components is based on the use of vector field multipliers and commutators to prove energy estimates for the solution on null cones, and it is carried out along the lines of the wave analysis of \cite{Pasqualotto2016}. We note that, in general, uniform decay to zero for derivatives of $\rho$, as obtained from the equation \eqref{intro_higher_FI}, only yields uniform decay to a non-zero constant for the quantity $\rho$ itself. For $\rho$ to decay to zero, one has to subtract a suitable stationary solution
	\begin{align*}
		\rho_{\text{stat}}&=\frac{\mathfrak{q}}{r^3} , & \Sigma_{\text{stat}}=\alpha_{\text{stat}}=\underline{\alpha}_{\text{stat}}&=0
	\end{align*}
	to any given solution, where the real constant $\mathfrak{q}$ can be read-off from the initial data of the given solution (and is identified as the constant zero-mode of $\rho$ over the foliation $3$-spheres). By going back to the full system of equations and exploiting control over the middle Maxwell components, we use the equations \eqref{intro_transp_eqn_mid}--\eqref{intro_transp_eqn_last} as a div-curl system to control $\alpha$ and $\underline{\alpha}$ on outgoing and ingoing null cones respectively, and finally treat equations \eqref{intro_transp_eqn_first} as a transport system to prove full spacetime estimates for the extremal Maxwell components. We point out that the analysis makes use of the integrability of the horizontal distribution $\mathfrak{D}_{\mathcal{N}}$ in the $a=b=0$ case (now being the tangent bundle to the foliation $3$-spheres) and of the additional elliptic equation \eqref{intro_additional_Maxwell_eqn} (with now identically vanishing right hand side). The latter does not appear in the Maxwell equations on Schwarzschild and Kerr spacetimes of \cite{GR2025, Pasqualotto2016}, and its appearance in our system of equations is due to the higher number of dimensions.\footnote{In $(4+1)$ dimensions, the spacetime $3$-form $dF$ in the Maxwell equations \eqref{eq:MAXWELL} is allowed to possess non-trivial fully-horizontal frame components, i.e. $dF(e_0,e_1,e_2)\neq 0$, which give rise to equation \eqref{intro_additional_Maxwell_eqn}. In $(3+1)$ dimensions, all such fully-horizontal frame components are trivial.}

	\subsection{Related works and outlook}
	
	Higher dimensional black holes are central objects in both higher dimensional classical gravity and in the formulation of theories of quantum gravity (see \cite{Horowitz:2012nnc} for a broad discussion on the role of higher dimensional black holes in theoretical physics). In the realm of higher dimensional general relativity, it is a remarkable fact that the vacuum Einstein equations admit multiple independent families of stationary black hole solutions. It is natural to ask whether and how much the dynamics of such solutions depends on the number of dimensions in which the equations are formulated, one aim being to identify solutions which are stable and thus of potential physical significance. In addition to Myers--Perry black holes, the equations \eqref{EVE} in $(4+1)$ dimensions admit a family of stationary, asymptotically flat black hole solutions with ring-like topology, called \emph{black rings} \cite{EmparanReall2002}. If one allows for solutions with compact space-dimensions, the products of Schwarzshild and Kerr black holes with $\mathbb{S}^1$, called \emph{black strings} \cite{Gregory:1988, Horowitz:1991cd}, are also stationary black hole solutions (now with an asymptotic structure possessing a compact dimension) to the equations \eqref{EVE} in $(4+1)$ dimensions. There is much evidence that black rings and black strings are unstable as solutions to the Einstein equations \cite{Gregory:1993vy, Hovdebo:2006jy, Figueras:2011he, Hollands:2012sf, Santos:2015iua}, leaving Myers--Perry black holes as the unique family of conjecturally stable stationary vacuum black holes in $(4+1)$ dimensions. While stationary black hole solutions exist in number of dimensions higher than $(4+1)$, it remains unclear whether the existence of any family of stable stationary black holes may be expected \cite{Emparan:2003sy, Dias:2009iu, Shibata:2009ad, Dias:2010eu}.
	
	It is beyond the scope of the present introduction to survey the vast physics literature on the dynamics of higher dimensional black holes leading to the conjectural picture described above. We only point out that such literature includes works on the dynamics of linear fields as well as on the full Einstein equations, the latter for the most part analysed in high-performance numerical simulations (e.g. \cite{Lehner:2010pn, Figueras:2015hkb, Figueras:2017zwa}). On the other hand, we provide here an account of the very few mathematically rigorous results on the problem, with the intent to give the reader some more context to our work. Works \cite{LaulMetcalfe2012, Schlue2013} prove energy boundedness and decay for solutions to the wave equation on $(n+1)$-dimensional Schwarzschild--Tangherlini exterior spacetimes, with $n\geq 3$. Work \cite{Laul_et_al.2015} establishes integrated energy decay for solutions to the wave equation on Myers--Perry exterior spacetimes in the slowly rotating regime $|a|+|b|\ll \mu$. The only known results in the full subextremal range of Myers--Perry parameters are the recent mode stability result \cite{Whiting_et_al.2022} and work \cite{PBP26} establishing precise asymptotics for the scalar wave equation. On black rings and black strings, it has been shown that solutions to the wave equation can, at best, uniformly decay only logarithmically in time \cite{Benomio:2020dma}. The slow (non-integrable) decay rate is suggestive of a nonlinear instability mechanism governing the gravitational dynamics of these solutions \cite{Benomio:2024lev}. For linearised gravity on higher dimensional black holes, work \cite{Hung_Keller_Wang_2020} proves uniform decay results on Schwarzschild--Tangherlini exterior spacetimes, whereas work \cite{Collingbourne:2020sfy} proves a mode instability result on black strings (thereby providing a mathematically rigorous proof of the celebrated Gregory--Laflamme instability \cite{Gregory:1993vy}).

	\subsection{Outline of the paper}\label{Subsec.Overview}

	The paper is structured as follows:
	\begin{itemize}
		\item \textbf{Section \ref{Sec.Notation}} is devoted to introducing some basic notation that we use in the rest of the paper.
		\item In \textbf{Section \ref{Sec.The Maxwell equations on a general $(4+1)$-dimensional spacetime}}, we derive the Maxwell equations on a general $(4+1)$-dimensional spacetime. 
		\item In \textbf{Section \ref{Sec.The equations on a Myers--Perry spacetime}} we introduce the Myers--Perry family of solutions, along with the Schwarzschild--Tangherlini sub-family, and we specialize the system of equations derived in the previous section to these spacetimes. We also state the decoupled wave-like equations satisfied by the middle Maxwell components in the Schwarzschild--Tangherlini case.
		\item \textbf{Section \ref{Sec.Main Result: Statement and Comments}} contains a precise statement of our main theorem, which is an energy boundedness and decay statement for solutions to the Maxwell equations in the Schwarzschild--Tangherlini case.
		\item \textbf{Section \ref{Sec.Energy Boundedness and Decay for middle components of $F$}} presents the proof of energy boundedness and decay for the middle Maxwell components. This is the core part of our analysis.
		\item  In \textbf{Section \ref{Sec.Energy Boundedness and Decay for the extremal components of $F$}}, we prove energy boundedness and decay for the extremal Maxwell components and conclude the proof our main theorem.
	\end{itemize}
	
	We collect in the appendices all the supplementary material.
	
	\begin{itemize}
		\item \textbf{Appendix \ref{Appendix A}} collects some useful results from Hodge--de Rham theory concerning differential operators over spheres.
		\item \textbf{Appendix \ref{Appendix B}} contains the commutation identities which are relevant in our paper.
		\item In \textbf{Appendix \ref{Appendix D}}, we derive wave-like equations satisfied by the Maxwell components. 
		\item In \textbf{Appendix \ref{Appendix E}}, we prove the basic energy identities used in our analysis.
	\end{itemize}

	\subsection*{Acknowledgements}
	
	I would like to thank my PhD advisor, Professor Gabriele Benomio, for giving me the opportunity and the means to work on this fascinating topic, and for patiently guiding me through the writing of my first scientific paper. I would also like to thank Professor Rita Teixeira da Costa for fruitful and insightful conversations. I am grateful to the University of Cambridge, and to the whole group of mathematical relativity at the DPMMS, for their hospitality during
	a visiting period.

	\subsection*{AI disclosure}
	
	None of the mathematical results or text presented in this paper has been produced, either partially or entirely, with the use of AI systems.

	\section{Notation}\label{Sec.Notation}

	Let $(\mathcal{M},g)$ be a $(4+1)$-dimensional, smooth, time-oriented Lorentzian manifold. We refer to such an object as a \emph{spacetime}. Its tangent and cotangent bundle will be denoted by $T\mathcal{M}$ and $ T\mathcal{M}^*$, respectively. $\mathcal{T}(n,m)$ will be the space of $m$-covariant and $n$-contravariant tensor fields over $\mathcal{M}$, while $\Lambda^k(\mathcal{M})$ and $\mathfrak{X}(\mathcal{M})$ will be, respectively, the spaces of differential $k$-forms and smooth vector fields over $\mathcal{M}$. We will adopt the usual symbols $\nabla$ and $\varepsilon$ for the Levi-Civita connection and the standard volume form associated with $g$, while $g^{-1}$ will denote the inverse metric.

	A (local) frame of vector fields  for $T\mathcal{M}$ will be denoted by $\{e_I\}_{I=0}^4$; we will denote its metric-dual frame over $T\mathcal{M}^*$ as $\{\tilde{e}^I\}_{I=0}^4$, where
	\begin{equation*}
		\tilde{e}^I = g(e_I, \cdot ).
	\end{equation*}
	Summation over repeated indices will be assumed unless otherwise specified.
	
	When we use the inverse metric to raise the $k-$th index of a tensor field $\mathcal{A} \in \mathcal{T}(0,m+1)$, we will adopt the notation
	\begin{equation}\label{eq:sharp}
		(\mathcal{A}^{\sharp_k})^J_{I_1,...,I_{m}} = (g^{-1})^{JK}\mathcal{A}_{I_1,...,I_{k-1},K,I_{k+1},...,I_{m}}.
	\end{equation}
	The $\sharp_k$ notation is useful to deal with index raising for tensor without a defined symmetry. Similarly, if we want to raise $n$ indices of a $(0,m+n)$-tensor field, respectively in positions $k_1,...,k_n$, we will use the notation $(\mathcal{A}^{\sharp_{k_1,...,k_n}})^{J_1,...,J_n}_{I_1,...,I_m}$. When there is no risk of confusion, e.g. when we are dealing with a symmetric tensors, we will just write $\sharp$ (without the subscript).

	We recall the standard notation for the operators of de Rham theory acting on $\Lambda^k(\mathcal{M})$:
	\begin{itemize}
		\item the de Rham differential $d:\Lambda^{k}(\mathcal{M}) \rightarrow \Lambda^{k+1}(\mathcal{M})$;
		\item the de Rham codifferential $\delta: \Lambda^{k}(\mathcal{M}) \rightarrow \Lambda^{k-1}(\mathcal{M}),\; \delta \coloneqq -(-1)^{5(k+1)+1}*d*$, where $*$ is the Hodge duality operator of $g$;
		\item the Laplace--Beltrami operator $\Delta_H \coloneqq d\delta + \delta d$.
	\end{itemize}

	We can construct some relevant differential operators from $\nabla$ by a contraction of indices. For any $\mathcal{A}\in\mathcal{T}(0,m)$, $m\geq1$, we define the divergence of $\mathcal{A}$ as the $(0,m-1)$-tensor field defined by
	\begin{align}
		\label{eq:gendiv}\textup{div}\mathcal{A}:
		(X_2,...,X_m) \mapsto g^{I J}(\nabla_{e_I}\mathcal{A})(e_J,X_2,...,X_m).
	\end{align}
	Then, we define the covariant wave operator: if we introduce the \textit{Hessian} of a tensor field
	\begin{align*}
		\mathds{H}_{\nabla}: \mathfrak{X}(\mathcal{
			M}) \times \mathfrak{X}(\mathcal{
			M})  &\rightarrow \mathbb{E}\mathrm{nd}(\mathcal{T}(n,m)) \\ \nonumber
		(X,Y) &\mapsto \nabla_X\nabla_Y - \nabla_{\nabla_XY},    
	\end{align*}
	then the wave operator of $g$ is the trace of the corresponding linear map
	\begin{equation*}
		\square_g\mathcal{A} \coloneqq Tr\{Z \mapsto 	\mathds{H}_{\nabla}(\mathcal{A})(Z,.)\},
	\end{equation*}
	which in coordinates reads
	\begin{equation*}
		\square_g \mathcal{A}_{I_1,...,I_m} = (g^{-1})^{KL}(\{\nabla_{K}\nabla_{L} - \nabla_{\nabla_{K}e_{L}}\}\mathcal{A})_{I_1,...,I_m}.
	\end{equation*}
	The curvature quantities associated with $g$ will be defined in the standard way, and we will denote them as $\mathcal{R}(g) \in \mathcal{T}(0,4)$ (the Riemann tensor), $Ric(g)\in \mathcal{T}(0,2)$ (the Ricci tensor)  and $R(g)$ (the scalar curvature).

	\section{The Maxwell equations on a general $(4+1)$-dimensional spacetime}\label{Sec.The Maxwell equations on a general $(4+1)$-dimensional spacetime}
	
	In this section, we derive the Maxwell equations on a general (4+1)-dimensional spacetime.

	\subsection{Preliminaries}\label{Subsec.Preliminaries}
	
	To derive the Maxwell equations, we will decompose the Faraday--Maxwell tensor (and all the relevant metric quantities) with respect to a given local frame $\mathcal{N}$. In doing that, we will adopt the formalism introduced in \cite[Sec. 4]{Benomio2025} (and employed in \cite{GR2025}), which we shall now describe.

	\subsubsection{Null frames and $\dn$ tensors}
	
	Let $(\mathcal{M},g)$ be a $(4+1)$-dimensional, smooth, time-oriented  Lorentzian manifold. We will denote with $\mathcal{N} = \{e_I\}_{I=0}^4 =\{e_3,\, e_4, \, \{e_A\}_{A=0}^2\}$ a \textit{(local) null frame} of $T\mathcal{M}$, i.e. a local frame satisfying the following conditions
	\begin{align}\label{eq:nullframeI}
		& g(e_3 , e_4)= -2,\\
		& g(e_3 , e_3) = g(e_4 , e_4) = 0,\\
		& g(e_A , e_B) = \delta_{AB} \quad \forall \; A \in \{0,1,2\}, \\
		\label{eq:nullframeF}& g(e_A , e_3) = g(e_A , e_4) = 0 \quad \forall \; A \in \{0,1,2\}.
	\end{align}
	$\widetilde{\mathcal{N}}=\{\tilde{e}^3,\, \tilde{e}^4, \,\{\tilde{e}^A\}_{A=0}^2\}$ will denote the metric-dual frame of $\mathcal{N}$.
	
	We define the horizontal distribution associated to $\mathcal{N}$ as 
	\begin{equation*}
		\mathfrak{D}_{\mathcal{N}} \coloneqq (\mathrm{span}\langle e_3\, , \, e_4 \rangle)^{\perp}
	\end{equation*}
	It is important to notice that $\dn$ is not required to be an integrable distribution.
	
	We will use $I,\, J,\, \ldots$ to denote indices of $T\mathcal{M}$ (i.e. running from $0$ to $4$) and $A,\, B,\, \dots$ to denote indices of $\dn$ (i.e. running from $0$ to $2$).	
	
	We will denote by $\slashed{\mathcal{T}}(n,m)$ the space of $m$-covariant and $n$-contravariant tensor fields over $\dn$, which will be called \emph{horizontal tensors} (or simply $\dn$ tensors). $\slashed{\Lambda}^k(\dn)$ and $\slashed{\mathfrak{X}}(\dn)$ will be, respectively, the spaces of differential $k$-forms and smooth vector fields over $\dn$. The horizontal tensors $\sg$ and $\vol$, such that\footnote{The $\frac{1}{2}$ appearing in front of $\varepsilon$ is due to the fact that, with our choice of normalization for the null frame, we have $\varepsilon(e_3,e_4,e_1,e_2,e_3) = 2$.}
	\begin{align*}
		\sg(e_A,e_B) &\coloneqq g(e_A,e_B), & \slashed{\varepsilon}(e_A,e_B,e_C) &\coloneqq \frac{1}{2}\varepsilon(e_3,e_4,e_A,e_B,e_C),
	\end{align*}
	will be called the \emph{induced metric} and the \emph{induced volume form} over $\dn$.
	
	Similarly, $\sg^{-1}$ will denote the inverse induced metric
	\begin{equation*}
		(\sg^{-1})^{AB}\sg_{BC} = \delta^A_{C}.
	\end{equation*}
	We will use the $\sharp_k$ notation for horizontal tensors in the same way that was described for $T\mathcal{M}$-tensors (see (\ref{eq:sharp})). In particular, for $\omega\in\slashed{\mathcal{T}}(0,1)$ and $\Omega\in\slashed{\mathcal{T}}(0,2)$ we define
	\begin{align*}
		&\omega^{\sharp A} \coloneqq (\sg^{-1})^{AB}\omega_B, &
		&\Omega^{\sharp_1 A}_{B} \coloneqq (\sg^{-1})^{AC}\Omega_{CB}, &
		&\Omega^{\sharp_2B}_{A} \coloneqq (\sg^{-1})^{BC}\Omega_{AC}.
	\end{align*}
	Now let $\vartheta$, $\omega \in \slashed{\mathcal{T}}(0,1)$ and $\Theta$, $\Omega\in \slashed{\mathcal{T}}(0,2)$; we define the following index contractions
	\begin{align*}
		&(\vartheta,\omega) \coloneqq \vartheta^{\sharp C}\omega_C, &
		&(\vartheta \wedge_{\sg} \omega)_A \coloneqq \vol_{CDA}\vartheta^{\sharp C}\omega^{\sharp D},\\
		\vspace{1cm}\\
		&(\Theta,\Omega) \coloneqq \Theta_C^{\sharp_2 D}\Omega_D^{\sharp_2 C}, &
		&(\Theta\times\Omega)_{AB} \coloneqq \Theta_A^{\sharp_2 C}\Omega_{CB},\\
		&(\Theta:\Omega)_{AB} \coloneqq \Theta_A^{\sharp_2 C}\Omega_{BC}, &
		&(\Theta \wedge_{\sg} \Omega)_{A} \coloneqq \vol_{BCA}\Theta^{\sharp_{1} B}_{D}\Omega^{\sharp DC}.    
	\end{align*}
	A full contraction of indices between two tensors $\mathcal{A},\,\mathcal{B} \in \slashed{\mathcal{T}}(0,k)$ will be denoted as
	\begin{equation*}
		\mathcal{A} \cdot \mathcal{B} \coloneqq (\sg^{-1})^{A_1,B_1}\cdot\cdot\cdot (\sg^{-1})^{A_k,B_k}\mathcal{A}_{A_1...A_k}\mathcal{B}_{B_1...B_k};
	\end{equation*}
	With a slight abuse of notation, the symbol $\cdot$ will also be used to denote the following contraction between two tensors $\mathcal{A}\in\slashed{\mathcal{T}}(k,n)$ and $\mathcal{B}\in\slashed{\mathcal{T}}(0,k)$
	\begin{equation*}
		(\mathcal{A} \cdot \mathcal{B})_{A_1...A_n} \coloneqq \mathcal{A}^{B_1...B_k}_{A_1...An}\mathcal{B}_{B_1...B_k}.
	\end{equation*}
	Lastly, we define the (pointwise) norm of a horizontal tensor
	\begin{equation*}
		|\mathcal{A}|^2 \coloneqq \mathcal{A} \cdot \mathcal{A}.
	\end{equation*}

	\subsubsection{Differential operators on the horizontal distribution}
	
	The Levi-Civita $\nabla$ of $g$ naturally induces a linear connection $\grad$ on $\dn$; it is crucial to notice that, while $\sg$ and $\vol$ are indeed parallel with respect to $\grad$, i.e. $\grad\sg = 0$ and $\grad\vol =0$, the torsion of $\grad$ in general does \emph{not} vanish. Thus, $\grad$ is \emph{not} the Levi-Civita connection of $\sg$.\footnote{In particular, we have that the torsion of $\grad$ vanishes if an only if $\dn$ is an integrable distribution.}
	
	From $\grad$, we can construct some useful differential operators. Given $X,\, Y,\, Z, \, W \in \slashed{\mathfrak{X}}(\dn)$ and $\mathcal{A}\in\slashed{\mathcal{T}}(0,m)$, $m\geq 1$, we define:
	
	\begin{itemize}
		\item the \emph{horizontal Hessian}	
		\begin{align*}
			\mathds{H}_{\grad}:
			(X,Y) &\mapsto \grad_X\grad_Y - \grad_{\grad_XY},
		\end{align*}
		\item the \emph{mixed horizontal Hessian}
		\begin{align*}
			\mathds{H}^{\textup{mix}}_{\grad}:
			(X,Y) &\mapsto \grad_X\grad_Y - \grad_{\nabla_XY},
		\end{align*}
		\item the \emph{horizontal Riemann operator}
		\begin{align*}
			\slashed{Rm}(g): (X,Y) \mapsto \mathds{H}_{\grad}(X,Y) - \mathds{H}_{\grad}(Y,X),
		\end{align*}
		\item the \emph{Riemann curvature of the horizontal distribution}
		\begin{align*}
			\slashed{\mathcal{R}}: (W,Z,X,Y) \mapsto \sg(\slashed{Rm}(X,Y)Z\, , \, W).
		\end{align*}
		As noted in \cite[Sec. 4]{Benomio2025}, the fact that the operator $\slashed{\mathcal{R}}$ is \emph{not}, in general, a tensore (unlike the corresponding operator constructed from a Levi-Civita connection). Indeed, one has
		\begin{equation*}
			\slashed{\mathcal{R}}(W,fZ,X,Y) \neq f\slashed{\mathcal{R}}(W,Z,X,Y)
		\end{equation*}
		for smooth functions $f$.

		\item the \emph{Ricci curvature of the horizontal distribution}
		\begin{align*}
			\slashed{Ric}: (X,Y) \mapsto  (\sg^{-1})^{AB}\sg(\slashed{Rm}(e_{A},X)Y\, , \, e_{B}),
		\end{align*}
		\item the \emph{scalar curvature of the horizontal distribution}
		\begin{equation*}
			\slashed{R}\coloneqq \textup{tr}\slashed{Ric},
		\end{equation*}
		\item the \emph{horizontal divergence} of $\mathcal{A}$ as the $(0,m-1)$-horizontal tensor
		\begin{align*}
			\di\mathcal{A}: (X_2,...,X_m) \mapsto \sg^{AB }(\grad_{e_A}\mathcal{A})(e_B,X_2,...,X_m)
		\end{align*}
		and the \emph{horizontal curl} of $\mathcal{A}$ as the $(0,m)$-horizontal tensor
		\begin{align*}
			\rot\mathcal{A}: (X_1,...,X_{m}) \mapsto \vol^{\sharp_{1,2}}(\tilde{e}^A,\tilde{e}^B,X_1)(\grad_{e_A}\mathcal{A})(e_B,X_{2},...,X_{m}).
		\end{align*}
		
		We note that the divergence operator maps a $(0,m)$-tensor to a $(0,m-1)$-tensor, whereas the curl operator maps a $(0,m)$-tensor to a $(0,m)$-tensor. In particular, the curl of a horizontal $1$-form remains a horizontal $1$-form.
		
		\item the \emph{horizontal Riemannian Laplacian} (or \emph{connection Laplacian})
		\begin{align*}
			\slashed{\Delta }\mathcal{A}\coloneqq &Tr\{Z \mapsto 	\mathds{H}_{\grad}(\mathcal{A})(Z,.)\} \\
			\slashed{\Delta }\mathcal{A}_{A_1,...,A_m} =& (\sg^{-1})^{BC}(\{\grad_{B}\grad_{C} - \grad_{\grad_{B}e_{C}}\}\mathcal{A)}_{A_1,...,A_m}.
		\end{align*}	
		\item the \emph{horizontal wave operator}
		\begin{align}\label{eq:mixedwaveoperator}
			\wo\mathcal{A}\coloneqq &Tr\{Z \mapsto 	\mathds{H}^{\textup{mix}}_{\grad}(\mathcal{A})(Z,.)\} \\ \nonumber
			\wo\mathcal{A}_{A_1,...,A_m} =& (g^{-1})^{IJ}(\{\grad_{I}\grad_{J} - \grad_{\nabla_{I}e_{J}}\}\mathcal{A)}_{A_1,...,A_m}.
		\end{align}
		We note that the definition mixed spacetime objects with horizontal objects.

	\end{itemize}

	Finally, we define\footnote{With a slight abuse of notation, when dealing with horizontal differential form we will use the symbol $*$ to denote the Hodge dual associated to $\sg$.}
	\begin{itemize}
		\item the horizontal exterior derivative $\slashed{d}:\slashed{\Lambda}^k(\dn) \rightarrow \slashed{\Lambda}^{k+1}(\dn)$, with $\Omega \mapsto \tilde{e}^A\wedge(\grad_{e_A} \Omega) $;
		\item the horizontal codifferential $\slashed{\delta}: \slashed{\Lambda}^k(\dn) \rightarrow \slashed{\Lambda}^{k-1}(\dn)$, with $ \slashed{\delta} \coloneqq (-1)^{k}*\slashed{d}*$;
		\item the horizontal Laplace--Beltrami operator $\slashed{\Delta}_H \coloneqq \slashed{d}\slashed{\delta} + \slashed{\delta} \slashed{d}$.
	\end{itemize}

	\begin{remark}
		If $\dn$ is an integrable distribution, then $\grad$ is the Levi-Civita connection of $\slashed{g}$ and $\slashed{d}$ is the de Rham differential of the corresponding integral manifold of $\dn$ (with $\slashed{\delta}$ its codifferential). The relation between the horizontal Riemannian Laplacian and the horizontal Laplace--Beltrami operator is expressed by the Weitzenb{\"o}ck-Lichnerowicz-Bochner identity (see, for example, \cite{Bochner})
		\begin{align*}
			\slashed{\Delta} f &= -\slashed{\Delta}_H f, & 
			\slashed{\Delta} \omega &= -\slashed{\Delta}_H \omega + \slashed{Ric}(\omega^{\sharp},-),
		\end{align*}
		where $f$ is a smooth scalar function and $\omega\in\slashed{\Lambda}^1(\dn)$.
	\end{remark}

	\subsubsection{Connection coefficients}	
	
	We now introduce the \emph{connection coefficients} of $\nabla$ with respect to the null frame $\mathcal{N}$ as the following $\dn$ tensors
	\begin{align}\label{eq:ChiChiBar}
		& \chi_{AB} \coloneqq g(\nabla_Ae_4, e_B), \quad \underline{\chi}_{AB} \coloneqq (\nabla_Ae_3, e_B), \\\label{eq:EtaEtaBar}
		& \eta_A \coloneqq \frac{1}{2}g(\nabla_3e_4, e_A), \quad\;\;\, \underline{\eta}_A \coloneqq \frac{1}{2}g(\nabla_4e_3, e_A), \\\label{eq:XiXiBar}
		& \xi_A \coloneqq \frac{1}{2}g(\nabla_4e_4, e_A), \quad\;\;\, \underline{\xi}_A \coloneqq \frac{1}{2}g(\nabla_3e_3, e_A), \\\label{eq:Zeta}
		& \zeta_A \coloneqq \frac{1}{2}g(\nabla_Ae_4, e_3) = -\frac{1}{2}g(\nabla_Ae_3, e_4),\\\label{eq:OmegaHatOmegaHatBar}
		& \hat{\omega} \coloneqq \frac{1}{2}g(\nabla_4e_3, e_4), \quad\;\;\, \underline{\hat{\omega}} \coloneqq \frac{1}{2}g(\nabla_3e_4, e_3).
	\end{align}
	Since we are not assuming $\dn$ to be integrable, the null second fundamental forms $\chi$ and $\underline{\chi}$ do not have, in general, a particular symmetry; it is then useful to decompose them in their antisymmetric, symmetric-traceless and pure trace parts
	\begin{align*}
		& \chi = \chi_{\square} + \chi_{\circ} = \chi_{\square} + \hat{\chi} + \frac{1}{3}(\textup{tr}\chi)\slashed{ g}, \\
		& \underline{\chi} = \underline{\chi}_{\square} + \underline{\chi}_{\circ} = \underline{\chi}_{\square} + \hat{\underline{\chi}} + \frac{1}{3}(\textup{tr}\underline{\chi})\slashed{ g},
	\end{align*}
	where we defined
	\begin{align*}
		&\chi_{\square AB} \coloneqq \frac{1}{2}\left(\chi_{AB}-\chi_{BA}\right), &
		&\chi_{\circ AB} \coloneqq \frac{1}{2}\left(\chi_{AB}+\chi_{BA}\right), \\
		&\textup{tr}\chi \coloneqq \chi_{AB}(\slashed{ g}^{-1})^{AB}, &
		&\hat{\chi} \coloneqq \chi_{\circ} - \frac{1}{3}\textup{tr}\chi\slashed{ g}
	\end{align*}
	(and analogously for $\underline{\chi}$). For future convenience, we write here explicitly the Hodge dual of the following differential forms
	\begin{align*}
		&(^*\chi_{\square})_A \coloneqq  \frac{1}{2}\vol_{ABC}(\chi_{\square})^{\sharp BC}= \frac{1}{2}\vol_{ABC}\chi^{\sharp BC}, &
		&  (^*\underline{\chi}_{\square})_A \coloneqq  \frac{1}{2}\vol_{ABC}(\underline{\chi}_{\square})^{\sharp BC} = \frac{1}{2}\vol_{ABC}\underline{\chi}^{\sharp BC},\\
		& (^*\eta)_{AB} \coloneqq  \vol_{ABC}\eta^{\sharp C}, &
		& (^*\underline{\eta})_{AB} \coloneqq  \vol_{ABC}\underline{\eta}^{\sharp C}, \\
		& (^*\xi)_{AB} \coloneqq  \vol_{ABC}\xi^{\sharp C}, &
		& (^*\underline{\xi})_{AB} \coloneqq  \vol_{ABC}\underline{\xi}^{\sharp C}, \\
		& (^*\zeta)_{AB} \coloneqq  \vol_{ABC}\zeta^{\sharp C}.
	\end{align*}
	In particular, we note that, for what concerns the rank of Hodge dual forms, we have
	\begin{align*}
		\slashed{\Lambda}^1(\dn) &\xrightarrow[]{*} \slashed{\Lambda}^2(\dn), & \slashed{\Lambda}^2(\dn) &\xrightarrow[]{*}  \slashed{\Lambda}^1(\dn).
	\end{align*}
	Moreover, we have the graded identity $(^*)^2 = + Id$.

	\begin{remark}
		In terms of the connection coefficients, the mixed wave operator we defined in (\ref{eq:mixedwaveoperator}) can be expressed as
		\begin{equation}\label{eq:mixedwaveoperatorFRAME}
			\wo = -\frac{1}{2}\left(\grad_3\grad_4 + \grad_4\grad_3\right) + \slashed{\Delta} - \frac{1}{2}\left(\tc + \hat{\omega}\right)\grad_3 - \frac{1}{2}\left(\tcb + \hat{\underline{\omega}}\right)\grad_4 + \left(\eta + \eb \right)\cdot \grad.
		\end{equation}
	\end{remark}
	
	\subsection{The Maxwell equations}\label{Subsec.Deriving the null frame form of the Maxwell equations}

	The Maxwell equations (\ref{eq:MAXWELL}) read
	\begin{align*}
		(\nabla_{[I} F)_{JK]} &= 0, & \textup{div}_IF = (g^{-1})^{JK}(\nabla_JF)_{KI} = 0,
	\end{align*}
	where the square brackets denote total antisymmetrization of the indices they encase. 
	
	We define the \emph{Maxwell components} of $F$ as
	\begin{itemize}
		\item the $1$-forms over $\dn$
		\begin{align}\label{eq:defextremal}
			& \alpha_A \coloneqq  F(e_A,e_4), \\
			& \underline{\alpha}_A \coloneqq  F(e_A,e_3)
		\end{align}
		\item the scalar function
		\begin{equation}\label{eq:defrho}
			\rho \coloneqq \frac{1}{2} F(e_3,e_4)
		\end{equation}
		\item the $2$-form over $\dn$
		\begin{equation}\label{eq:defsigma}
			\sigma_{AB} \coloneqq  F(e_A,e_B),
		\end{equation}
		whose Hodge dual is the $1$-form over $\dn$\footnote{For future calculations, we note the useful relation $\sigma_{AB} = \vol_{ABC}\Sigma^{\sharp C}$.}
		\begin{equation}\label{eq:defSigma}
			\Sigma_A \coloneqq (^*\sigma)_A = \frac{1}{2}\vol_{ABC}\sigma^{\sharp BC}.
		\end{equation}
	\end{itemize}
	We refer to $\alpha, \underline{\alpha}$ as \emph{extremal Maxwell components} and to $\rho,\Sigma$ as \emph{middle Maxwell components}.

	\subsubsection{Preliminary computations}
	
	We derive identities for the $3$-form $dF$ acting on all the possible combination of null and horizontal frame vectors. When $dF$ acts on three null vectors we get:
	\begin{align*}
		(\nabla_4 F)_{34} &= e_4( F(e_3,e_4)) -  F(\nabla_4e_3,e_4) -  F(e_3,\nabla_4e_4) \\ \nonumber
		&= 2e_4\rho -  F(2\underline{\eta}^{\sharp A}e_A - \hat{\omega}e_3,e_4) -  F(e_3,2\xi^{\sharp A}e_A + \hat{\omega}e_4) \\ \nonumber
		&= 2\slashed{\nabla}_4\rho - 2\underline{\eta}^{\sharp A}\alpha_A + 2\xi^{\sharp A}\underline{\alpha}_A = - (\nabla_4 F)_{43},
	\end{align*}
	\begin{align*}
		(\nabla_3 F)_{43} &= e_3( F(e_4,e_3)) -  F(\nabla_3e_4,e_3) -  F(e_4,\nabla_3e_3)  \\ \nonumber
		&= -2e_3\rho -  F(2\eta^{\sharp A}e_A - \hat{\underline{\omega}}e_4,e_3) -  F(e_4,2\underline{\xi}^{\sharp A}e_A + \hat{\underline{\omega}}e_3)  \\ \nonumber
		&= -2\slashed{\nabla}_3\rho - 2\eta^{\sharp A}\underline{\alpha}_A + 2\underline{\xi}^{\sharp A}\alpha_CA = - (\nabla_3 F)_{34},
	\end{align*}
	\begin{align*}
		(\nabla_3 F)_{44} =  (\nabla_4 F)_{33} = 0 .
	\end{align*}

	If we replace one of the null vectors with one horizontal vector, we have
	\begin{align*}
		(\nabla_A F)_{34} &= e_A( F(e_3,e_4)) -  F(\nabla_Ae_3,e_4) -  F(e_3,\nabla_Ae_4)  \\ \nonumber
		&= 2e_A\rho -  F(\underline{\chi}_A^{\sharp_2\;B}e_B + \zeta_Ae_3,e_4) -  F(e_3,\chi_A^{\sharp_2\;B}e_B - \zeta_Ae_4)  \\ \nonumber
		&= 2\slashed{\nabla}_A\rho - \underline{\chi}_A^{\sharp_2\;B}\alpha_B + \chi_A^{\sharp_2\;B}\underline{\alpha}_B = -(\nabla_A F)_{43},
	\end{align*}
	\begin{align*}
		(\nabla_3 F)_{4A} &= e_3( F(e_4,e_A)) -  F(\nabla_3e_4,e_A) -  F(e_4,\nabla_3e_A) \\ \nonumber
		&= -e_3(\alpha_A) +  F(\slashed{\nabla}_3e_A,e_4) +  F(\eta_Ae_3 + \underline{\xi}_Ae_4,e_4) +  F(e_A,2\eta^{\sharp B}e_B - \underline{\hat{\omega}}e_4) \\ \nonumber
		&= -(\slashed{\nabla}_3\alpha)_A + 2\eta_A\rho + 2\eta^{\sharp B}\sigma_{AB} - \underline{\hat{\omega}}\alpha_A = -(\nabla_3 F)_{A4},
	\end{align*}
	\begin{align*}
		(\nabla_4 F)_{A3} &= e_4( F(e_A,e_3)) -  F(\nabla_4e_A,e_3) -  F(e_A,\nabla_4e_3)  \\ \nonumber
		&= e_4 F(e_A,e_3) -  F(\slashed{\nabla}_4e_A,e_3) - F(\xi_Ae_3 + \underline{\eta}_Ae_4,e_3) -  F(e_A,2\underline{\eta}^{\sharp B}e_B - \hat{\omega}e_3) \\ \nonumber
		& = (\slashed{\nabla}_4\underline{\alpha})_A + 2\underline{\eta}_A\rho - 2\underline{\eta}^{\sharp B}\sigma_{AB} + \hat{\omega}\underline{\alpha}_A = -(\nabla_4 F)_{3A}.
	\end{align*}

	The case of two horizontal vectors and one null vectors yields
	\begin{align*}
		(\nabla_3 F)_{AB} &= e_3( F(e_A,e_B)) -  F(\nabla_3e_A,e_B) -  F(e_A,\nabla_3e_B) \\ \nonumber
		&= e_3(\sigma_{AB}) -  F(\slashed{\nabla}_3e_A,e_B) -  F(e_A,\slashed{\nabla}_3e_B) -  F(\eta_Ae_3 + \underline{\xi}_Ae_4,e_B) -  F(e_A,\eta_Be_3 + \underline{\xi}_Be_4) \\ \nonumber
		&= (\slashed{\nabla}_3\sigma)_{AB} + \bigg{(}\eta_A\underline{\alpha}_B - \eta_B\underline{\alpha}_A\bigg{)} + \bigg{(}\underline{\xi}_A\alpha_B - \underline{\xi}_B\alpha_A\bigg{)},
	\end{align*}
	\begin{align*}
		(\nabla_A F)_{B3} &= e_A( F(e_B,e_3)) -  F(\nabla_Ae_B,e_3) -  F(e_B,\nabla_Ae_3) \\ \nonumber
		&= e_A(\underline{\alpha}_B) -  F(\slashed{\nabla}_Ae_B,e_3) -  F(\frac{1}{2}\chi_{AB}e_3+\frac{1}{2}\underline{\chi}_{AB}e_4,e_3) -  F(e_B,\underline{\chi}^{\sharp_2\;C}_Ae_C + \zeta_Ae_3) \\ \nonumber
		&= (\slashed{\nabla}_A\underline{\alpha})_B + \underline{\chi}_{AB}\rho - \underline{\chi}_A^{\sharp_2\;C}\sigma_{BC} - \zeta_A\underline{\alpha}_B,
	\end{align*}
	\begin{align*}
		(\nabla_B F)_{3A} &= -(\nabla_B F)_{A3} =   -(\slashed{\nabla}_B\underline{\alpha})_A - \underline{\chi}_{BA}\rho + \underline{\chi}_B^{\sharp_2\;C}\sigma_{AC} + \zeta_B\underline{\alpha}_A,
	\end{align*}
	\begin{align*}
		(\nabla_4 F)_{AB} &= e_4( F(e_A,e_B)) -  F(\nabla_4e_A,e_B) -  F(e_A,\nabla_4e_B) \\ \nonumber
		&= e_4(\sigma_{AB}) -  F(\slashed{\nabla}_4e_A,e_B) -  F(e_A,\slashed{\nabla}_4e_B) -  F(\xi_Ae_3 + \underline{\eta}_Ae_4,e_B) -  F(e_A,\xi_Be_3 + \underline{\eta}_Be_4)  \\ \nonumber
		&= (\slashed{\nabla}_4\sigma)_{AB} + \bigg{(}\xi_A\underline{\alpha}_B - \xi_B\underline{\alpha}_A\bigg{)} + \bigg{(}\underline{\eta}_A\alpha_B - \underline{\eta}_B\alpha_A\bigg{)},
	\end{align*}
	\begin{align*}
		(\nabla_A F)_{B4} &= e_A( F(e_B,e_4)) -  F(\nabla_Ae_B,e_4) -  F(e_B,\nabla_Ae_4)  \\ \nonumber
		&= e_A(\alpha_B) -  F(\slashed{\nabla}_Ae_B,e_4) -  F(\frac{1}{2}\chi_{AB}e_3 + \frac{1}{2}\underline{\chi}_{AB}e_4,e_4) -  F(e_B,\chi_A^{\sharp_2\;C}e_C - \zeta_Ae_4)  \\ \nonumber
		&= (\slashed{\nabla}_A\alpha)_B - \chi_{AB}\rho - \chi_A^{\sharp_2\;C}\sigma_{BC} + \zeta_A\alpha_B,
	\end{align*}
	\begin{align*}
		(\nabla_B F)_{4A} &= -(\nabla_B F)_{A4} =   -(\slashed{\nabla}_B\alpha)_A + \chi_{BA}\rho + \chi_B^{\sharp_2\;C}\sigma_{AC} - \zeta_B\alpha_A.
	\end{align*}

	Finally, when all three entries of $dF$ are horizontal vectors, we obtain
	\begin{align*}
		(\nabla_A F)_{BC} &= e_A( F(e_B,e_C)) -  F(\nabla_Ae_B,e_C) -  F(e_B,\nabla_Ae_C)  \\ \nonumber
		&= e_A(\sigma_{BC}) -  F(\slashed{\nabla}_Ae_B,e_C) -  F(e_B,\slashed{\nabla}_Ae_C) -  F(\frac{1}{2}\chi_{AB}e_3 +\frac{1}{2}\underline{\chi}_{AB}e_4,e_C) -  F(e_B, \frac{1}{2}\chi_{AC}e_3 +\frac{1}{2}\underline{\chi}_{AC}e_4)  \\ \nonumber
		&= (\slashed{\nabla}_A\sigma)_{BC} + \frac{1}{2}\chi_{AB}\underline{\alpha}_C + \frac{1}{2}\underline{\chi}_{AB}\alpha_C - \frac{1}{2}\chi_{AC}\underline{\alpha}_B - \frac{1}{2}\underline{\chi}_{AC}\alpha_B.
	\end{align*}
	
	In the next section, we will often contract the previous identities with the volume form $\vol$; it is then useful to recall the following contraction properties\footnote{We recall that, for a volume form $\varepsilon$ associated to a metric $g$ of signature $\textup{sgn}\left\{g\right\}$ on a $d-$dimensional manifold, we have
		
		\begin{equation*}\label{eq:fundamentalepsilon}
			\varepsilon^{c_1,...,c_p,a_1,...,a_{d-p}}	\varepsilon_{c_1,...,c_p,b_1,...,b_{d-p}} = (-1)^{\textup{sgn}\left\{g\right\}}p!(d-p)!\delta^{[a_1}_{b_1}\cdot...\cdot\delta^{a_{d-p}]}_{b_{d-p}}.
		\end{equation*}
	}
	
	\begin{align}\label{eq:epsiloncontraction}
		\vol^{A_1A_2C}\vol_{B_1B_2C} &= \delta^{A_1}_{B_1}\delta^{A_2}_{B_2} - \delta^{A_1}_{B_2}\delta^{A_2}_{B_2}, &	\vol^{A_1BC}\vol_{A_2BC} &= 2\delta^{A_1}_{A_2}, &
		\vol^{ABC}\vol_{ABC} &= 6.
	\end{align}

	\subsubsection{The homogeneous equations}
	
	The homogeneous part of the Maxwell system consists of the four groups of equations
	\begin{equation}\label{eq:34A}
		(\nabla_3 F)_{4A} + (\nabla_A F)_{34} +(\nabla_4 F)_{A3} = 0,
	\end{equation}
	\begin{equation}\label{eq:3AB}
		(\nabla_3 F)_{AB} + (\nabla_B F)_{3A} +(\nabla_A F)_{B3} = 0,
	\end{equation}
	\begin{equation}\label{eq:4AB}
		(\nabla_4 F)_{AB} + (\nabla_B F)_{4A} +(\nabla_A F)_{B4} = 0,
	\end{equation}
	\begin{equation}\label{eq:ABC}
		(\nabla_A F)_{BC} + (\nabla_C F)_{AB} +(\nabla_B F)_{CA} = 0.
	\end{equation}
	By using the preliminary computations of the previous section, we can write the identities \eqref{eq:34A}--\eqref{eq:ABC} as equations for the Maxwell components. (\ref{eq:34A}) gives
	\begin{align}\label{eq:gradrho}
		2\slashed{\nabla}_A\rho - \underline{\chi}_A^{\sharp_2\;B}\alpha_B + \chi_A^{\sharp_2\;B}\underline{\alpha}_B& \\ \nonumber
		+ (\slashed{\nabla}_4\underline{\alpha})_A + 2\underline{\eta}_A\rho - 2\underline{\eta}^{\sharp B}\sigma_{AB} + \hat{\omega}\underline{\alpha}_A& \\ \nonumber
		- (\slashed{\nabla}_3\alpha)_A + 2\eta_A\rho + 2\eta^{\sharp B}\sigma_{AB} - \underline{\hat{\omega}}\alpha_A& = 0
	\end{align}
	(\ref{eq:3AB}) gives
	\begin{align*}
		(\slashed{\nabla}_3\sigma)_{AB} + \bigg{(}\eta_A\underline{\alpha}_B - \eta_B\underline{\alpha}_A\bigg{)} + \bigg{(}\underline{\xi}_A\alpha_B - \underline{\xi}_B\alpha_A\bigg{)} & \\ \nonumber
		+ (\slashed{\nabla}_A\underline{\alpha})_B + \underline{\chi}_{AB}\rho - \underline{\chi}_A^{\sharp_2\;C}\sigma_{BC} - \zeta_A\underline{\alpha}_B& \\ \nonumber
		- (\slashed{\nabla}_B\underline{\alpha})_A - \underline{\chi}_{BA}\rho + \underline{\chi}_B^{\sharp_2\;C}\sigma_{AC} + \zeta_B\underline{\alpha}_A &= 0;
	\end{align*}
	it is convenient to recast this equation in its dual form, so we contract it with $\frac{1}{2}\vol_{C_1C_2D}(\sg^{-1})^{C_1A}(\sg^{-1})^{C_2B}$ and, by using the identity (\ref{eq:epsiloncontraction}), we obtain\footnote{We recall that, for every vector field $X\in\slashed{\mathfrak{X}}(\dn)$, we have $\slashed{\nabla}_X\slashed{ g}=0$ and $\slashed{\nabla}_X\vol= 0$.}
	\begin{align}\label{eq:RbaraTMP}
		\frac{1}{2}\vol_{C_1C_2D}(\sg^{-1})^{C_1A}(\sg^{-1})^{C_2B}(\slashed{\nabla}_3\sigma)_{AB}  +  ((^*\eta)^{\sharp_1 B}_{\quad D}\underline{\alpha}_B)  + ((^*\underline{\xi})^{\sharp_1 B}_{\quad D}\alpha_B)  +  \slashed{\textup{curl}}_D\underline{\alpha}    &\\ \nonumber  -  ((^*\zeta)^{\sharp_1 B}_{\quad D}\underline{\alpha}_B)  +  2(^*\underline{\chi}_{\square})_D +  \frac{1}{2}\vol_{C_1C_2D}(\sg^{-1})^{C_1A}(\sg^{-1})^{C_2B}\bigg{(}\underline{\chi}_B^{\sharp_2\;C}\vol_{ACE}\Sigma^{\sharp E}- \underline{\chi}_A^{\sharp_2\;C}\vol_{BCE}\Sigma^{\sharp E}\bigg{)} & \\ \nonumber
		=\slashed{\textup{curl}}_D\underline{\alpha} + ((^*\eta)^{\sharp_1 B}_{\quad D}\underline{\alpha}_B)  - ((^*\zeta)^{\sharp_1 B}_{\quad D}\underline{\alpha}_B) + (\slashed{\nabla}_3\Sigma)_D +  (\textup{tr}\underline{\chi})\Sigma -  (\underline{\chi}^{\sharp_1 B}_{\quad D}\Sigma_B) & \\ \nonumber
		+  ((^*\underline{\xi})^{\sharp_1 B}_{\quad D}\alpha_B) +  2(^*\underline{\chi}_{\square})_D\,\rho & = 0.
	\end{align}
	Similarly, (\ref{eq:4AB}) gives
	\begin{align*}
		(\slashed{\nabla}_4\sigma)_{AB} + \bigg{(}\xi_A\underline{\alpha}_B - \xi_B\underline{\alpha}_A\bigg{)} + \bigg{(}\underline{\eta}_A\alpha_B - \underline{\eta}_B\alpha_A\bigg{)} &\\ \nonumber
		+  (\slashed{\nabla}_A\alpha)_B - \chi_{AB}\rho - \chi_A^{\sharp_2\;C}\sigma_{BC} + \zeta_A\alpha_B &  \\ \nonumber
		- (\slashed{\nabla}_B\alpha)_A + \chi_{BA}\rho + \chi_B^{\sharp_2\;C}\sigma_{AC} - \zeta_B\alpha_A &= 0,
	\end{align*}
	which implies	
	\begin{align}\label{eq:RaTMP}
		\slashed{\textup{curl}}_D\alpha + ((^*\underline{\eta})^{\sharp_1 B}_{\quad D}\alpha_B)  +  ((^*\zeta)^{\sharp_1 B}_{\quad D}\alpha_B) &\\ \nonumber
		+  (\slashed{\nabla}_4\Sigma)_D  +  (\textup{tr}\chi)\Sigma_D  -  (\chi^{\sharp_1 B}_{\quad D}\Sigma_B)&\\ \nonumber
		+  ((^*\xi)^{\sharp_1 B}_{\quad D}\underline{\alpha}_B)  -  2(^*\chi_{\square})_D\,\rho &= 0.
	\end{align}
	Finally, (\ref{eq:ABC}) gives
	\begin{align*}
		&(\slashed{\nabla}_{[A}\sigma)_{BC]} + \frac{1}{2}\chi_{[AB}\underline{\alpha}_{C]} + \frac{1}{2}\underline{\chi}_{[AB}\alpha_{C]} - \frac{1}{2}\chi_{[AC}\underline{\alpha}_{B]} - \frac{1}{2}\underline{\chi}_{[AC}\alpha_{B]} = 0,
	\end{align*}
	which can be written, once contracted with $\vol^{ABC}$, as
	\begin{align}\label{eq:GTMP}
		(\slashed{\nabla}^C\Sigma)_C + 6\bigg{(}(^*\underline{\chi}_{\square})^C\alpha_C - (^*\chi_{\square})^C\underline{\alpha}_C\bigg{)} = 0.
	\end{align}

	\subsubsection{The inhomogeneous equations}
	
	By the same logic of the previous section, the inhomogeneous part of the Maxwell system gives the three groups of equations
	\begin{equation}\label{eq:inh4}
		( g^{-1})^{IJ}(\nabla_I F)_{J 4} = -\frac{1}{2}(\nabla_4 F)_{34} - \frac{1}{2}(\nabla_3 F)_{44} + (\sg^{-1})^{AB}(\nabla_A F)_{B4} = 0,
	\end{equation}
	\begin{equation}\label{eq:inh3}
		( g^{-1})^{IJ}(\nabla_I F)_{J 3} = -\frac{1}{2}(\nabla_4 F)_{33} - \frac{1}{2}(\nabla_3 F)_{43} + (\sg^{-1})^{AB}(\nabla_A F)_{B3} = 0,
	\end{equation}
	\begin{equation}\label{eq:inhA}
		( g^{-1})^{IJ}(\nabla_I F)_{J A} = -\frac{1}{2}(\nabla_4 F)_{3A} - \frac{1}{2}(\nabla_3 F)_{4A} + (\sg^{-1})^{BC}(\nabla_B F)_{CA} = 0.
	\end{equation}
	For the Maxwell components, (\ref{eq:inh4}) and (\ref{eq:inh3}) give
	\begin{align}\label{eq:DaTMP}
		-\slashed{\nabla}_4\rho + \underline{\eta}^{\sharp A}\alpha_A -\xi^{\sharp A}\underline{\alpha}_A  + 0 
		+(\sg^{-1})^{BC}\bigg{(}(\slashed{\nabla}_B\alpha)_C - \chi_{BC}\rho - \chi_B^{\sharp_2\;D}\sigma_{CD} + \zeta_B\alpha_C\bigg{)} & \\ \nonumber
		=\slashed{\textup{div}}\alpha  +  \underline{\eta}^{\sharp A}\alpha_A  +  \zeta^{\sharp A}\alpha_A  -  \slashed{\nabla}_4\rho  -  (\textup{tr}\chi)\rho  - \xi^{\sharp A}\underline{\alpha}_A  -  (^*\chi_{\square})^{\sharp A}\Sigma_A &= 0
	\end{align}
	and
	\begin{align}\label{eq:DbaraTMP}
		0 + \slashed{\nabla}_3\rho + \textit{}\eta^{\sharp A}\underline{\alpha}_A - \underline{\xi}^{\sharp A}\alpha_C + (\sg^{-1})^{BC}\bigg{(}(\slashed{\nabla}_B\underline{\alpha})_C + \underline{\chi}_{BC}\rho - \underline{\chi}_B^{\sharp_2\;D}\sigma_{CD} - \zeta_B\underline{\alpha}_C\bigg{)} & \\ \nonumber
		= \slashed{\textup{div}}\underline{\alpha}  + (\eta^{\sharp A}\cdot\underline{\alpha}_A)  - (\zeta^{\sharp A}\cdot\underline{\alpha}_A) + \slashed{\nabla}_3\rho +  (\textup{tr}\underline{\chi})\rho - (\underline{\xi}^{\sharp A}\cdot\alpha_A)  -  (^*\underline{\chi}_{\square})^{\sharp A}\cdot\Sigma_A &= 0
	\end{align}
	respectively. (\ref{eq:inhA}) gives
	\begin{align*}
		\frac{1}{2}(\slashed{\nabla}_4\underline{\alpha})_A + \underline{\eta}_A\rho - \underline{\eta}^{\sharp B}\sigma_{AB} + \frac{1}{2}\hat{\omega}\underline{\alpha}_A 
		+ \frac{1}{2}(\slashed{\nabla}_3\alpha)_A - \eta_A\rho - \eta^{\sharp B}\sigma_{AB} +\frac{1}{2} \underline{\hat{\omega}}\alpha_A & \\ \nonumber
		+ (\slashed{ g}^{-1})^{BC}\bigg{(}(\slashed{\nabla}_B\sigma)_{CA} + \frac{1}{2}\chi_{BC}\underline{\alpha}_A + \frac{1}{2}\underline{\chi}_{BC}\alpha_A - \frac{1}{2}\chi_{BA}\underline{\alpha}_C - \frac{1}{2}\underline{\chi}_{BA}\alpha_C\bigg{)}& = 0,
	\end{align*}
	which implies
	\begin{align}
		\nonumber  (\slashed{\nabla}_4\underline{\alpha})_A + (\slashed{\nabla}_3\alpha)_A - 2(\eta_A - \underline{\eta}_A)\rho + 2((^*\eta)^{\sharp_2 \; B}_A + (^*\underline{\eta})^{\sharp_2 \; B}_A)\Sigma_B & \\ \label{eq:rotsigma}
		+ \hat{\omega}\underline{\alpha}_A + \underline{\hat{\omega}}\alpha_A - 2\slashed{\textup{curl}}_A\Sigma + \textup{tr}\underline{\chi}\alpha_A + \textup{tr}\chi\underline{\alpha}_A - \underline{\chi}^{\sharp_1 B}_{\;A}\alpha_B - \chi^{\sharp_1 B}_{\;A}\underline{\alpha}_B &= 0.
	\end{align}

	\subsubsection{The complete Maxwell system}
	
	The complete system of Maxwell equations is obtained by considering the sum and difference of (\ref{eq:gradrho}) with (\ref{eq:rotsigma}), together with the (\ref{eq:RaTMP}), (\ref{eq:RbaraTMP}), (\ref{eq:DaTMP}), (\ref{eq:DbaraTMP}), and (\ref{eq:GTMP}). The equations consist of the transport equations for the extremal Maxwell components
	\begin{align}\label{eq:Talphabar}
		&\;\slashed{\nabla}_4 \underline{\alpha} \;\, + \;\, \chi_{\square}^{\sharp_2}\cdot\underline{\alpha} \;\, + \;\,  \frac{1}{2}\textup{tr}\chi \underline{\alpha} \;\, + \;\, \hat{\omega}\,\underline{\alpha}  \\ \nonumber
		= &\;\,+\;\, \slashed{\textup{curl}}\Sigma  \;\, - \;\, \slashed{\nabla}\rho \;\, - \;\, 2(^*\underline{\eta})^{\sharp_2}\cdot\Sigma\;\, - \;\, 2\underline{\eta}\,\rho \;\,+\;\, \underline{\hat{\chi}}^{\sharp}\cdot\alpha \;\,-\;\, \frac{1}{6}\textup{tr}\underline{\chi}\alpha,\\
		\label{eq:Talpha}
		&\;\slashed{\nabla}_3 \alpha \;\, + \;\, \underline{\chi}_{\square}^{\sharp_2}\cdot\alpha \;\, + \;\,  \frac{1}{2}\textup{tr}\underline{\chi} \alpha \;\, + \;\, \underline{\hat{\omega}}\,\alpha  \\ \nonumber
		= &\;\,+\;\, \slashed{\textup{curl}}\Sigma  \;\, + \;\, \slashed{\nabla}\rho  \;\, - \;\, 2(^*\eta)^{\sharp_2}\cdot\Sigma\;\, + \;\, 2\eta\,\rho  \;\,+\;\,  \hat{\chi}^{\sharp}\cdot\underline{\alpha} \;\,-\;\, \frac{1}{6}\textup{tr}\chi\underline{\alpha},
	\end{align}
	the transport equations for the middle Maxwell components
	\begin{align}\label{eq:curlalpha}
		&\; \slashed{\nabla}_4\Sigma \;\, + \;\, \chi_{\square}^{\sharp_2}\cdot\Sigma \;\, - \;\, \hat{\chi^{\sharp}}\cdot\Sigma\;\, + \;\, \frac{2}{3}(\textup{tr}\chi)\Sigma  \\ \nonumber
		= &\;\,-\;\, \slashed{\textup{curl}}\alpha \;\, + \;\, (^*\underline{\eta})^{\sharp_2}\cdot\alpha\;\, + \;\, (^*\zeta)^{\sharp_2}\cdot\alpha  \;\,+\;\, (^*\xi)^{\sharp_2}\cdot\underline{\alpha} \;\,+\;\, 2^*\chi_{\square}\rho, \\
		\label{eq:curlalphabar}
		&\; \slashed{\nabla}_3\Sigma \;\, + \;\, \underline{\chi}_{\square}^{\sharp_2}\cdot\Sigma\;\, - \;\, \hat{\underline{\chi}}^{\sharp}\cdot\Sigma \;\, + \;\, \frac{2}{3}(\textup{tr}\underline{\chi})\Sigma \\ \nonumber
		= &\;\,-\;\, \slashed{\textup{curl}}\underline{\alpha}  \;\, + \;\, (^*\eta)^{\sharp_2}\cdot\underline{\alpha}\;\, - \;\, (^*\zeta)^{\sharp_2}\cdot\underline{\alpha}  \;\,+\;\, (^*\underline{\xi})^{\sharp_2}\cdot\alpha \;\,-\;\, 2^*\underline{\chi}_{\square}\rho,
	\end{align}
	\begin{align}\label{eq:divalpha}
		&\; \slashed{\nabla}_4\rho \;\, + \;\, (\textup{tr}\chi)\rho \;\, =\;\,\quad\slashed{\textup{div}}\alpha  \;\, + \;\, (\underline{\eta},\alpha)\;\, + \;\, (\zeta,\alpha)  \;\,-\;\, (\xi,\underline{\alpha}) \;\,-\;\, (^*\chi_{\square},\Sigma),\\
		\label{eq:divalphabar}
		&\; \slashed{\nabla}_3\rho \;\, + \;\, (\textup{tr}\underline{\chi})\rho \;\, =\;\,-\;\, \slashed{\textup{div}}\underline{\alpha}  \;\, - \;\, (\eta,\underline{\alpha})\;\, + \;\, (\zeta,\underline{\alpha})  \;\,+\;\, (\underline{\xi},\alpha) \;\,-\;\, (^*\underline{\chi}_{\square},\Sigma)
	\end{align}
	and the equation
	\begin{align}\label{eq:geomconstr}
		\slashed{\textup{div}}\Sigma = 6\left[(^*\chi_{\square},\underline{\alpha}) - (^*\underline{\chi}_{\square},\alpha)\right].
	\end{align}

	\section{The Maxwell equations on Myers--Perry spacetimes}\label{Sec.The equations on a Myers--Perry spacetime}
	
	In this section, we specialize the Maxwell equations derived in Section \ref{Sec.The Maxwell equations on a general $(4+1)$-dimensional spacetime} by identifying the general spacetime $(\mathcal{M},g)$ with a Myers--Perry  exterior spacetime.

	\subsection{Myers--Perry spacetimes}\label{subsec.Myers--Perry spacetimes}
	
	\subsubsection{Definition}
	
	We start by defining a differentiable manifold with boundary
	\begin{equation*}
		\mathcal{M} \coloneqq \underbrace{\mathbb{R}}_{\bar{t}} \, \times \, \underbrace{[0,+\infty)}_{y} \, \times \,\underbrace{\mathbb{S}^3}_{(\bar{\theta}_0,\bar{\theta}_1,\bar{\theta}_2)};
	\end{equation*}
	a point $p \in \mathcal{M}$ will have coordinates $\left\{\bar{t}(p),y(p),\bar{\theta}_0(p),\bar{\theta}_1(p),\bar{\theta}_2(p)\right\}$. We call \emph{future event horizon} the boundary of $\mathcal{M}$
	\begin{equation*}
		\mathscr{H}^+ \coloneqq \partial\mathcal{M} = \left\{p\in\mathcal{M} \,|\, y(p)=0\right\},
	\end{equation*}
	and \emph{future null infinity} the (formal) hypersurface
	\begin{equation*}
		\mathscr{I}^+ \coloneqq \left\{p\in\mathcal{M} \,|\, \bar{t}(p)=+\infty\right\}.
	\end{equation*}
	We then fix three real parameters $(\mu,a,b)$ such that
	\begin{align*}
		\mu&\geq 0, & a^2 + b^2 + 2|ab| &<\mu .
	\end{align*}
	We define the positive constant
	\begin{align*}
		r_+ \coloneqq \frac{\sqrt{2}}{2}\left(\mu  - a^2 - b^2 + \sqrt{(\mu  - a^2- b^2)^2-4a^2b^2}\right)^{\frac{1}{2}}
	\end{align*}
	and we introduce the function $\bar{r} = \bar{r}(y)$ such that
	\begin{align*}
		\bar{r} : [0,+\infty) &\rightarrow [r_+,+\infty), & \bar{r}(\sqrt{2\mu }) = y(\sqrt{2\mu }).
	\end{align*}
	By using the coordinates $\left\{\bar{t}(p),\bar{r}(p),\bar{\theta}_0(p),\bar{\theta}_1(p),\bar{\theta}_2(p)\right\}$, we can introduce the smooth scalar functions
	\begin{align*}
		\mathbb{\Sigma} &\coloneqq \bar{r}^2 + a^2 \cos ^2\theta_0+b^2 \sin ^2\theta_0, & \mathbb{\Pi} & \coloneqq (\bar{r}^2+a^2)(\bar{r}^2+b^2), & \mathbb{\Delta} & \coloneqq \mathbb{\Pi} -\mu  \bar{r}^2, 
	\end{align*}
	and define the \emph{Myers--Perry metric} of parameters $(M,a,b)$ as
	\begin{align*}
		g_{\mu,a,b} \coloneqq -&\left(1-\frac{\mu }{\mathbb{\Sigma}}\right)\, d\bar{t}^2 + 2\frac{\mu }{\mathbb{\Sigma}}\, d\bar{t}\left(d\bar{r} + a\, \sin^2\bar{\theta}_0\, d\bar{\theta}_1 + b\, \cos^2\bar{\theta}_0\, d\bar{\theta}_2 \right)  \\ \nonumber
		+& \left(1+\frac{\mu }{\mathbb{\Sigma}}\right)\,\left(d\bar{r}+ a\, \sin^2\bar{\theta}_0\, d\bar{\theta}_1 + b\, \cos^2\bar{\theta}_0\, d\bar{\theta}_2\right)^2  \\ \nonumber
		+& \mathbb{\Sigma}\, d\bar{\theta}_0^2 + (r^2+ a^2) \sin^2\bar{\theta}_0\, d\bar{\theta}_1^2 - \left(a\, \sin^2\bar{\theta}_0d\bar{\theta}_1 + b\, \cos^2\bar{\theta}_0d\bar{\theta}_2\right)^2 + (r^2+ b^2)\cos^2\bar{\theta}_0\, d\bar{\theta}_2^2.
	\end{align*}
	The metric $g_{\mu,a,b}$ is smooth over the whole manifold $\mathcal{M}$, including at the event horizon. We define the pair $(\mathcal{M},g_{\mu,a,b})$ as the \emph{Myers--Perry exterior manifold}, which can be checked to be a Lorentzian manifold satisfying the Einstein vacuum equations $Ric(g_{\mu,a,b}) = 0$.
	
	By introducing Boyer--Lindquist-type coordinates
	\begin{align*}
		t&\in \mathbb{R} & r &\in (r_+,+\infty), & \left\{\theta_0,\,\theta_1,\,\theta_2\right\}&\in \mathbb{S}^3
	\end{align*}
	such that
	\begin{align*}
		d\bar{t} &= dt + \frac{\mu }{\mathbb{\Delta}}r^2dr , &
		d\bar{r} &= dr, \\
		d\bar{\theta}_0 &= d\theta_0, &
		d\bar{\theta}_1 &= d\theta_1 + a\, \frac{r^2 + b^2}{\mathbb{\Delta}}dr , &
		d\bar{\theta}_2  &= d\theta_2 + b\, \frac{r^2 + a^2}{\mathbb{\Delta}}dr,
	\end{align*}
	we can express the Myers--Perry metric in the standard form
	\begin{align*}
		g_{\mu,a,b} = -&dt^2 + \frac{\mu }{\mathbb{\Sigma}}(dt + a\, \sin^2\theta_0d\theta_1 + b\, \cos^2\theta_0d\theta_2)^2 + \frac{r^2\mathbb{\Sigma}}{\mathbb{\Delta}}dr^2 \\ \nonumber
		+ &\mathbb{\Sigma}d\theta_0^2 + (r^2+a^2)\sin^2\theta_0d\theta_1^2 + (r^2+b^2)\sin^2\theta_0d\theta_2^2.
	\end{align*}
	For $a=b=0$, the Myers--Perry metric reduces to the metric
	\begin{equation*}
		g_{\mu} = -(1-\hirami) dt^2 + (1-\hirami)^{-1}dr^2 + r^2 d\Omega_{(3)}^2.
	\end{equation*}
	where $d\Omega_{(3)}^2$ denotes the round metric on the unit $3$-sphere and
	\begin{align*}
		&\hirami \coloneq \frac{\mu }{r^2}.
	\end{align*}
	
	We observe that the event horizon of $g_{\mu}$ is located at $r = r_+ = \sqrt{\mu }$. We refer to the metric $g_{\mu}$ as the Schwarzschild--Tangherlini metric and to the pair $(\mathcal{M},g_{\mu})$ as the \emph{Schwarzschild--Tangherlini exterior manifold}. 
	
	In double null Eddington--Finkelstein coordinates $\left\{u, \, v, \, \left\{\theta_A\right\}_{A=0}^2\right\}$ such that
	\begin{align*}
		u&\in (-\infty,\infty), & v&\in (-\infty,\infty), \\
		u&\coloneqq t - r_{*}, & v&\coloneqq t + r_{*},
	\end{align*}
	with tortoise coordinate $r_{*}$ satisfying
	\begin{equation*}
		\frac{dr_{*}}{dr} = \frac{1}{1-\hirami} ,
	\end{equation*}
	the metric $g_{\mu}$ reads
	\begin{equation*}
		g_{\mu} = -\left(1-\hirami\right)dudv + r^2(u,v)d\Omega_{(3)}^2.
	\end{equation*}
	For future convenience, we define the null cones
	\begin{align*}
		C_{u_1}&\coloneq \{u=u_1\}\times \{v\geq v_0\}\times \mathbb{S}^3  & \underline{C}_{v_1}&\coloneq \{u\geq u_0\}\times \{v =v_1\}\times \mathbb{S}^3
	\end{align*}
	for any given $(u_0,v_0)$ and $u_1\geq u_0$, $v_1\geq v_0$.

	\subsubsection{The algebraically special frame}
	
	We define the null vector fields
	\begin{align*}
		&e_4^{MP} \coloneqq \frac{1}{r^2\mathbb{\Sigma}}\left[\mathbb{\Pi}\,\partial_t \,+\,  \left(\mathbb{\Pi} - \mu  r^2\right)\,\partial_r \,-\,\mathbb{\Pi} \frac{a}{r^2 + a^2}\, \partial_{\theta_1} \,-\,\mathbb{\Pi} \frac{b}{r^2 + b^2}\,\partial_{\theta_2}\right] ,\\
		&e_3^{MP}  \coloneqq \frac{1}{r^2\mathbb{\Sigma}}\left[\mathbb{\Pi}\,\partial_t \,-\,  \left(\mathbb{\Pi} - \mu  r^2\right)\,\partial_r \,-\,\mathbb{\Pi} \frac{a}{r^2 + a^2}\, \partial_{\theta_1} \,-\,\mathbb{\Pi} \frac{b}{r^2 + b^2}\,\partial_{\theta_2}\right],
	\end{align*}
	which are regular and non-degenerate everywhere on $\mathcal{M}$, including on $\mathscr{H}^+$. One can complete $e_3^{MP},\, e_4^{MP}$ to a null frame, which we call the \emph{algebraically special frame} of the Myers--Perry metric. One example is paring $e_3^{MP},\, e_4^{MP}$ with the spacelike vector fields
	\begin{align*}
		e_0^{MP}  & \coloneqq \frac{1}{\sqrt{\mathbb{\Sigma}}}\,\partial_{\theta_0}, \\
		e_1^{MP}  & \coloneqq \frac{\mathbb{\Pi}}{(\mathbb{\Pi} - \mu  r^2)\sin\theta_0\sqrt{r^2+a^2cos\theta_0}}\bigg{\{}\bigg{[}-\frac{b}{b^2+r^2}\frac{a b \mu   \sin ^2\theta_0 \cos ^2\theta_0}{ \mathbb{\Sigma}}\\
		&\;\;  +\frac{a \mu   \sin ^2\theta_0}{\mathbb{\Sigma}} - \frac{a}{a^2+r^2} \left(\frac{a^2 \mu   \sin ^4\theta_0}{\mathbb{\Sigma}}+\left(a^2+r^2\right) \sin ^2\theta_0\right)\bigg{]} \, \partial_{t} \\
		&\;\;+\,\left[\left(1-\frac{\mu }{\mathbb{\Sigma}}\right)  + \frac{a}{a^2+r^2}\frac{a \mu   \sin ^2\theta_0}{\mathbb{\Sigma}} + \frac{b}{b^2+r^2}\frac{b \mu   \sin ^2\theta_0}{\mathbb{\Sigma}}\right]\,\partial_{\theta_1}\bigg{\}}
	\end{align*}
	and $e_2^{MP}$ such that its non-trivial coordinate components are\footnote{We omit the coordinate form of the vector field, which is fully explicit but quite cumbersome (and not particularly relevant for what follows).}
	\begin{align*}
		(e_2^{MP} )^i &\coloneqq N\, \epsilon^i_{jk} (e_3^{MP} )^j(e_1^{MP} )^k, & i,j,k &\in \{t,\,\theta_1,\,\theta_2\},
	\end{align*} 
	with $N$ a suitable renormalization factor such that $g(e_2^{MP} \, , \, e_2^{MP}) = 1$. The horizontal distribution associated to the algebraically special frame is a non-integrable distribution with local basis $(e_0^{MP},e_1^{MP},e_2^{MP})$.
	
	We compute the connection coefficients of the Myers--Perry metric relative to the algebraically special frame (with the special choice of horizontal frame vectors above), which read
	\begin{align*}
		\textup{tr}\chi &= \frac{2 \left[\left(a^2+r^2\right) \left(b^2+r^2\right)-\mu   r^2\right] \left[a^2+(a-b) (a+b) \cos \left(2 \theta_0\right)+b^2+6 r^2\right]}{r^3 \left[a^2+(a-b) (a+b) \cos \left(2 \theta_0\right)+b^2+2 r^2\right]^2},\\
		\textup{tr}\underline{\chi} &= -\frac{4 r}{a^2+(a-b) (a+b) \cos \left(2 \theta_0\right)+b^2+2 r^2}-\frac{1}{r},
	\end{align*}
	\begin{align*}
		\hat{\chi}_{01} &= \hat{\chi}_{02} = \hat{\underline{\chi}}_{01} = \hat{\underline{\chi}}_{02} = 0,\\
		\hat{\chi}_{12} &= -\frac{2 \sqrt{2} a b \sin \left(2 \theta_0\right)  \left[\left(a^2+r^2\right) \left(b^2+r^2\right)-\mu   r^2\right] \sqrt{a^2 \cos \left(2 \theta_0\right)+a^2+2 r^2}}{r^2 \left\{\left(a^2 \cos\left( 2\theta_0\right)+a^2+2 r^2\right)
			\left[a^2+(a-b) (a+b) \cos \left(2 \theta_0\right)+b^2+2 r^2\right]\right\}^{3/2}},\\
		\hat{\underline{\chi}}_{12} &= \frac{\sqrt{2} a b \sin \left(2 \theta_0 \right)}{\sqrt{a^2 \cos\left(2\theta_0\right)+a^2+2 r^2} \sqrt{\left(a^2 \cos \left(2 \theta_0\right)+a^2+2 r^2\right) \left[a^2+(a-b) (a+b) \cos \left(2 \theta_0\right)+b^2+2 r^2\right]}},
	\end{align*}
	\begin{align*}
		\chi_{\square \; 01} &= -\frac{4 a \cos\theta_0 \left[\left(a^2+r^2\right) \left(b^2+r^2\right)-\mu   r^2\right]}{r^2 \sqrt{a^2 \cos\left( 2 \theta_0\right)+a^2+2 r^2} \left[a^2+(a-b) (a+b) \cos \left(2 \theta_0\right)+b^2+2 r^2\right]^{3/2}}, \\
		\chi_{\square \; 02} &= -\frac{1}{r \left[a^2+(a-b) (a+b) \cos \left(2 \theta_0\right)+b^2+2 r^2\right]^{3/2} }\cdot\\
		&\quad\cdot\frac{4 \sqrt{2} b \sin\theta_0 \left(\left(a^2+r^2\right) \left(b^2+r^2\right)-\mu   r^2\right)}{\sqrt{\left(a^2 \cos \left(2 \theta_0\right)+a^2+2
				r^2\right) \left[a^2+(a-b) (a+b) \cos \left(2 \theta_0\right)+b^2+2 r^2\right]}},\\
		\chi_{\square \; 12} &= 0, \\
		\underline{\chi}_{\square \; 01} &= -\frac{2 a \cos\theta_0}{\sqrt{a^2 \cos \left(2 \theta_0\right)+a^2+2 r^2} \sqrt{a^2+(a-b) (a+b) \cos \left(2 \theta_0\right)+b^2+2 r^2}}, \\
		\underline{\chi}_{\square \; 02} &=-\frac{1}{\sqrt{a^2+(a-b) (a+b) \cos \left(2 \theta_0\right)+b^2+2 r^2}}\cdot\\
		&\quad\cdot\frac{2 \sqrt{2} b r \sin\theta_0}{ \sqrt{\left(a^2 \cos \left(2 \theta_0\right)+a^2+2 r^2\right) \left[a^2+(a-b) (a+b) \cos \left(2 \theta_0\right)+b^2+2 r^2\right]}},\\
		\underline{\chi}_{\square \; 12} &= 0,
	\end{align*}
	\begin{align*}
		\xi &=0, &\underline{\xi} &= 0,
	\end{align*}
	\begin{align*}
		\eta_0 &= \frac{\sqrt{2} \left(b^2-a^2\right) \sin \left(2 \theta_0\right)}{\left[a^2+(a-b) (a+b) \cos \left(2 \theta_0\right)+b^2+2 r^2\right]^{3/2}}, \\
		\eta_1 &= -\frac{2 \sqrt{2} a \left(b^2+r^2\right) \sin\theta_0}{r \sqrt{a^2 \cos \left(2 \theta_0\right)+a^2+2 r^2} \left[a^2+(a-b) (a+b) \cos \left(2 \theta_0\right)+b^2+2 r^2\right]},\\
		\eta_2 &= \frac{2 b \cos\theta_0 \left(a^2 \cos \left(2 \theta_0\right)+a^2+2 r^2\right) \left[a^4+a^2 \left(b^2+4 r^2\right)+a^2 (a-b) (a+b) \cos \left(2 \theta_0\right)+2 r^4\right]}{r^2 \left\{\left(a^2 \cos \left(2 \theta_0\right)+a^2+2 r^2\right)
			\left[a^2+(a-b) (a+b) \cos\left(2 \theta_0\right)+b^2+2 r^2\right]\right\}^{3/2}},
	\end{align*}
	\begin{align*}
		\underline{\eta}_0 &= \frac{\sqrt{2} \left(b^2-a^2\right) \sin \left(2 \theta_0\right)}{\left[a^2+(a-b) (a+b) \cos \left(2 \theta_0\right)+b^2+2 r^2\right]^{3/2}}, \\
		\underline{\eta}_1 &= \frac{2 \sqrt{2} a \left(b^2+r^2\right) \sin\theta_0}{r \sqrt{a^2 \cos \left(2 \theta_0\right)+a^2+2 r^2} \left[a^2+(a-b) (a+b) \cos \left(2 \theta_0\right)+b^2+2 r^2\right]},\\
		\underline{\eta}_2 &= -\frac{2 b \cos\theta_0 \left(a^2 \cos \left(2 \theta_0\right)+a^2+2 r^2\right) \left[a^4+a^2 \left(b^2+4 r^2\right)+a^2 (a-b) (a+b) \cos \left(2 \theta_0\right)+2 r^4\right]}{r^2 \left\{\left(a^2 \cos \left(2 \theta_0\right)+a^2+2 r^2\right)
			\left[a^2+(a-b) (a+b) \cos \left(2 \theta_0\right)+b^2+2 r^2\right]\right\}^{3/2}},
	\end{align*}
	\begin{equation*}
		\zeta = \eta,
	\end{equation*}
	\begin{align*}
		\hat{\omega} &= -\frac{4 \left[a^4 b^2+(a-b) (a+b) \cos \left(2 \theta_0\right) \left(a^2 b^2-r^4\right)+a^2 \left(b^4+4 b^2 r^2+r^4\right)+r^4 \left(b^2-2 \mu  \right)\right]}{r^3 \left[a^2+(a-b) (a+b) \cos \left(2 \theta_0\right)+b^2+2
			r^2\right]^2},\\
		\hat{\underline{\omega}} &= 0.
	\end{align*}
	The following identities hold
	\begin{align*}
		\textup{tr}\chi &= \frac{\grad_4(r\mathbb{\Sigma})}{r\mathbb{\Sigma}}, &
		\textup{tr}\underline{\chi} &= \frac{\grad_3(r\mathbb{\Sigma})}{r\mathbb{\Sigma}}, &\eta + \underline{\eta} &=  \frac{\grad(r\mathbb{\Sigma})}{r\mathbb{\Sigma}},
	\end{align*}
	\begin{align*}
		(\eta,\eta) - (\underline{\eta},\underline{\eta}) = 0, &
		&\di(\eta-\underline{\eta}) = 0.
	\end{align*}
	\begin{remark}
		We observe that our choice of scaling of $e_3^{MP},\, e_4^{MP}$ is fixed by imposing that the both vector fields are regular and non-degenerate everywhere on $\mathcal{M}$, including at $\mathscr{H}^+$, and that $e^{MP}_3$ is a geodesic vector field, i.e. $\nabla_3e^{MP}_3 = 0$ (which can be checked by using $\underline{\xi}=0$ and $\hat{\underline{\omega}} = 0$).
	\end{remark}
	\begin{remark}
		It can be easily shown that the fact that $\chi_{\square}$, $\underline{\chi}_{\square}$ are non-trivial quantities is equivalent to the property that the horizontal distribution associated to the algebraically special frame is non-integrable.
	\end{remark}
	\begin{remark}
		We observe the both $\hat{\chi}$ and $\hat{\underline{\chi}}$ are non-trivial quantities. One may compare this property with the vanishing of the shears of the Kerr metric with respect to its algebraically special frame (see \cite{Benomio2025}).
	\end{remark}
	For $a=b=0$, the algebraically special frame reduces to the null frame $\mathcal{N}_{ST} \coloneqq \left\{e_{I}^{ST}\right\}$ such that
	\begin{align*}
		e_3^{ST} & =  (1-\hirami)^{-1}\partial_t - \partial_r = (1-\hirami)^{-1}\partial_u , &
		e_4^{ST} &=\partial_t +  (1-\hirami)\partial_r = \partial_v , &
		e_A^{ST} &= \partial_{\theta_A}.
	\end{align*}
	The horizontal distribution $\mathfrak{D}_{\mathcal{N}_{ST}}$ is \emph{integrable} and corresponds to the tangent bundle to the $3$-spheres $\mathbb{S}^3_{u,v}$ of fixed $u$ and $v$. The connection coefficients become
	\begin{align*}
		& \chi= \frac{1-\hirami}{r}\slashed{ g}, &
		& \underline{\chi} = -\frac{1}{r}\slashed{ g}, \\
		& \chi_{\square} = \underline{\chi}_{\square} = 0, &
		& \hat{\chi} = \underline{\hat{\chi}} = 0,\\
		& \textup{tr}\chi= 3\frac{1-\hirami}{r} &
		& \textup{tr}\underline{\chi} = -\frac{3}{r}, \\
		& \hat{\omega} = 2\frac{\hirami}{r}, &
		& \hat{\underline{\omega}} = 0, \\
		& \eta = \underline{\eta} = \xi = \underline{\xi} = \zeta = 0. \\
	\end{align*}
	For future convenience, we introduce the auxiliary null frame
	\begin{equation}\label{eq:frameLUL}
		\mathcal{N}_{L\UL} \coloneqq \left\{\UL,\,L,\,\partial_{\theta_0},\,\partial_{\theta_1},\,\partial_{\theta_2}\right\},
	\end{equation}
	where $ \UL\coloneqq{\partial_u}$ and $L\coloneqq{\partial_v}$.\footnote{We note that the frame $\mathcal{N}_{L\UL}$ does not satisfy some of the identities that we prescribed for null frames in Section \ref{Subsec.Preliminaries}. For instance, we have $g( L \, , \, \UL ) = -2(1-\hirami)\neq -2$. Moreover, the vector field $\UL$ is \emph{not} regular at the event horizon. Nonetheless, away from the event horizon, one has $\mathfrak{D}_{\mathcal{N}_{ST}} = \mathfrak{D}_{\mathcal{N}_{L\UL}}$.}
	
	\subsection{The system of equations}
	
	We specialize the equations (\ref{eq:Talphabar})-(\ref{eq:geomconstr}) by identifying the general spacetime $(\mathcal{M},g)$ and null frame $\mathcal{N}$ with a Myers--Perry exterior spacetime $(\mathcal{M},g_{\mu,a,b})$ and its algebraically special frame. For future convenience, we write the equations for suitably rescaled Maxwell components. By defining $\mathbb{M} \coloneqq r\mathbb{\Sigma}$ and the rescaled Maxwell unknowns 
	
	\begin{align*}
		\mathfrak{a} &\coloneqq \mathbb{M}^{\frac{2}{3}} \alpha, & \underline{\mathfrak{a}} &\coloneqq \mathbb{M}^{\frac{2}{3}} \underline{\alpha}, & \mathfrak{s} &\coloneqq \mathbb{M}^{\frac{2}{3}} \Sigma, & \mathfrak{r} &\coloneqq \mathbb{M} \rho, &
	\end{align*}
	we write the system of Maxwell equations as
	\begin{align}
		\label{eq:RMPT3A}	\grad_3 \mathfrak{a} + \left(\underline{\chi}_{\square}^{\sharp_2} - \frac{1}{6}\textup{tr}\underline{\chi}\right)\cdot\mathfrak{a} = \rot \mathfrak{s} + \mathbb{M}^{-\frac{1}{3}}\grad \mathfrak{r} - \frac{2}{3}\prescript{*}{}{}{\left(4\eta-\eb\right)}^{\sharp_2}\cdot\mathfrak{s} + \left(\eta-\underline{\eta}\right)\mathbb{M}^{-\frac{1}{3}}\mathfrak{r} &\\ \nonumber
		+\left(\hat{\chi}^{\sharp} - \frac{1}{6}\textup{tr}\chi\right)\cdot\underline{\mathfrak{a}}, &\\
		\label{eq:RMPT4AB}	\grad_4 \underline{\mathfrak{a}} + \left(\chi_{\square}^{\sharp_2} - \frac{1}{6}\textup{tr}\chi +  \hat{\omega}\right)\cdot\underline{\mathfrak{a}} = \rot \mathfrak{s} - \mathbb{M}^{-\frac{1}{3}}\grad \mathfrak{r} - \frac{2}{3}\prescript{*}{}{}{\left(4\eb-\eta\right)}^{\sharp_2}\cdot\mathfrak{s} + \left(\eta-\underline{\eta}\right)\mathbb{M}^{-\frac{1}{3}}\mathfrak{r} &\\ \nonumber
		+\left(\hat{\underline{\chi}}^{\sharp} - \frac{1}{6}\textup{tr}\underline{\chi}\right)\cdot\mathfrak{a},&
	\end{align}
	\begin{align}
		\label{eq:RMProtA}	\grad_4\mathfrak{s} + \left(\cs-\ch\right)^{\sharp_2}\cdot\mathfrak{s} &=-\rot \mathfrak{a} + \frac{1}{3}\prescript{*}{}{}{\left(\eta+\eb\right)}^{\sharp_2}\cdot\mathfrak{a}  + 2\prescript{*}{}{}{\cs}\mathbb{M}^{-\frac{1}{3}}\mathfrak{r},\\
		\label{eq:RMProtAB}	\grad_3\mathfrak{s} + \left(\cbs-\cbh\right)^{\sharp_2}\cdot\mathfrak{s} &= -\rot \underline{\mathfrak{a}} - \frac{2}{3}\prescript{*}{}{}{\left(\eta+\eb\right)}^{\sharp_2}\cdot\underline{\mathfrak{a}}  - 2\prescript{*}{}{}{\cbs}\mathbb{M}^{-\frac{1}{3}}\mathfrak{r}, 
	\end{align}
	\begin{align}
		\label{eq:RMPdivA}	-\mathbb{M}^{-\frac{1}{3}}\grad_4\mathfrak{r} &=-\di \mathfrak{a} - \frac{1}{3}\left(\eta+\eb,\mathfrak{a}\right)  + \left(\prescript{*}{}{}{\cs},\mathfrak{s}\right),\\
		\label{eq:RMPdivAB}	 \mathbb{M}^{-\frac{1}{3}}\grad_3\mathfrak{r}  &= -\di \underline{\mathfrak{a}} +\frac{2}{3}\left(\eta+\eb,\underline{\mathfrak{a}}\right) - (\prescript{*}{}{}{\cbs},\mathfrak{s}),
	\end{align}
	\begin{equation}
		\label{eq:RMPdivS}	\di\mathfrak{s} = \frac{2}{3}\left(\eta + \eb,\mathfrak{s}\right) - 6\left[(\prescript{*}{}{}{\cbs},\mathfrak{a}) - \left(\prescript{*}{}{}{\cs},\underline{\mathfrak{a}}\right)\right].
	\end{equation}

	\subsubsection{The $a=b=0$ case}\label{Subsubsec.The equations on a Schwarzschild--Tangherlini spacetime}

	In the $a=b=0$ case, the system of Maxwell equations takes the form (here we write the connection coefficients explicitly)
	\begin{align}
		\label{eq:ATransST}	\frac{1}{r}\slashed{\nabla}_{3}(r\alpha) - \frac{1}{2r}\alpha = \left(\slashed{\textup{curl}}\Sigma + \grad\rho\right)  -\frac{(1-\hirami)}{2r}\ab, & \\
		\label{eq:ABTransST}	\frac{1}{r}\slashed{\nabla}_{4}(r\ab) + \frac{2}{r}\hirami\ab + \frac{1}{2r}(1-\hirami)\ab  =  \left(\slashed{\textup{curl}}\Sigma - \grad\rho\right) + \frac{1}{2r}\alpha, & \\
		\label{eq:AcurlST}	\slashed{\nabla}_4\Sigma  + 2\frac{(1-\hirami)}{r}\Sigma = -\slashed{\textup{curl}}\alpha,& \\
		\label{eq:ABcurlST}	\slashed{\nabla}_{3}\Sigma - \frac{2}{r}\Sigma = -\slashed{\textup{curl}}\ab, & \\
		\label{eq:AdivST}	\slashed{\nabla}_{4}\rho + 3\frac{(1-\hirami)}{r}\rho = \slashed{\textup{div}}\alpha, &\\
		\label{eq:ABdivST} \slashed{\nabla}_{3}\rho - \frac{3}{r}\rho =  - \slashed{\textup{div}}\ab, &\\
		\label{eq:GeomST}	\slashed{\textup{div}}\Sigma = 0 .&
	\end{align}
	With respect to the auxiliary frame \eqref{eq:frameLUL}, the Maxwell equations read
	\begin{align}
		\label{eq:PasqAlpha} \frac{1}{r}\slashed{\nabla}_{\underline{L}}(r\alpha) + \frac{(1-\hirami)}{2r}[(1-\hirami)\underline{\alpha}-\alpha] = (1-\hirami)\left(\slashed{\textup{curl}}\Sigma + \grad\rho\right),  & \\
		\slashed{\nabla}_L\Sigma + 2\frac{(1-\hirami)}{r}\Sigma = -\slashed{\textup{curl}}\alpha,& \\
		\slashed{\nabla}_{L}\rho + 3\frac{(1-\hirami)}{r}\rho = \slashed{\textup{div}}\alpha, &\\
		\label{eq:PasqAlphaBar}\frac{1}{r}\slashed{\nabla}_{L}(r(1-\hirami)\underline{\alpha}) + \frac{(1-\hirami)}{2r}[(1-\hirami)\underline{\alpha}-\alpha] = (1-\hirami)\left(\slashed{\textup{curl}}\Sigma - \grad\rho\right),  & \\
		\slashed{\nabla}_{\underline{L}}\Sigma - 2\frac{(1-\hirami)}{r}\Sigma = -\slashed{\textup{curl}}((1-\hirami)\underline{\alpha}), & \\
		\slashed{\nabla}_{\underline{L}}\rho - 3\frac{(1-\hirami)}{r}\rho = -\slashed{\textup{div}}((1-\hirami)\underline{\alpha}), &\\
		\label{eq:newMaxwell}	\slashed{\textup{div}}\Sigma = 0& .
	\end{align}
	
	\begin{remark}
		The system of Maxwell equations \eqref{eq:ATransST}--\eqref{eq:GeomST} admits stationary solutions, which are fully characterised by the one-parameter family of solutions
		\begin{align*}
			\rho_{\textup{stat}}&=\frac{\mathfrak{q}}{r^3}, & \Sigma_{\textup{stat}}&=0 , & \alpha_{\textup{stat}}&=0 , & \underline{\alpha}_{\textup{stat}}&=0 ,
		\end{align*}
		with $\mathfrak{q}\in\mathbb{R}$.
	\end{remark}
	In Appendix \ref{Appendix D}, we prove that solutions to the equations \eqref{eq:ATransST}--\eqref{eq:GeomST} satisfy the decoupled wave equations with potential
	\begin{align} \label{eq:FISigma}
		\left( -\grad_3\grad_4 + \slashed{\Delta} - \frac{11+\hirami}{4r^2} \right)(\grad(r^{\frac{7}{2}}\rho)) &= 0, & \left( -\grad_3\grad_4 + \slashed{\Delta} - \frac{7+5\hirami}{4r^2} \right)(r^{\frac{5}{2}}\Sigma) &= 0
	\end{align}
	for $\rho$ and $\Sigma$. The equations \eqref{eq:FISigma} can be multiplied by $(1-\hirami)$ and recast into the form
	\begin{align}
		\left(-\grad_{\underline{L}}\grad_L + (1-\hirami)\slashed{\Delta} - (1-\hirami) \frac{11+\hirami}{4r^2} \right)(\grad(r^{\frac{7}{2}}\rho))& = 0, \label{eq:FI_rho}\\ 
		\left(-\grad_{\underline{L}}\grad_L + (1-\hirami)\slashed{\Delta} - (1-\hirami)\frac{7+5\hirami}{4r^2} \right)(r^{\frac{5}{2}}\Sigma)& = 0 . \label{eq:FI_sigma}
	\end{align}

	\section{The main theorem}\label{Sec.Main Result: Statement and Comments}

	In this section, we state our main result. To this end, we first introduce the relevant energy norms. From now on, the paper considers the $a=b=0$ case.

	\subsection{Energy fluxes}\label{Subsec.Energy fluxes for a Fackerell--Ipser equations}

\begin{figure}
		\centering
		\begin{tikzpicture}[scale=3]

			\coordinate (O) at ( -1, 0); 
			\coordinate (S) at ( 0,-1); 
			\coordinate (N) at ( 0, 1); 
			\coordinate (E) at ( 1, 0); 
			\draw[thick] (N) -- (E) -- (S) -- (O) -- cycle;
			
			\coordinate (Z) at (-1,1);
			\draw[name path = top, thick, decorate,decoration={zigzag,aspect=0,segment length=5.9mm}] (Z) -- (N);

			\coordinate (n) at (0,0.5);
			\coordinate (e) at (0.5,0);
			\coordinate (s) at (0,-0.5);
			\coordinate (o) at (-0.5,0);
			
			\coordinate (so) at (-0.25,-0.75);
			\coordinate (os) at (-0.75,-0.25);
			\coordinate (no) at (-0.25,0.75);
			\coordinate (on) at (-0.75,0.25);
			\coordinate (se) at (0.25,-0.75);
			\coordinate (es) at (0.75,-0.25);
			\coordinate (ne) at (0.25,0.75);
			\coordinate (en) at (0.75,0.25);

			\draw[very thin] (se) -- (on);
			\draw[very thin] (so) -- (en);
			\draw[very thin,dashed] (es) -- (no);
			\draw[very thin,dashed] (os) -- (ne);

			\newcommand{\scri}{\mathscr{I}} 
			\node[right] at (E) {\normalsize{$i^0$}};
			\node[above] at (N) {\normalsize{$i^+$}};
			\node[below] at (S) {\normalsize{$i^-$}};
			\node[above right] at (0.5,0.5) {\normalsize{$\scri^+$}};
			\node[below right] at (0.5,-0.5) {\normalsize{$\scri^-$}};
			
			\node[above left] at (-0.5,0.5) {\normalsize{$\mathcal{H}^+$}};
			\node[below left] at (-0.5,-0.5) {\normalsize{$\mathcal{H}^-$}};

			\node[right] at (0.25,-0.75) {\scriptsize{$v=v_1$}};
			\node[left] at (-0.25,-0.75)  {\scriptsize{$u=u_1$}};
			\node[right] at (0.75,-0.25) {\scriptsize{$v=v_2$}};
			\node[left] at (-0.75,-0.25) {\scriptsize{$u=u_2$}};

			\draw[ultra thick] (s)--(e);
			\draw[ultra thick] (s)--(o);
			
			\draw[thin,->,decorate,decoration={snake}] (-0.350,-0.350) to (-0.120,-0.120);
			\draw[thin,->,decorate,decoration={snake}] (0.350,-0.350) to (0.120,-0.120);
			
			\node[left] at (-0.080,-0.425) {\tiny{$\mathcal{S}_{v_1}^N(u_1,u_2)$}};
			\node[right] at (0.080,-0.425) {\tiny{$\mathcal{S}_{u_1}^T(v_1,v_2)$}};

			\tikzset{declare function={
					T(\t,\r)  = \fpeval{1/pi*(atan(\t+\r) + atan(\t-\r))};
					R(\t,\r)  = \fpeval{1/pi*(atan(\t+\r) - atan(\t-\r))};
			}}

			\draw[name path = bottom, ultra thin, transparent] (O) -- (N) -- (-1,1);
			\tikzfillbetween[of=top and bottom]{blue, opacity=0.1};

		\end{tikzpicture}
		\caption{Penrose diagram of the Schwarzschild--Tangherlini exterior manifold with pictorial representation of the energy fluxes.}
		\label{fig:Penrose1}
	\end{figure}
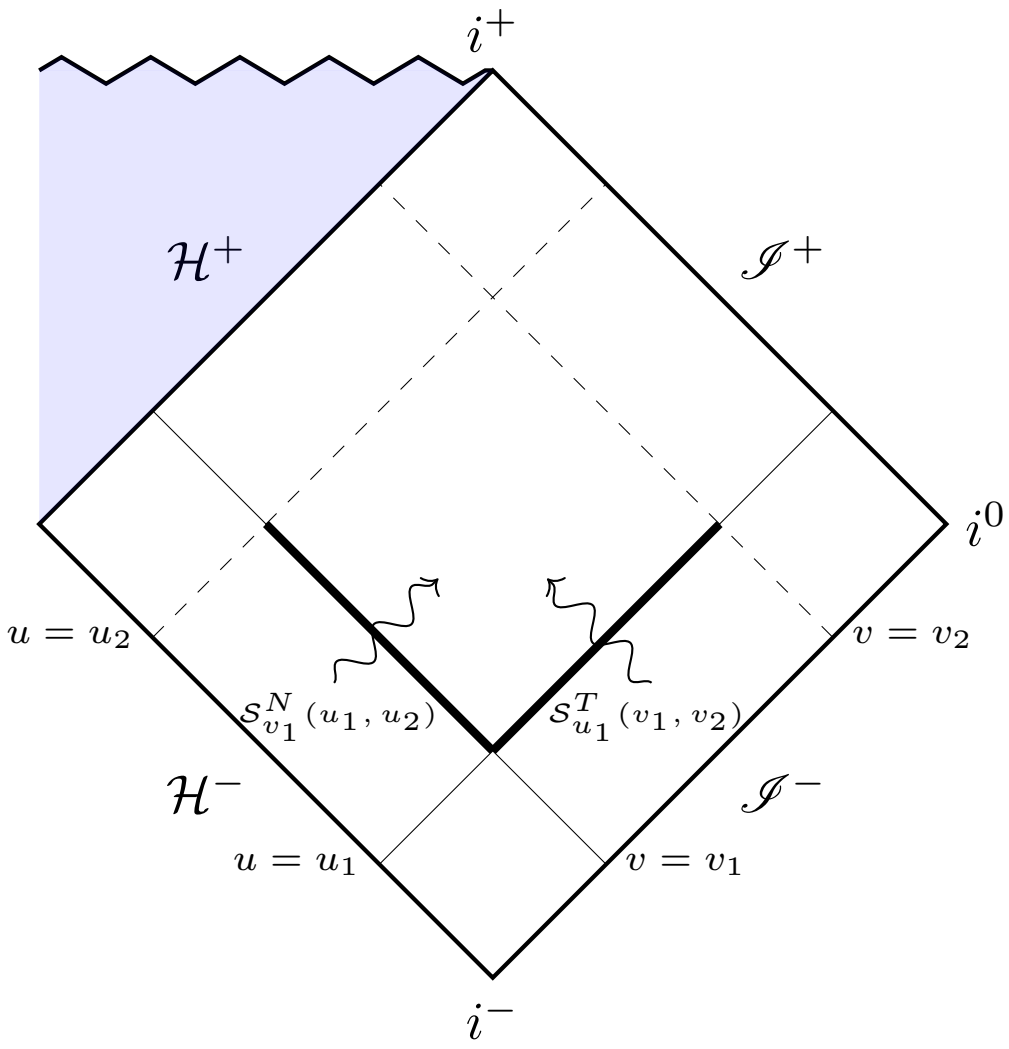

	Let
	\begin{align} \label{eq:FiSigmaDef}
		\Phi_{\Sigma} &\coloneqq r^{\frac{5}{2}}\Sigma, &
		\Phi_{\rho} &\coloneqq \grad(r^{\frac{7}{2}}\rho)
	\end{align}
	and
	\begin{align*}
		V_{\Sigma} &\coloneqq \frac{7+5\hirami}{4r^2}, & V_{\rho} &\coloneqq \frac{11+\hirami}{4r^2}.
	\end{align*}
	For $\Phi=\{ \Phi_{\rho},\Phi_{\Sigma}\}$ and $V=\{(1-\hirami)V_{\rho},(1-\hirami)V_{\Sigma} \}$, we define the \textit{T-energy fluxes} as
	\begin{align}
		\label{eq:TfluxU}	\mathcal{S}^T_{u^{\circ}}[\Phi;(v_1,v_2)] &\coloneqq \int_{v_1}^{v_2}\int_{\mathbb{S}^3}\bigg{\{}|\grad_L\Phi|^2 + \frac{1-\hirami}{r^2}|r\grad\Phi|^2 + V|\Phi|^2\bigg{\}}(u^{\circ},v,\omega)\,dv\,d\Omega(\omega), \\
		\label{eq:TfluxV}	\mathcal{S}^T_{v^{\circ}}[\Phi;(u_1,u_2)] &\coloneqq \int_{u_1}^{u_2}\int_{\mathbb{S}^3}\bigg{\{}|\grad_{\UL}\Phi|^2 + \frac{1-\hirami}{r^2}|r\grad\Phi|^2 + V|\Phi|^2\bigg{\}}(u,v^{\circ},\omega)\,du\,d\Omega(\omega).
	\end{align}
	We define the \textit{red-shift energy flux} as
	\begin{equation}
		\label{eq:TfluxN} \mathcal{S}^N_{v^{\circ}}[\Phi;(u_1,u_2)] \coloneqq \int_{u_1}^{u_2}\int_{\mathbb{S}^3}\bigg{\{}
		(1-\hirami)^{-1}|\grad_{\UL}\Phi|^2 + \frac{1-\hirami}{r^2}|r\grad\Phi|^2+ V|\Phi|^2\bigg{\}}(u,v^{\circ},\omega)\,du\,d\Omega(\omega)
	\end{equation}
	and the asymptotic energy flux
	\begin{equation}\label{eq:TfluxINF}	\mathcal{S}^{\infty}[\Phi;(u_1,v_1)] \coloneq 	\mathcal{S}^{T}_{u_1}[\Phi;(v_1,\infty)] + 	\mathcal{S}^{N}_{v_1}[\Phi;(u_1,\infty)].
	\end{equation} 
	See Figure \ref{fig:Penrose1}. We note that the energy flux \eqref{eq:TfluxV} is degenerate at the event horizon $\mathscr{H}^+$. For $R>r_+$, we define the additional energy flux
	\begin{equation*}
		F_2^{\Phi}(t)\coloneqq \int_{\{u=u(t,R)\}\cap\{r\geq R\}}r^2|\nal\Phi|^2 dvd\Omega
	\end{equation*}
	and the higher-order energy flux
	\begin{align}
		\| \Phi\|_{\nabla}(u,v) \coloneqq F_2^{\Phi}(t(u,v)) +\mathcal{S}^{\infty}[\Phi;(u,v)] + F_2^{\grad_T\Phi}(t(u,v))   & \\ \nonumber +\mathcal{S}^{\infty}[\grad_T\Phi;(u,v)] + \mathcal{S}^{\infty}[\grad_T(\grad_T\Phi);(u,v)]&.
	\end{align}

	For
	\begin{align}\label{eq:PhiAAB}
		\Phi_{\alpha} & \coloneqq r^{\frac{3}{2}}\alpha , & \Phi_{\ab} & \coloneqq r^{\frac{3}{2}}\ab ,
	\end{align}
	we define the (non-degenerate) energy fluxes
	\begin{align}
		\label{eq:MaxwellFluxA}\mathcal{E}_{u^{\circ}}[\alpha, \ab, \rho, \Sigma; (v_1,v_2)] \coloneqq \int_{v_1}^{v_2}\int_{\mathbb{S}^3}\bigg{\{}&|\grad_L\Phi_{\Sigma}|^2 +|\grad_L\Phi_{\rho}|^2 + |\grad_L\Phi_{\ab}|^2  \\ \nonumber
		+&\frac{1-\hirami}{r^2}\left( |r\grad\Phi_{\Sigma}|^2 + |r\grad\Phi_{\rho}|^2 \right) + |r\grad\Phi_{\alpha}|^2 \\\nonumber
		+& V_{\Sigma}|\Phi_{\Sigma}|^2 + V_{\rho}|\Phi_{\rho}|^2 + |\Phi_{\alpha}|^2 + \frac{1}{r}|\Phi_{\ab}|^2\bigg{\}}(u^{\circ},v,\omega)\,dv\,d\Omega(\omega),
	\end{align}
	\begin{align}
		\label{eq:MaxwellFluxAB}\underline{\mathcal{E}}_{v^{\circ}}[\alpha, \ab, \rho, \Sigma; (u_1,u_2)] \coloneqq \int_{u_1}^{u_2}\int_{\mathbb{S}^3}\bigg{\{}&(1-\hirami)^{-1}\left(|\grad_{\UL}\Phi_{\Sigma}|^2 +|\grad_{\UL}\Phi_{\rho}|^2 + |\grad_{\UL}\Phi_{\alpha}|^2\right) \\ \nonumber
		+&\frac{1-\hirami}{r^2}\left( |r\grad\Phi_{\Sigma}|^2 + |r\grad\Phi_{\rho}|^2 \right) + |r\grad\Phi_{\ab}|^2 \\\nonumber
		+& V_{\Sigma}|\Phi_{\Sigma}|^2 + V_{\rho}|\Phi_{\rho}|^2 + |\Phi_{\ab}|^2 + |\Phi_{\alpha}|^2 \bigg{\}}(u,v^{\circ},\omega)\,du\,d\Omega(\omega),
	\end{align}
	as well as the corresponding asymptotic energy flux
	\begin{equation}\label{eq:MaxwellFluxInf}	\mathcal{E}^{\infty}[\alpha, \ab, \rho, \Sigma;(u,v)] \coloneq \mathcal{E}_{u}[\alpha, \ab, \rho, \Sigma; (v,\infty)]  + \underline{\mathcal{E}}_{v}[\alpha, \ab, \rho, \Sigma; (u,\infty)].
	\end{equation}

	\subsection{The statement of the main result}

	We now state the main result of the paper, which a uniform boundedness and decay statement for the energy of solutions to the Maxwell equations.
	
	\begin{theorem}[\textbf{Uniform energy boundedness and decay for solutions to the Maxwell equations}]\label{thm:MAIN}
		
		Let $(\mathcal{M},g_{\mu})$ be a Schwarzschild--Tangherlini exterior manifold. Then, there exist a sufficiently large constant $R >r_+$ and a uniform constant $C=C(\mu,R)>0$ such that for every solution $(\alpha, \, \ab, \, \rho, \, \Sigma)$ to the Maxwell equations \eqref{eq:ATransST}--\eqref{eq:GeomST} arising from initial data prescribed on $C_{u_0}\cup \underline{C}_{v_0}$, with $r(u_0,v_0)=R$, satisfies the following.
		\begin{itemize}
			\item (Non-degenerate energy boundedness) The inequality  
			\begin{align}
				\mathcal{E}^{\infty}[\alpha, \ab, \rho, \Sigma;(u,v)] \leq C \left(\mathcal{S}^{\infty}[\Phi_{\Sigma};(u_0,v_0)] + \mathcal{S}^{\infty}[\Phi_{\rho};(u_0,v_0)]\right)
			\end{align}
			holds for all $u\geq u_0$ and $v \geq v_0$.
			
			\item (Non-degenerate energy decay) The inequality
			\begin{align}
				\mathcal{E}^{\infty}[\alpha, \ab, \rho, \Sigma;(u,v)] \leq \frac{C}{t^2(u,v)}\left(\| \Phi_{\Sigma}\|_{\nabla}(u_0,v_0)  + \| \Phi_{\rho}\|_{\nabla}(u_0,v_0)\right)
			\end{align}
			holds for all $u\geq u_0$ and $v \geq v_0$.
		\end{itemize}
		
	\end{theorem}

	As a corollary, the following uniform boundedness and decay statement for solutions to the Maxwell equations holds.

	\begin{corollary}[\textbf{$L^2(\mathbb{S}^3)$-decay for solutions to the Maxwell equations}]\label{cor:MAIN2}
		Let $(\mathcal{M},g_{\mu})$ be a (fixed) Schwarzschild--Tangherlini spacetime of mass parameter $\mu$. Then there exist $R \in \mathbb{R}^+$ big enough and a positive uniform constant $C=C(\mu,R)$ such that for every  quadruple $(\alpha, \, \ab, \, \rho, \, \Sigma)$ solving the Maxwell equations in the region $\{(u,v,\theta_1,\theta_2,\theta_3) | u\geq u_0, v\geq v_0\}$ the following estimates hold true
		\begin{itemize}
			\item (Non-degenerate $L^2(\mathbb{S}^3)$ boundedness)
			\begin{align*} \|\alpha\|^2_{L^2(\mathbb{S}^3_{u,v})} + \|\ab\|^2_{L^2(\mathbb{S}^3_{u,v})} + \|\Sigma\|^2_{L^2(\mathbb{S}^3_{u,v})} + \|\rho\|^2_{L^2(\mathbb{S}^3_{u,v})} \leq C \left(\mathcal{S}^{\infty}[\Phi_{\Sigma};(u_0,v_0)] + \mathcal{S}^{\infty}[\Phi_{\rho};(u_0,v_0)]\right)
			\end{align*}
			\item (Non-degenerate $L^2(\mathbb{S}^3)$ decay)
		\end{itemize}
		\begin{align*} \|\alpha\|^2_{L^2(\mathbb{S}^3_{u,v})} + \|\ab\|^2_{L^2(\mathbb{S}^3_{u,v})} + \|\Sigma\|^2_{L^2(\mathbb{S}^3_{u,v})} + \|\rho-\rho_{stat}\|^2_{L^2(\mathbb{S}^3_{u,v})} \leq \frac{C}{t^2(u,v)}\left(\| \Phi_{\Sigma}\|_{\nabla}(u_0,v_0)  + \| \Phi_{\rho}\|_{\nabla}(u_0,v_0)\right),
		\end{align*}
		for some smooth radial function $\rho_{stat} = \rho_{stat}(r)$, $\forall (u,v)$ satisfying $t(u,v)>t(u_0,v_0)$ and $r(u,v)>R$; here $\mathbb{S}^3_{u,v}$ is the 3-sphere of radius $r(u,v)$. The function $\rho_{stat}(r)$ is in the form
		\begin{equation*}
			\rho_{stat}(r) = \frac{\mathfrak{q}}{r^3},
		\end{equation*}
		so the quadruple $(\alpha_{stat},\ab_{stat},\rho_{stat},\Sigma_{stat}) = (0,0,\frac{\mathfrak{q}}{r^3},0)$ is a stationary solution to the Maxwell equations.
	\end{corollary}
	\begin{remark}
		Since the Maxwell equations are linear, the difference between the original and the stationary solution, i.e. the quadruple $(\alpha, \, \ab, \, \rho-\rho_{stat}, \, \Sigma)$, is itself a solution to the equations.
	\end{remark}
	\begin{remark}
		Since $\rho$, $\Sigma$ satisfies decoupled wave-like equations, to solve the whole Maxwell system it is sufficient to prescribe $\rho$, $\Sigma$ on the hypersurface $C_{u_0} \cup \underline{C}_{v_0}$, and $\alpha,\,\ab$ on the $3$-sphere $\mathbb{S}^3_{u_0,v_0} = C_{u_0} \cap \underline{C}_{v_0}$. Since the Maxwell equations form a linear hyperbolic system with a conserved energy, the problem is then well-posed in the whole domain $\{(u,v,\theta_1,\theta_2,\theta_3) | u\geq u_0, v\geq v_0\}.$
	\end{remark}

	\section{Energy boundedness and decay for the middle components}\label{Sec.Energy Boundedness and Decay for middle components of $F$}

	In this section, we prove energy boundedness and decay for the middle Maxwell components. In proving decay, we will first establish an integrated local energy decay estimate, which is then upgraded to decay for the energy over hyperboloidal (spacelike) foliations. This second step is achieved via a standard application of the $r^p$-method \cite{rpmethod}.

	\subsection{Energy identities}\label{Sec.Some Useful Identities}
	
	We state some identities which will be useful in the sequel (see Appendix \ref{Appendix E} for the proofs of the identities). Let us consider an equation of the form
	\begin{equation}\label{eq:FI}
		[\grad_{\underline{L}}\grad_L - (1-\hirami)\slashed{\Delta} + V(r)]\Phi = 0,
	\end{equation}
	with $V(r)$ a smooth, bounded, non-negative function, whose derivatives are also smooth and bounded as well; we shall refer to such an equation as a \textit{Fackerell--Ipser-type equation} for the one-form $\Phi$.
	
	\begin{proposition}
		Let $\Phi$ be a one-form solving a Fackerell--Ipser-type equation \eqref{eq:FI}. Let $f$ be a smooth real-valued radial function over spacetime and denote by $\prime$ the derivative of a function with respect to $R_T = (1-\hirami)R$. Then, the following identities hold true
		\begin{align}\label{id:energycons} 
			(\grad_{\UL}+\grad_L) \int_{\mathbb{S}^3}\bigg{\{}|\grad_L\Phi|^2 +|\grad_{\UL}\Phi|^2+ 2\frac{1-\hirami}{r^2}|r\grad\Phi|^2 + 2V|\Phi|^2\bigg{\}}d\Omega & \\ \nonumber
			+ (\grad_{\UL}-\grad_L)\int_{\mathbb{S}^3}\bigg{\{}|\grad_L\Phi|^2 -|\grad_{\UL}\Phi|^2\bigg{\}}d\Omega &= 0 \, , 
		\end{align}
		\begin{align}\label{id:degILED1}
			(\grad_{\UL}+\grad_L) \int_{\mathbb{S}^3}f\bigg{\{}|\grad_L\Phi|^2 -|\grad_{\UL}\Phi|^2\bigg{\}}d\Omega & \\ \nonumber
			+ (\grad_{\UL}-\grad_L)\int_{\mathbb{S}^3}f\bigg{\{}|\grad_L\Phi|^2 +|\grad_{\UL}\Phi|^2- 2\frac{1-\hirami}{r^2}|r\grad\Phi|^2 - 2V|\Phi|^2\bigg{\}}d\Omega & \\ \nonumber -2\int_{\mathbb{S}^3} \bigg{\{}-f'[|\grad_L\Phi|^2 +|\grad_{\UL}\Phi|^2] + 2\bigg{(}f\frac{1-\hirami}{r^2}\bigg{)}'|r\grad\Phi|^2 + 2(fV)'|\Phi|^2\bigg{\}}d\Omega &=0 \, ,  
		\end{align}
		\begin{align}\label{id:degILED2} 
			\{\grad_{\UL}+\grad_{L}\}\int_{\mathbb{S}^3}\bigg{\{}f'(\Phi\,,\,\{\grad_{\UL}+\grad_{L}\}\Phi)\bigg{\}}d\Omega & \\ \nonumber
			-\{\grad_{\UL}-\grad_{L}\}\int_{\mathbb{S}^3}\bigg{\{}f'(\Phi\,,\,\{\grad_{\UL}-\grad_{L}\}\Phi) + f''|\Phi|^2\bigg{\}}d\Omega & \\ \nonumber
			- \int_{\mathbb{S}^3}\bigg{\{}4f'(\grad_{\UL}\Phi\,,\,\grad_{L}\Phi) - 4f'\bigg{(}\frac{1-\hirami}{r^2}|r\grad\Phi|^2 + V|\Phi|^2\bigg{)} + 2f'''|\Phi|^2\bigg{\}}d\Omega &=0 \, ,
		\end{align}
		\begin{align}\label{id:redshift}
			\int_{\mathbb{S}^3}\bigg{\{}\grad_L\{f(r)\}|\grad_{\UL}\Phi|^2 + \grad_{\UL}\bigg{\{}\frac{1-\hirami}{r^2}f(r)\bigg{\}}|r\grad\Phi|^2 +  \grad_{\UL}\{V(r)f(r)\}|\Phi|^2\bigg{\}}d\Omega &\\ \nonumber
			-\int_{\mathbb{S}^3}\bigg{\{}\grad_L\{f(r)|\grad_{\UL}\Phi|^2\} + \grad_{\UL}\bigg{\{}\frac{1-\hirami}{r^2}f(r)|r\grad\Phi|^2\bigg{\}} +  \grad_{\UL}\{V(r)f(r)|\Phi|^2\}\bigg{\}}d\Omega &=0 \, . &
		\end{align}
	\end{proposition}
	
	We also state a lemma for the specific Fackerell--Ipser-type equation \eqref{eq:FISigma} (see Appendix \ref{Appendix E} for the proof).
	
	\begin{lemma}\label{le:trapping}
		Let
		\begin{equation*}
			f = \left(1+\sqrt{2\hirami}\right)\left(1-\sqrt{2\hirami}\right) = 1-2\hirami
		\end{equation*}
		be a real scalar function vanishing at the photon sphere $r_{\gamma} = \sqrt{2\mu }$. Let $V$ be either of the two potentials appearing in \eqref{eq:FI_sigma} or \eqref{eq:FI_rho} and denote by $\prime$ the derivative of a function with respect to $R_T = (1-\hirami)R$. Then, the inequalities
		\begin{align}
			\label{eq:f1}	f^{\prime} &>0, \\
			\label{eq:f2}	f^{\prime}&\lesssim \frac{1}{r^3}(1-\hirami), \\
			\label{eq:f3}	-4f\left(\frac{1-\hirami}{r^2}\right)^{\prime} &>0, \\
			\label{eq:f4}	-2f\bigg{(}\frac{1-\hirami}{r^2} + V\bigg{)}^{\prime} - f^{\prime\prime\prime} &\gtrsim \frac{1-\hirami}{r^3}
		\end{align}
		hold for any $r>r_+$, where the implicit constants are independent of $r$.
	\end{lemma}

	\subsection{Integrated local energy decay}\label{Subsec.Integrated Local Energy Decay}
	
	In this section, we prove integrated local energy decay for solutions to a Fackerell--Ipser-type equation \eqref{eq:FI}.
	
	We start with an energy conservation identity.
	
	\begin{proposition}[\textbf{Energy conservation}]\label{thm:EnergyConservation}
		Let $\Phi$ be a one-form solving a Fackerell--Ipser-type equation \eqref{eq:FI} in the region $\{(u,v,\theta_1,\theta_2,\theta_3) | u\geq u_0, v\geq v_0\}$. Then, the $T$-energy fluxes \eqref{eq:TfluxU}--\eqref{eq:TfluxV} satisfy the conservation identity
		\begin{equation}
			\mathcal{S}^T_{u_1}[\Phi;(v_1,v_2)] + \mathcal{S}^T_{v_1}[\Phi;(u_1,u_2)] = \mathcal{S}^T_{u_2}[\Phi;(v_1,v_2)] + \mathcal{S}^T_{v_2}[\Phi;(u_1,u_2)] 
		\end{equation}
		for any $u_0\leq u_1 \leq u_2$ and $v_0 \leq v_1 \leq v_2$.
	\end{proposition}	
	\begin{proof}
		The result follows immediately by integration of the identity \eqref{id:energycons} with respect to $du\,dv$.
	\end{proof}
	
	As a first step towards integrated decay, we prove a degenerate (both at the event horizon $r=r_+$ and the photon sphere $r=r_{\gamma}$) integrated local energy decay estimate.
	
	\begin{proposition}[\textbf{Degenerate Integrated Local Energy Decay}]\label{thm:DegenerateILED}
		Let $\Phi$ be a one-form solving a Fackerell--Ipser-type equation \eqref{eq:FI_sigma} or \eqref{eq:FI_rho}  in the region $\{(u,v,\theta_1,\theta_2,\theta_3) | u\geq u_0, v\geq v_0\}$. Then, the energy estimate
		\begin{align}
			\int_{u_1}^{u_2}\int_{v_1}^{v_2}\int_{\mathbb{S}^3}\frac{1}{r^3}\bigg{\{} |\grad_{R_T}\Phi|^2  + (1-2\hirami)^2\bigg{(}\frac{1}{r^2}|r\grad\Phi|^2 + |\grad_{T}\Phi|^2\bigg{)}+ |\Phi|^2\bigg{\}}(1-\hirami)du\,dv\,d\Omega \\ \nonumber
			\lesssim\mathcal{S}^T_{u_1}[\Phi;(v_1,v_2)] + \mathcal{S}^T_{v_1}[\Phi;(u_1,u_2)]
		\end{align}
		holds for any $u_0\leq u_1 \leq u_2$ and $v_0 \leq v_1 \leq v_2$.		
	\end{proposition}
	
	\begin{proof}
		By adding up the two identities \eqref{id:degILED1}--\eqref{id:degILED2}, one gets
		\begin{align}
			\int_{\mathbb{S}^3}\bigg{\{} 2f'|\{\grad_L - \grad_{\UL}\}\Phi|^2  -  |r\grad\Phi|^24f\bigg{(}\frac{1-\hirami}{r^2}\bigg{)}'-|\Phi|^2\left(4fV'+2f'''\right)\bigg{\}} &d\Omega \label{id:ILED1+2} \\ 
			=-(\grad_{\UL}+\grad_L) \int_{\mathbb{S}^3}f\bigg{\{}|\grad_{L}\Phi|^2 -|\grad_{\UL}\Phi|^2\bigg{\}} &d\Omega  \nonumber\\ 
			-\{\grad_{\UL}-\grad_{L}\}\int_{\mathbb{S}^3}f\bigg{\{}|\grad_L\Phi|^2 +|\grad_{\UL}\Phi|^2- 2\frac{1-\hirami}{r^2}|r\grad\Phi|^2 - 2V|\Phi|^2\bigg{\}} &d\Omega  \nonumber\\ 
			-\{\grad_{\UL}+\grad_{L}\}\int_{\mathbb{S}^3}\bigg{\{}f'(\Phi\,,\,\{\grad_{\UL}+\grad_{L}\}\Phi)\bigg{\}} &d\Omega \nonumber \\ 
			+\{\grad_{\UL}-\grad_{L}\}\int_{\mathbb{S}^3}\bigg{\{}f'(\Phi\,,\,\{\grad_{\UL}-\grad_{L}\}\Phi) + f''|\Phi|^2\bigg{\}} &d\Omega \, . \nonumber
		\end{align}
		By choosing $f = 1-2\hirami$ and integrating the identity \eqref{id:ILED1+2} with respect to $du\,dv$, we get the estimate
		\begin{align}\label{eq:partialMorawetz}
			\int_{u_1}^{u_2}\int_{v_1}^{v_2}\int_{\mathbb{S}^3}\frac{1-\hirami}{r^3}\bigg{\{} |\{\grad_L-\grad_{\UL}\}\Phi|^2 + |\Phi|^2\bigg{\}}du\,dv\,d\Omega \lesssim \mathcal{S}^T_{u_1}[\Phi;(v_1,v_2)] + \mathcal{S}^T_{v_1}[\Phi;(u_1,u_2)] \, .
		\end{align}
		Here we combined Lemma \ref{le:PoincaréEX} with Lemma \ref{le:trapping} to estimate the left hand side of \eqref{id:ILED1+2}. Control over the right hand side of \eqref{id:ILED1+2} follows, after the integration with respect to $du\,dv$, by using Proposition \ref{thm:EnergyConservation} and making the two following observations.
		\begin{itemize}
			\item We can add $4\frac{1-\hirami}{r^2}|r\grad\Phi|^2 + 4V|\Phi|^2$ to the integrand of the second term at the right-hand side of \eqref{id:ILED1+2}. Then, the first two terms at the right-hand side of \eqref{id:ILED1+2} can be controlled as
			\begin{align*}
				\int_{u_1}^{u_2}\int_{v_1}^{v_2}(\grad_{\UL}+\grad_L) \int_{\mathbb{S}^3}f\bigg{\{}|\grad_{\UL}\Phi|^2 -|\grad_{L}\Phi|^2\bigg{\}}du\, dv\, d\Omega&  \\ \nonumber
				+\int_{u_1}^{u_2}\int_{v_1}^{v_2}\{\grad_{L}-\grad_{			\UL}\}\int_{\mathbb{S}^3}f\bigg{\{}|\grad_L\Phi|^2 +|\grad_{\UL}\Phi|^2+ 2\frac{1-\hirami}{r^2}|r\grad\Phi|^2 + 2V|\Phi|^2\bigg{\}}du\,dv\,d\Omega&\\\nonumber
				\lesssim \mathcal{S}^T_{u_1}[\Phi;(v_1,v_2)] + \mathcal{S}^T_{v_1}[\Phi;(u_1,u_2)]\, . &
			\end{align*}
			\item Since $f',\,f''$ are bounded functions, we can control the last two terms on the right hand side of \eqref{id:ILED1+2} as 
			\begin{align*}
				-\int_{u_1}^{u_2}\int_{v_1}^{v_2}(\grad_{\UL}+\grad_L) \int_{\mathbb{S}^3}\bigg{\{}f'(\Phi\,,\,\{\grad_{\UL}+\grad_{L}\}\Phi) \bigg{\}}du\,dv\,d\Omega&  \\  + \int_{u_1}^{u_2}\int_{v_1}^{v_2}(\grad_{\UL}-\grad_L) \int_{\mathbb{S}^3}\bigg{\{}f'(\Phi\,,\,\{\grad_{\UL}-\grad_{L}\}\Phi) + f''|\Phi|^2\bigg{\}}du\,dv\,d\Omega&\\  
				\lesssim\int_{u_1}^{u_2}\int_{v_1}^{v_2}
				\grad_{\UL}\int_{\mathbb{S}^3}\bigg{\{}f'(\Phi\,,\grad_{L}\Phi) + f''|\Phi|^2\bigg{\}}du\,dv\,d\Omega&  \\  + 	\int_{u_1}^{u_2}\int_{v_1}^{v_2}
				\grad_{L}\int_{\mathbb{S}^3}\bigg{\{}f'(\Phi\,,\grad_{\UL}\Phi) + f''|\Phi|^2\bigg{\}}du\,dv\,d\Omega&\\
				\lesssim\int_{u_1}^{u_2}\int_{v_1}^{v_2}\grad_{\UL} \int_{\mathbb{S}^3}\bigg{\{}|\Phi|^2 + |\grad_{L}\Phi|^2\bigg{\}}   du\,dv\,d\Omega& \\
				+\int_{u_1}^{u_2}\int_{v_1}^{v_2}\grad_{L} \int_{\mathbb{S}^3}\bigg{\{}|\Phi|^2 + |\grad_{\UL}\Phi|^2 \bigg{\}} du\,dv\,d\Omega& \\
				\lesssim\mathcal{S}^T_{u_1}[\Phi;(v_1,v_2)] + \mathcal{S}^T_{v_1}[\Phi;(u_1,u_2)].&
			\end{align*}			
		\end{itemize}
		To improve (\ref{eq:partialMorawetz}) and obtain the desired result, we proceed in two steps. We begin by recovering the angular derivative; looking back at (\ref{id:ILED1+2}),we notice that:
		\begin{enumerate}[(a)]
			\item the whole right-hand side of \eqref{id:ILED1+2} is controlled by $\mathcal{S}^T_{u_1}[\Phi;(v_1,v_2)] + \mathcal{S}^T_{v_1}[\Phi;(u_1,u_2)] $;
			\item by Lemma \ref{le:trapping}, the coefficient of the angular derivative at the left-hand side of \eqref{id:ILED1+2} is positive
			\begin{equation*}
				-4f\left(\frac{1-\hirami}{r^2}\right)' = 8\frac{(1-2\hirami)^2}{r^3} 
			\end{equation*}
			and vanishes quadratically at the photon sphere;
			\item (\ref{eq:partialMorawetz}) allows us to control the zeroth-order term and the $(\grad_L - \grad_{\UL})$ term at the left-hand side of \eqref{id:ILED1+2} in terms of $\mathcal{S}^T_{u_1}[\Phi;(v_1,v_2)] + \mathcal{S}^T_{v_1}[\Phi;(u_1,u_2)] $.
		\end{enumerate}Consequently, we obtain a new estimate
		\begin{align}\label{eq:quasiMorawetz}
			\int_{u_1}^{u_2}\int_{v_1}^{v_2}\int_{\mathbb{S}^3}\bigg{\{} |\{\grad_L-\grad_{\UL}\}\Phi|^2  + (1-2\hirami)^2\frac{1}{r^2}|r\grad\Phi|^2 + |\Phi|^2\bigg{\}}\frac{1-\hirami}{r^3}du\,dv\,d\Omega &\\ \nonumber
			\lesssim\mathcal{S}^T_{u_1}[\Phi;(v_1,v_2)] + \mathcal{S}^T_{v_1}[\Phi;(u_1,u_2)]&
		\end{align}
		Finally, we recover the $\grad_T\Phi$ term appearing in the statement from  (\ref{id:degILED1}), choosing $f=-(1-2\hirami)^3$ and integrating with respect to $du\,dv$. This choice of $f$ is made to ensure the following (easily checked) properties:
		\begin{itemize}
			\item $f$ bounded;
			\item $-f'>0$;
			\item $\bigg{(}f\frac{1-\hirami}{r^2}\bigg{)}'$ vanishes quadratically at the photon sphere.
		\end{itemize}
		Such properties, combined with the estimate \eqref{eq:quasiMorawetz}, grant control over the $\grad\Phi$ term and the zeroth-order terms appearing in the third term on the left-hand side of ($\ref{id:degILED1}$); moreover, using that $|a + b|^2 \lesssim |a|^2 + |b|^2$, we can replace the term $f'\left(|\grad_L\Phi|^2 +|\grad_{\UL}\Phi|^2\right)$ with $f'|\{\grad_{L}+\grad_{\UL}\}\Phi|^2$.
		The first two terms on the left-hand of \eqref{id:degILED1} side can be controlled by $\mathcal{S}^T_{u_1}[\Phi;(v_1,v_2)] + \mathcal{S}^T_{v_1}[\Phi;(u_1,u_2)$ using the same argument we employed to control the last two term at the right-hand side of \eqref{id:ILED1+2}. It follows that we control $|\grad_T\Phi|^2$, but this control degenerates quadratically at the photon sphere.
		Thus (\ref{eq:quasiMorawetz}) can be upgraded to
		\begin{align*}
			\int_{u_1}^{u_2}\int_{v_1}^{v_2}\int_{\mathbb{S}^3}\bigg{\{} |\{\grad_{L}-\grad_{\UL}\}\Phi|^2  + (1-2\hirami)^2\bigg{(}\frac{1}{r^2}|r\grad\Phi|^2 + |\{\grad_{L}+\grad_{\UL}\}\Phi|^2\bigg{)}+ |\Phi|^2\bigg{\}}\frac{1-\hirami}{r^3}du\,dv\,d\Omega &\\ \nonumber
			\lesssim\mathcal{S}^T_{u_1}[\Phi;(v_1,v_2)] + \mathcal{S}^T_{v_1}[\Phi;(u_1,u_2)]&.
		\end{align*} 
	\end{proof}
	
\begin{figure}
		\centering
		\begin{tikzpicture}[scale=3]

			\coordinate (O) at ( -1, 0); 
			\coordinate (S) at ( 0,-1); 
			\coordinate (N) at ( 0, 1); 
			\coordinate (E) at ( 1, 0); 
			\draw[thick] (N) -- (E) -- (S) -- (O) -- cycle;
			
			\coordinate (Z) at (-1,1);
			\draw[name path = top, thick, decorate,decoration={zigzag,aspect=0,segment length=5.9mm}] (Z) -- (N);

			\coordinate (n) at (0,0.5);
			\coordinate (e) at (0.5,0);
			\coordinate (s) at (0,-0.5);
			\coordinate (o) at (-0.5,0);
			
			\coordinate (so) at (-0.25,-0.75);
			\coordinate (os) at (-0.75,-0.25);
			\coordinate (no) at (-0.25,0.75);
			\coordinate (on) at (-0.75,0.25);
			\coordinate (se) at (0.25,-0.75);
			\coordinate (es) at (0.75,-0.25);
			\coordinate (ne) at (0.25,0.75);
			\coordinate (en) at (0.75,0.25);
			
			\coordinate (node0) at (0,0);
			\coordinate (node1) at (0.25,0.25);
			\coordinate (node2) at (-0.25,0.25);
			
			\coordinate (cross1) at (0.5,0.5);
			\coordinate (cross2) at (-0.5,0.5);
			\coordinate (cross3) at (-0.5,-0.5);
			\coordinate (cross4) at (0.5,-0.5);
			
			\draw[very thin,dashed] (se) -- (on);
			\draw[very thin,dashed] (so) -- (en);
			\draw[very thin,dashed] (node1) -- (n);
			\draw[very thin,dashed] (node2) -- (n);
			\draw[very thin,dashed] (es) -- (e);
			\draw[very thin,dashed] (n) -- (no);
			\draw[very thin,dashed] (os) -- (o);
			\draw[very thin,dashed] (n) -- (ne);
			\draw[very thin,dashed] (cross1) -- (cross3);
			\draw[very thin,dashed] (cross2) -- (cross4);

			\draw[ultra thick] (s)--(e);
			\draw[ultra thick] (s)--(o);
			\draw[ultra thick,dashed] (e) -- (node1);
			\draw[ultra thick,dashed] (o) -- (node2);
			\draw[ultra thick] (node0)--(node1);
			\draw[ultra thick] (node0)--(node2);

			\newcommand{\scri}{\mathscr{I}}

			\node[right] at (0.25,-0.75) {\small{$v=v_0$}};
			\node[left] at (-0.25,-0.75)  {\small{$u=u_0$}};
			\node[right] at (0.75,-0.25) {\small{$v=v'$}};
			\node[left] at (-0.75,-0.25) {\small{$u=u'$}};
			\node[right] at (0.5,-0.5) {\small{$v=v^{\circ}$}};
			\node[left] at (-0.5,-0.5)  {\small{$u=u^{\circ}$}};

			\tikzset{declare function={
					T(\t,\r)  = \fpeval{1/pi*(atan(\t+\r) + atan(\t-\r))};
					R(\t,\r)  = \fpeval{1/pi*(atan(\t+\r) - atan(\t-\r))};
			}}

			\draw[name path = bottom, ultra thin, transparent] (O) -- (N) -- (-1,1);
			\tikzfillbetween[of=top and bottom]{blue, opacity=0.1};

			\draw[name path = up, ultra thin, transparent] (e) -- (node1) -- (node0)-- (node2)-- (o);
			\draw[name path = down, ultra thin, transparent] (e) -- (s) -- (o);

			\tikzfillbetween[of=up and down]{pattern=vertical lines, pattern color=blue!50!black};		
		\end{tikzpicture}
		\caption{\label{fig:PenEnergyMono} Conformal representation of the region discussed in Corollary \ref{cor:energymonotonicity}}
	\end{figure}
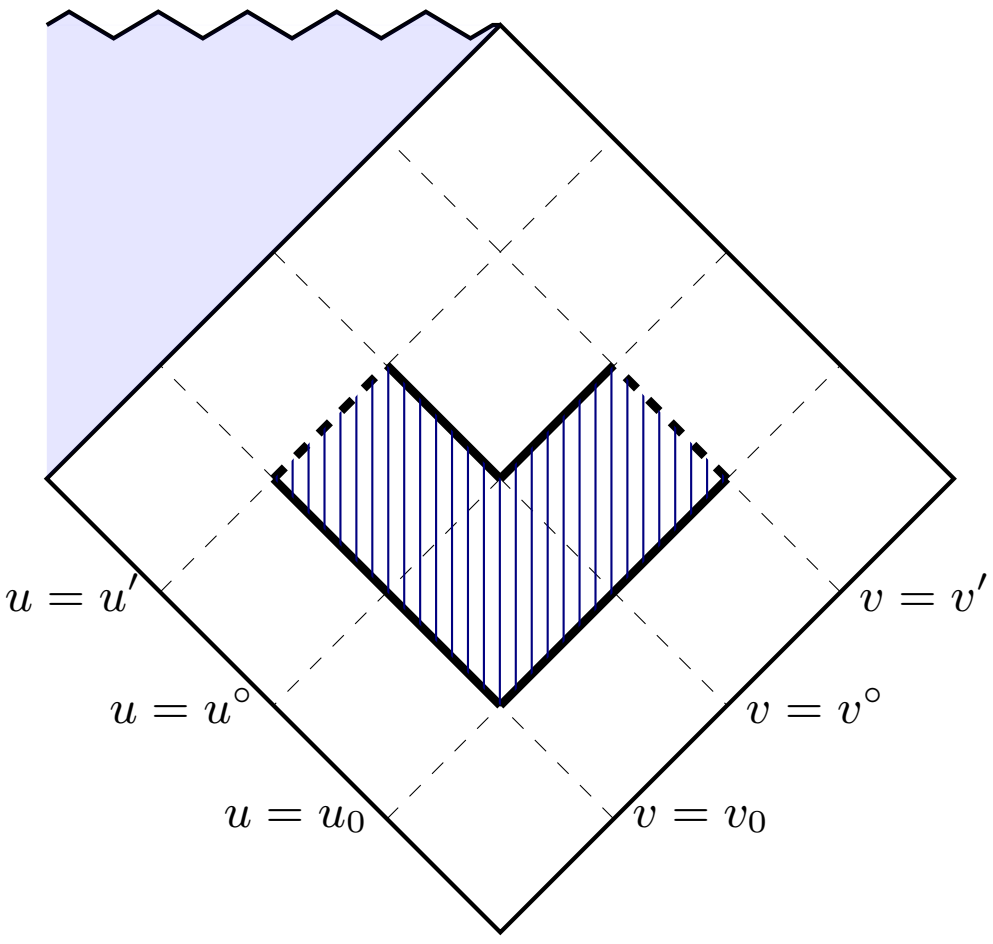

	As already observed, the previous integrated decay estimate degenerates at the event horizon, where the vector $R_T$ vanishes; to control the radial derivative on $\mathcal{H^+}$, we employ the red-shift energy flux defined in (\ref{eq:TfluxN}).
	\begin{proposition}[\textbf{Integrated Local Energy Decay}]\label{thm:ILED}
		Let $\Phi$ be a differential one-form solving a Fackerell--Ipser-type equation \eqref{eq:FI_sigma} or \eqref{eq:FI_rho} in the region $\{(u,v,\theta_1,\theta_2,\theta_3) | u\geq u_0, v\geq v_0\}$. Let $u_0\leq u_1 \leq u_2$ and $v_0 \leq v_1 \leq v_2$. Let $b(r)$ a smooth, positive, monotone radial function such that
		\begin{equation*}
			\left\{ 
			\begin{array}{ll} 
				b(r)=&1\quad\mathrm{for}\quad r\in(r_+,\frac{\sqrt{2}+1}{2}r_+)\\
				b(r)=&0\quad\mathrm{for}\quad r\geq r_{\gamma}\end{array}\right.
		\end{equation*}
		Then the integrated energy of the solution $\Phi$ satisfies the following decay estimate\footnote{Observe that the radial part of the derivative along $e_3$ does not degenerate at the horizon.}
		\begin{align}\label{eq:ILED}
			\int_{u_1}^{u_2}\int_{v_1}^{v_2}\int_{\mathbb{S}^3}\frac{1}{r^3}\bigg{\{} |\grad_{R_T}\Phi|^2  + (1-2\hirami)^2\bigg{(}\frac{1}{r^2}|r\grad\Phi|^2 + |\grad_{T}\Phi|^2\bigg{)}+ |\Phi|^2\bigg{\}}(1-\hirami)du\,dv\,d\Omega&  \\ \nonumber
			+\int_{u_1}^{u_2}\int_{v_1}^{v_2}\int_{\mathbb{S}^3}\bigg{\{} b(r)|\grad_{3}\Phi|^2 \bigg{\}}(1-\hirami)du\,dv\,d\Omega&  \\ \nonumber
			\lesssim\mathcal{S}^T_{u_1}[\Phi;(v_1,v_2)] + \mathcal{S}^N_{v_1}[\Phi;(u_1,u_2)]&.
		\end{align}
	\end{proposition}
	\begin{proof}
		We start from the identity (\ref{id:redshift}), where we choose the $f$ to be
		\begin{equation*}
			f(r) = -(1-\hirami)^{-1}b(r),
		\end{equation*}and we proceed to integrate with respect to $du\,dv$. Regarding the second integral on the left-hand side (\ref{id:redshift}) we observe that:
		\begin{itemize}
			\item the second and third term inside this integral are clearly controlled by $\mathcal{S}^T_{u_1}[\Phi;(v_1,v_2)]$, since $\frac{1-\hirami}{r^2}f(r)$ and $V(r)f(r)$ are bounded functions;
			\item  the first term is controlled by $\mathcal{S}^N_{v_1}[\Phi;(u_1,u_2)]$.
		\end{itemize}
		Regarding the first integral on the left-hand side of (\ref{id:redshift}), we observe that $\frac{1-\hirami}{r^2}f(r)$ and $V(r)f(r)$ are bounded, and that $\frac{1-\hirami}{r^2}f(r)$ vanishes at the photon sphere; this implies that we can use  Proposition \ref{thm:DegenerateILED} to control the second and third term inside this integral in terms of the T-energy fluxes. Finally, regarding the first term inside the integral we can observe that
		\begin{align*}
			\grad_L\{f(r)\}|\grad_{\UL}\Phi|^2 = \bigg{\{}-\frac{d}{dr}b(r)\bigg{\}}|\grad_{\UL}\Phi|^2 + b(r)(1-\hirami)\bigg{\{}-\frac{d}{dr}\hirami(r)\bigg{\}}(1-\hirami)^{-2}|\grad_{\UL}\Phi|^2&\\
			\gtrsim b(r)(1-\hirami)|\grad_{(1-\hirami)^{-1}\UL}\Phi|^2&
		\end{align*}
		since $-\frac{d}{dr}b(r)\geq0$ and $-\frac{d}{dr}\hirami(r)$ is positive ad bounded. This concludes the proof.
	\end{proof}
	We denote the bulk-energy appearing in this estimate as
	\begin{equation}\label{eq:bulkenergy}
		\mathcal{B}[\Phi] \coloneqq \frac{1}{r^3}\bigg{[}|\grad_{R_T}\Phi|^2  + (1-2\hirami)^2\bigg{(}\frac{1}{r^2}|r\grad\Phi|^2 + |\grad_{T}\Phi|^2\bigg{)} + |\Phi|^2\bigg{]} + b(r)|\grad_{3}\Phi|^2.
	\end{equation}
	As an immediate corollary, we deduce the following fundamental (non-degenerate) energy boundedness result.
	\begin{corollary}\label{cor:energymonotonicity}
		Let $\Phi$ be a differential one-form solving a Fackerell--Ipser-type equation \eqref{eq:FI_sigma} or \eqref{eq:FI_rho} in the region $\{(u,v,\theta_1,\theta_2,\theta_3) | u\geq u_0, v\geq v_0\}$. Let $u_0\leq u^{\circ} \leq \infty$ and $v_0 \leq v^{\circ} \leq \infty$. 
		For the asymptotic energy flux defined in (\ref{eq:TfluxINF}), the following estimate holds true
		\begin{equation}
			\mathcal{S}^{\infty}[\Phi;(u^{\circ},v^{\circ})] \lesssim \mathcal{S}^{\infty}[\Phi;(u_0,v_0)].
		\end{equation}
		\begin{proof}
			To prove this identity, we consider again (\ref{id:redshift}) where we choose
			\begin{equation*}
				f(r) = (1-\hirami)^{-1}b(r),
			\end{equation*}
			$b(r)$ being the one appearing in the previous proof. We integrate this identity on the rectangles $[u_0,u']\times[v_0,v']$ and $[u^{\circ},u']\times[v^{\circ},v']$, with $u_0 \leq u^{\circ} \leq u'$ and $v_0 \leq v^{\circ} \leq v'$, and we take their difference (see figure \ref{fig:PenEnergyMono}). Using Proposition \ref{thm:ILED} and taking the limit $u',v'\rightarrow\infty$ we obtained the desired result.
		\end{proof}
	\end{corollary}

	We conclude this section with a higher-order version of our integrated decay estimate.
	\begin{proposition}[\textbf{Higher-order ILED}]\label{thm:highILED}
		Let $\Phi$ be a differential one-form solving a Fackerell--Ipser-type equation \eqref{eq:FI_sigma} or \eqref{eq:FI_rho} in the region $\{(u,v,\theta_1,\theta_2,\theta_3) | u\geq u_0, v\geq v_0\}$. Let
		\begin{equation}
			\mathcal{B}^H[\Phi] \coloneqq \mathcal{B}[\Phi] + \mathcal{B}[\grad_{T}\Phi].
		\end{equation}
		Then
		\begin{enumerate}[(i)]
			\item \begin{equation}
				\int_{u_0}^{\infty}\int_{v_0}^{\infty}\int_{\mathbb{S}^3} \mathcal{B}^H[\Phi](1-\hirami)du\,dv\,d\Omega \lesssim \mathcal{S}^{\infty}[\Phi;(u_0,v_0)] + \mathcal{S}^{\infty}[\grad_T\Phi;(u_0,v_0)];
			\end{equation}
			\item $\mathcal{B}^H[\Phi] $ controls all non-degenerate derivative of $\Phi$ everywhere, i.e.
			\begin{align}\label{eq:high bulk}
				\int_{u_0}^{\infty}\int_{v_0}^{\infty}\int_{\mathbb{S}^3} \mathcal{B}^H[\Phi](1-\hirami)du\,dv\,d\Omega&  \\ \nonumber	\gtrsim \int_{u_0}^{\infty}\int_{v_0}^{\infty}\int_{\mathbb{S}^3}\bigg{\{}\frac{1}{r^3}\bigg{(} |\naq\Phi|^2  + |\grad\Phi|^2 + |\Phi|^2\bigg{)} + |\nat\Phi|^2\bigg{\}}(1-\hirami)du\,dv\,d\Omega&
			\end{align}
		\end{enumerate}
	\end{proposition}
	\begin{proof}
		\begin{enumerate}[(i)]
			\item Since $\grad_T$ commutes with all the derivatives appearing in a Fackerell--Ipser-type equation, we conclude that if $\Phi$ is a solution so will $\grad_T\Phi$. Then the claim follows from the exact argument we used to prove Proposition \ref{thm:ILED}. 
			\item The only derivative who is not immediately controlled by $\mathcal{B}^H$ is the angular one around the photon sphere; to show that we in fact control it, we contract the  Fackerell--Ipser--type equation with $\gamma(r)\Phi$, where $\gamma(r)$ is a smooth positive radial function such that
			\begin{equation*}
				\left\{ 
				\begin{array}{ll} 
					\gamma(r)=&1\quad\mathrm{for}\quad r\in(0.9r_{\gamma},1.1r_{\gamma})\\
					\gamma(r)=&0\quad\mathrm{for}\quad r\notin(0.8r_{\gamma},1.2r_{\gamma}),\end{array}\right.
			\end{equation*}
			and we integrate with respect to $(1-\hirami)dudv$. Integrating by parts we obtain
			\begin{align*}
				\int_{u_1}^{u_2}\int_{v_1}^{v_2}\int_{\mathbb{S}^3}\bigg{\{}(1-\hirami)\gamma(r)|\grad\Phi|^2\bigg{\}}(1-\hirami)du\,dv\,d\Omega& \\	= \int_{u_1}^{u_2}\int_{v_1}^{v_2}\int_{\mathbb{S}^3}\bigg{\{}\nalb(\gamma(r))(\Phi\,,\,\nal\Phi) + \gamma(r)(\nal\Phi\,,\,\nalb\Phi)\bigg{\}}(1-\hirami)du\,dv\,d\Omega& \\
				-\int_{v_1}^{v_2}\int_{\mathbb{S}^3}\gamma(r)(\Phi\,,\,\nal\Phi)(1-\hirami)dv\,d\Omega&\\
				-\int_{u_1}^{u_2}\int_{v_1}^{v_2}\int_{\mathbb{S}^3}\gamma(r)V(r)|\Phi|^2(1-\hirami)du\,dv\,d\Omega&.
			\end{align*}
			We can observe that Proposition \ref{thm:ILED} can be used to control all the terms on the right-hand side of this equation, with the exception of $\gamma(r)(\nal\Phi\,,\,\nalb\Phi)$; this is due to the fact that to control this term we need to control the time derivative at the photon sphere: by commuting the Fackerell--Ipser-type equation with $\grad_T$, we observe that such control is granted precisely by the higher order term.
		\end{enumerate}
	\end{proof}

	\subsection{Energy decay along the light cones}\label{Subsec.Energy Decay along the null-cones}

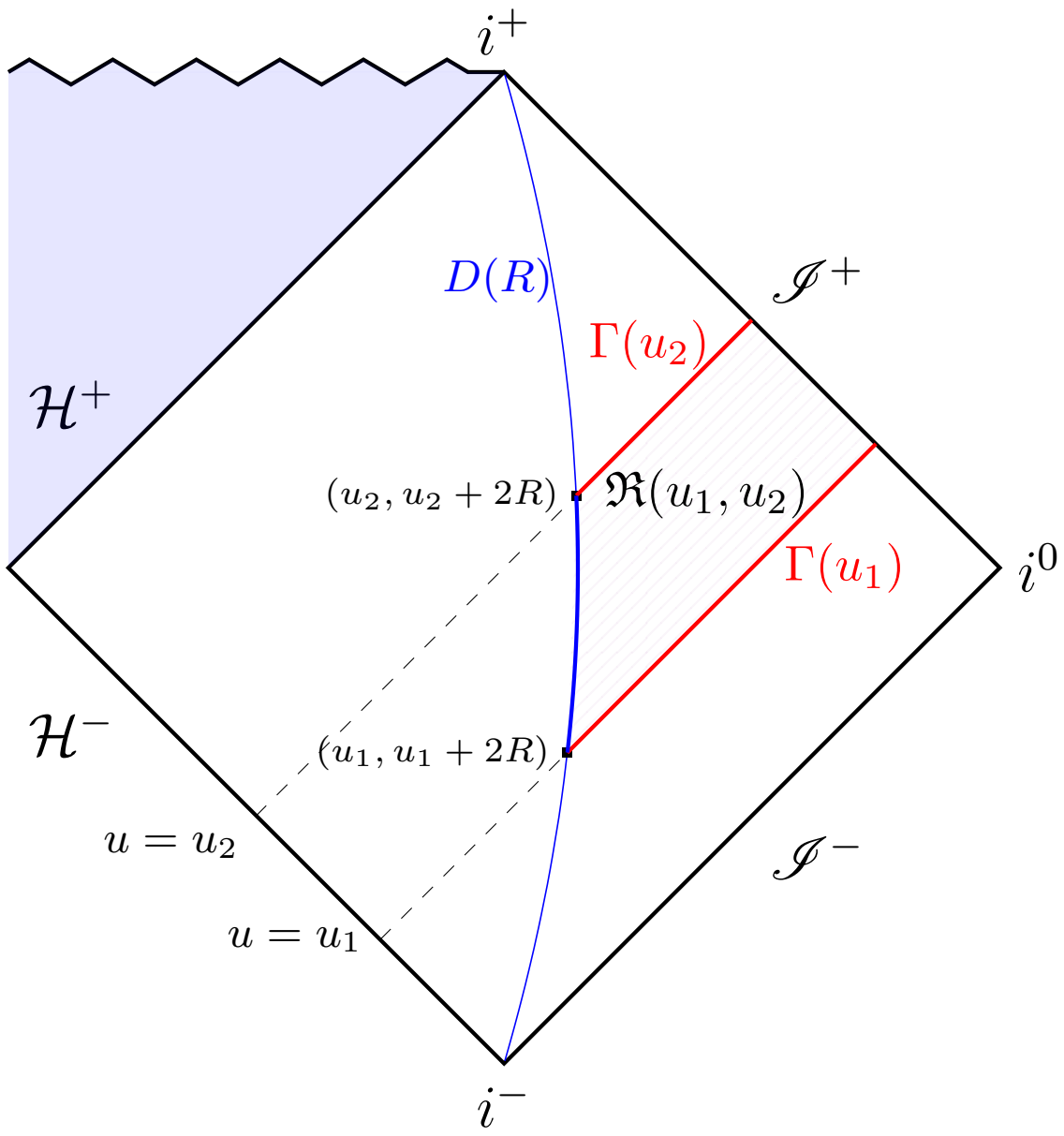
\begin{figure}
		\centering
		\begin{tikzpicture}[scale=3.5]

			\coordinate (O) at ( -1, 0); 
			\coordinate (S) at ( 0,-1); 
			\coordinate (N) at ( 0, 1); 
			\coordinate (E) at ( 1, 0); 
			\draw[thick] (N) -- (E) -- (S) -- (O) -- cycle;
			
			\coordinate (Z) at (-1,1);
			\draw[name path = top, thick, decorate,decoration={zigzag,aspect=0,segment length=5.9mm}] (Z) -- (N);

			\coordinate (n) at (0,0.5);
			\coordinate (e) at (0.5,0);
			\coordinate (s) at (0,-0.5);
			\coordinate (o) at (-0.5,0);
			
			\coordinate (so) at (-0.25,-0.75);
			\coordinate (os) at (-0.75,-0.25);
			\coordinate (no) at (-0.25,0.75);
			\coordinate (on) at (-0.75,0.25);
			\coordinate (se) at (0.25,-0.75);
			\coordinate (es) at (0.75,-0.25);
			\coordinate (ne) at (0.25,0.75);
			\coordinate (en) at (0.75,0.25);

			\draw[name path=C1, very thin,dashed] (so) -- (en);
			\draw[name path=C2, very thin ,dashed] (0.5,0.5) -- (-0.5,-0.5);

			\newcommand{\scri}{\mathscr{I}} 
			\node[right] at (E) {\large{$i^0$}};
			\node[above] at (N) {\large{$i^+$}};
			\node[below] at (S) {\large{$i^-$}};
			\node[above right] at (0.5,0.5) {\large{$\scri^+$}};
			\node[below right] at (0.5,-0.5) {\large{$\scri^-$}};
			
			\node[above left] at (on) {\large{$\mathcal{H}^+$}};
			\node[below left] at (os) {\large{$\mathcal{H}^-$}};
			\node[below left] at (-0.5,-0.5) {\small{$u=u_2$}};

			\node[left] at (-0.25,-0.75)  {\small{$u=u_1$}};

			\draw[name path = bottom, ultra thin, transparent] (O) -- (N) -- (-1,1);
			\tikzfillbetween[of=top and bottom]{blue, opacity=0.1};
			
			\newcommand\tanhe[1]{ (-1+exp(2*#1))/(1+exp(2*#1)) } 
			\tikzset{declare function={
					T(\t,\r)  = \fpeval{0.5*(\tanhe{\t+\r} + \tanhe{\t-\r})};
					R(\t,\r)  = \fpeval{0.5*(\tanhe{\t+\r} - \tanhe{\t-\r})};
			}}

			\draw[name path=R, line width=0.3, color = blue, samples=30,smooth,variable=\r,domain=-5.999:6] plot ({\fpeval{0.5*(\tanhe{0.15+\r} + \tanhe{0.15-\r})}},{\fpeval{0.5*(\tanhe{0.15+\r} - \tanhe{0.15-\r})}});
			
			\node[above] at (n) {\small{\color{blue} $D(R)\;$}};
			\node[left] at (0.45,0.45) {\color{red} $\Gamma(u_2)$};
			\node[right] at (0.53,0) {\color{red} $\Gamma(u_1)$};
			
			\path [name intersections={of=R and C1,by=P}];
			\path [name intersections={of=R and C2,by=Q}];
			
			\draw[name path = down, ultra thin, transparent] (Q) -- (P) -- (en);
			\draw[name path = up, ultra thin, transparent] (Q) -- (0.5,0.5) -- (en);
			\tikzfillbetween[of=up and down]{pattern=north east lines, pattern color=violet, opacity=0.2};

			\node[left] at (P)  {\scriptsize{$\quad(u_1,u_1+2R)$}};
			\node[left] at (Q)  {\scriptsize{$(u_2,u_2+2R)$}};
			\node [fill=black,inner sep=1pt] at (P) {};
			\node [fill=black,inner sep=1pt] at (Q) {};

			\draw[thick, color=red] (P) -- (en);
			\draw[thick, color=red] (Q) -- (0.5,0.5);
			\draw[thick, color=blue, samples=30,smooth,variable=\r,domain=-0.8:0.3] plot ({\fpeval{0.5*(\tanhe{0.15+\r} + \tanhe{0.15-\r})}},{\fpeval{0.5*(\tanhe{0.15+\r} - \tanhe{0.15-\r})}});
			
			\node [left] at (0.65,0.15)  {$\mathfrak{R}(u_1,u_2)$};
			
		\end{tikzpicture}
		\caption{\label{fig:Penrose-p-weights} Region suitable for the p-weighted energy estimates.}
	\end{figure}

	We now turn to prove decay in time of the energy fluxes along the light cones. To do so, we use an estimate for the \textit{p-weighted energy} of the Fackerell--Ipser-type equation. We define the following hypersurfaces:
	\begin{align*}
		D(R) &\coloneqq \{r=R\},\\
		\Gamma(u^{\circ}) &\coloneqq \{u=u^{\circ}\}\cap\{r\geq R\},\\
		\Gamma(v^{\circ}) &\coloneqq \{v=v^{\circ}\}\cap\{r\leq R\},\\
		I(u_1,u_2) &\coloneqq \mathscr{I}^+ \cap\{u_1 \leq u \leq u_2\},\\
		H(v_1,v_2) &\coloneqq \mathscr{H}^+ \cap\{v_1 \leq v \leq v_2\}.
	\end{align*}
	Let $\mathfrak{R}(u_1,u_2)$ be the region delimited by $D(R),\,\Gamma(u_1),\,\Gamma(u_2)$ ad $I(u_1,u_2)$ (see figure \ref{fig:Penrose-p-weights}).
	\begin{proposition}[\textbf{p-weighted energy estimates}]
		Let $\Phi$ be a differential one-form solving a Fackerell--Ipser-type equation \eqref{eq:FI_sigma} or \eqref{eq:FI_rho} in the region $\{(u,v,\theta_1,\theta_2,\theta_3) | u\geq u_0, v\geq v_0\}$. Let $u_0\leq u_1 \leq u_2$ and $v_0 \leq v_1 \leq v_2$. Then the following estimates hold true
		\begin{enumerate}[(i)]
			\item $(\mathbf{p=1})$-weighted estimate
			\begin{align}\label{eq:p=1}
				\int_{\Gamma(u_2)} r|\grad_{L}\Phi|^2 dv\,d\Omega+ \int_{\mathfrak{R}(u_1,u_2)} \bigg{\{}|\grad_{L}\Phi|^2 + |\grad\Phi|^2 + \frac{1}{r^2}|\Phi|^2\bigg{\}}(1-\hirami)du\,dv\,d\Omega&  \\ \nonumber \lesssim \int_{\Gamma(u_1)} r|\grad_{L}\Phi|^2 dv\,d\Omega + \mathcal{S}^{\infty}[\Phi;(u_1,u_1+2R)];&
			\end{align}
			\item $(\mathbf{p=2})$-weighted estimate
			\begin{align}\label{eq:p=2}  \int_{\Gamma(u_2)} r^2|\grad_{L}\Phi|^2 dv\,d\Omega+ \int_{\mathfrak{R}(u_1,u_2)} \bigg{\{}r|\grad_{L}\Phi|^2 + \frac{1}{r}|\grad\Phi|^2 + \frac{1}{r^3}|\Phi|^2\bigg{\}}(1-\hirami)du\,dv\,d\Omega&  \\ \nonumber \lesssim \int_{\Gamma(u_1)} r^2|\grad_{L}\Phi|^2 dv\,d\Omega + \mathcal{S}^{\infty}[\Phi;(u_1,u_1+2R)].& 
			\end{align}
		\end{enumerate}
	\end{proposition}

	\begin{proof}
		Let $R > r_{\gamma}$, and take $l(r)$ smooth radial function such that
		\begin{equation*}
			\left\{ 
			\begin{array}{ll} 
				l(r)=&0\quad\mathrm{for}\quad r\leq R\\
				l(r)=&1\quad\mathrm{for}\quad r\geq R+\delta.\end{array}\right.
		\end{equation*}
		for some $\delta > 0$. Consider identity (\ref{id:redshift}) where we choose $f$ to be
		\begin{equation*}
			f(r) = \frac{r^p}{(1-\hirami)^k},
		\end{equation*}
		where $p,k \in \{1,2\}$. We obtain
		\begin{align}\label{eq:rproof}
			\nalb\bigg{\{}l(r) \frac{r^p}{(1-\hirami)^k}|\nal\Phi|^2 \bigg{\}}  + \nal\bigg{\{}l(r) \frac{r^{p-2}}{(1-\hirami)^{k-1}}|r\grad\Phi|^2 \bigg{\}} + \nal\bigg{\{}l(r) \frac{r^p}{(1-\hirami)^k}V(r)|\Phi|^2 \bigg{\}} &  \\ \nonumber
			- \UL \bigg{(} \frac{r^p}{(1-\hirami)^k} \bigg{)}l(r)|\nal\Phi|^2 -  L \bigg{(} \frac{r^{p-2}}{(1-\hirami)^{k-1}} \bigg{)}l(r)|r\grad\Phi|^2  -  L \bigg{(}  \frac{r^p}{(1-\hirami)^k}V(r) \bigg{)}l(r)|\Phi|^2&  \\ \nonumber
			= \UL \bigg{(}l(r) \bigg{)} \frac{r^p}{(1-\hirami)^k}|\nal\Phi|^2 +  L \bigg{(}l(r)\bigg{)} \frac{r^{p-2}}{(1-\hirami)^{k-1}} |r\grad\Phi|^2 + L \bigg{(}l(r) \bigg{)}  \frac{r^p}{(1-\hirami)^k}V(r)|\Phi|^2&.
		\end{align}
		By direct computation, we have
		\begin{align}\label{eq:A}
			A) \quad	-L \bigg{(}  \frac{r^p}{(1-\hirami)^k}V(r) \bigg{)} = n(2-p)(1-\hirami)^{2-k}r^{p-3} + \mu \bigg{[}m(4-p)(1-\hirami)^{2-k} & \\ \nonumber +2n(k-1)(1-\hirami)^{1-k}\bigg{]}r^{p-5}
			+ 2m(k-1)(1-\hirami)^{1-k}\mu ^2r^{p-7},
		\end{align}
		where $(n,m)=(\frac{11}{4},\frac{1}{4})$ or $(n,m)=(\frac{7}{4},\frac{5}{4})$, depending if we are considering the case for $\rho$ or $\Sigma$. Similarly, we obtain
		\begin{align}\label{eq:B}
			B) \quad -  r^2 L \bigg{(} \frac{r^{p-2}}{(1-\hirami)^{k-1}} \bigg{)} = (2-p)(1-\hirami)^{2-k}r^{p-1} + (k-1)\mu (1-\hirami)^{1-k}r^{p-3}.
		\end{align}
		Upon integration over the region $\mathfrak{R}(u_1,u_2)$ we can make the following observations.
		\begin{enumerate}[(i)]
			\item $1-\hirami$ is bounded over $\mathfrak{R}(u_1,u_2)$.
			\item  Since the support of $\partial_r l(r)$ is contained inside the region ${R \leq r \leq R+\delta}$, all the terms on the right-hand side of \eqref{eq:rproof} can be controlled using Proposition $\ref{thm:ILED}$.
			\item The terms in $|\grad\Phi|^2$ and $|\Phi|^2$ at the left-hand side give just a positive contribution at $\mathscr{I}^+$.
			\item We can choose $R$ big enough so that the following inequality holds true
			\begin{equation*}
				-\UL \bigg{(}  \frac{r^p}{(1-\hirami)^k} \bigg{)} \gtrsim r^{p-1}\quad\forall r\geq R.
			\end{equation*}
		\end{enumerate}
		Finally, we then substitute the expressions \eqref{eq:A} and \eqref{eq:B} into \eqref{eq:rproof} and we integrate with respect to $(1-\hirami)dudv$. The claimed estimates follow by setting $(p,k)$ to be either $(1,1)$ (for \eqref{eq:p=1}) or $(2,2)$ (for \eqref{eq:p=2}).
	\end{proof}

	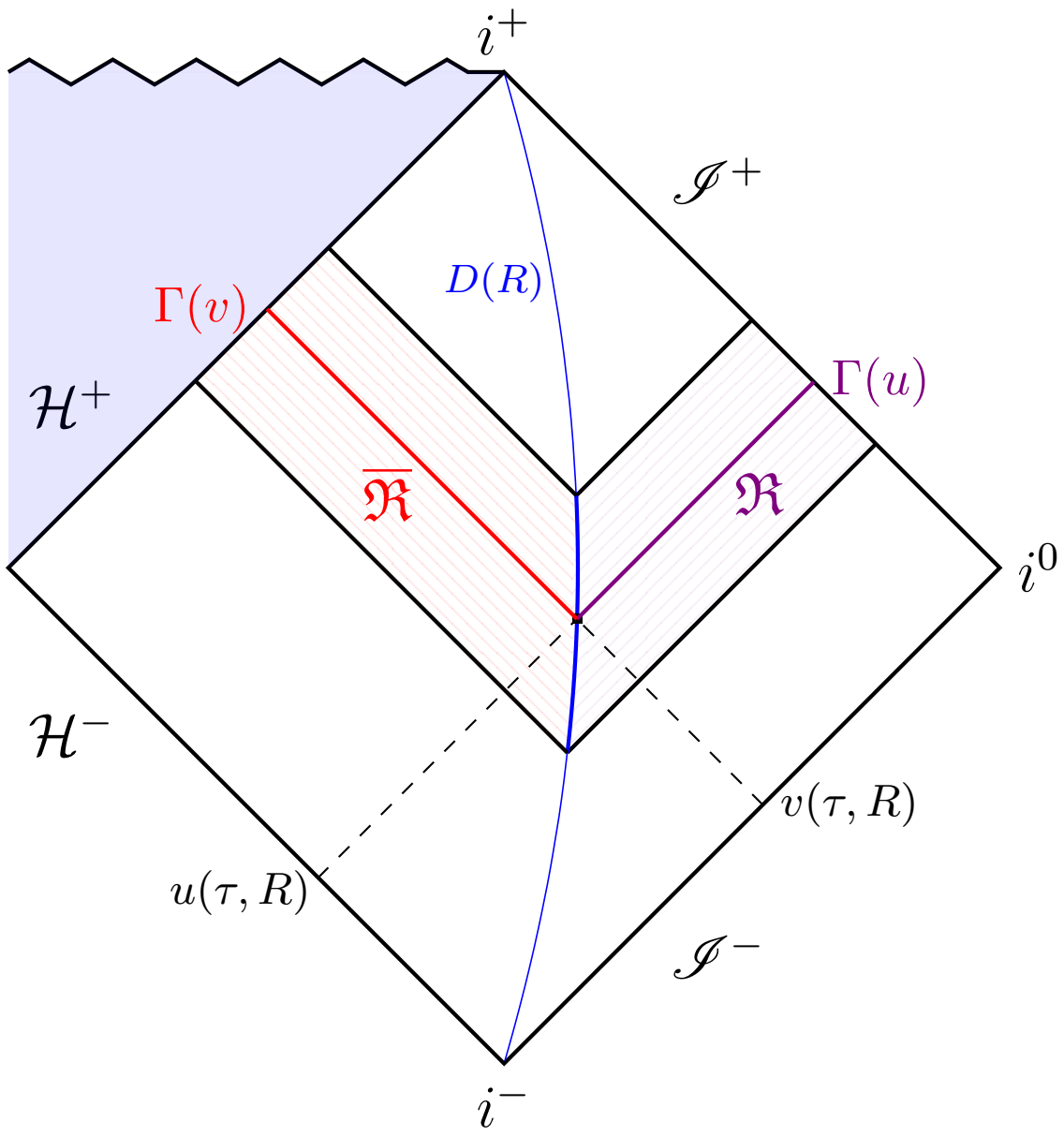
\begin{figure}
		\centering
		\begin{tikzpicture}[scale=3.5]

			\coordinate (O) at ( -1, 0); 
			\coordinate (S) at ( 0,-1); 
			\coordinate (N) at ( 0, 1);
			\coordinate (E) at ( 1, 0); 
			\draw[thick] (N) -- (E) -- (S) -- (O) -- cycle;
			
			\coordinate (Z) at (-1,1);
			\draw[name path = top, thick, decorate,decoration={zigzag,aspect=0,segment length=5.9mm}] (Z) -- (N);

			\coordinate (n) at (0,0.5);
			\coordinate (e) at (0.5,0);
			\coordinate (s) at (0,-0.5);
			\coordinate (o) at (-0.5,0);
			
			\coordinate (so) at (-0.25,-0.75);
			\coordinate (os) at (-0.75,-0.25);
			\coordinate (no) at (-0.25,0.75);
			\coordinate (on) at (-0.75,0.25);
			\coordinate (se) at (0.25,-0.75);
			\coordinate (es) at (0.75,-0.25);
			\coordinate (ne) at (0.25,0.75);
			\coordinate (en) at (0.75,0.25);

			\draw[name path=C1,ultra thin, transparent] (so) -- (en);
			\draw[name path=C2,ultra thin, transparent] (0.5,0.5) -- (-0.5,-0.5);

			\newcommand{\scri}{\mathscr{I}} 
			\node[right] at (E) {\large{$i^0$}};
			\node[above] at (N) {\large{$i^+$}};
			\node[below] at (S) {\large{$i^-$}};
			\node[above right] at (0.3,0.7) {\large{$\scri^+$}};
			\node[below right] at (0.3,-0.7) {\large{$\scri^-$}};
			
			\node[above left] at (on) {\large{$\mathcal{H}^+$}};
			\node[below left] at (os) {\large{$\mathcal{H}^-$}};

			\draw[name path = bottom, ultra thin, transparent] (O) -- (N) -- (-1,1);
			\tikzfillbetween[of=top and bottom]{blue, opacity=0.1};
			
			\newcommand\tanhe[1]{ (-1+exp(2*#1))/(1+exp(2*#1)) } 
			\tikzset{declare function={
					T(\t,\r)  = \fpeval{0.5*(\tanhe{\t+\r} + \tanhe{\t-\r})};
					R(\t,\r)  = \fpeval{0.5*(\tanhe{\t+\r} - \tanhe{\t-\r})};
			}}

			\draw[name path=R, line width=0.3, color = blue, samples=30,smooth,variable=\r,domain=-5.999:6] plot ({\fpeval{0.5*(\tanhe{0.15+\r} + \tanhe{0.15-\r})}},{\fpeval{0.5*(\tanhe{0.15+\r} - \tanhe{0.15-\r})}});

			\path [name intersections={of=R and C1,by=P}];
			\path [name intersections={of=R and C2,by=Q}];
			
			\draw[name path = down, ultra thin, transparent] (Q) -- (P) -- (en);
			\draw[name path = up, ultra thin, transparent] (Q) -- (0.5,0.5) -- (en);
			\tikzfillbetween[of=up and down]{pattern=north east lines, pattern color=violet, opacity=0.25};

			\draw[thick] (P) -- (en);
			\draw[thick] (Q) -- (0.5,0.5);
			
			\draw[thick, color=blue, samples=30,smooth,variable=\r,domain=-0.8:0.3] plot ({\fpeval{0.5*(\tanhe{0.15+\r} + \tanhe{0.15-\r})}},{\fpeval{0.5*(\tanhe{0.15+\r} - \tanhe{0.15-\r})}});

			\draw [thick,name path = B1] ($(O)!(P)!(N)$) -- (P);
			\draw [thick,name path = B2] ($(O)!(Q)!(N)$) -- (Q);
			\draw [ultra thin, transparent] ($(S)!(P)!(E)$) -- (P);
			\draw [ultra thin, transparent] ($(S)!(Q)!(E)$) -- (Q);
			
			\draw[name path = H, ultra thin, transparent] (O)--(N);
			\draw[name path = Im, ultra thin, transparent] (S)--(E);
			
			\path [name intersections={of=H and B1,by=U}];
			\path [name intersections={of=H and B2,by=V}];

			\draw[name path = su, ultra thin, transparent] (Q) -- (V) -- (U);
			\draw[name path = giu, ultra thin, transparent] (U) -- (P) -- (Q);
			\tikzfillbetween[of=su and giu]{pattern=north west lines, pattern color=red, opacity=0.30};

			\coordinate (f) at (0.625,0.375);		
			\coordinate (g) at (-0.375,-0.625);	
			\draw[thin, dashed, name path=Cu] (f)--(g);
			
			\path [name intersections={of=Cu and R,by=T}];
			\node [fill=black,inner sep=1pt] at (T) {};
			\node[left] at (-0.355,-0.655)  {\small{$u(\tau,R)$}};
			
			\draw [thick, color= violet,] (f) -- (T);
			
			\draw [thick, color= red, name path=Cvup] ($(O)!(T)!(N)$) -- (T);
			\draw [thin, dashed, name path = Cv] ($(S)!(T)!(E)$) -- (T);
			
			\path [name intersections={of=Im and Cv,by=W}];
			\node[right] at (W)  {\small{$v(\tau,R)$}};
			
			\node[above] at (-0.02,0.5) {\footnotesize{\color{blue} $D(R)$}};
			\path [name intersections={of=H and Cvup,by=Y}];
			
			\node[left] at (Y) {\color{red} $\Gamma(v)$};
			\node[right] at (f) {\color{violet} $\Gamma(u)$};
			
			\node [left] at (0.60,0.15)  {\large\color{violet}{$\mathfrak{R}$}};
			\node [left] at (-0.15,0.15)  {{\large\color{red}$\overline{\mathfrak{R}}$}};
		\end{tikzpicture}
		\caption{\label{fig:PenEnergyDecay} Energy decay along the light-cone foliation.}
	\end{figure} These p-weighted estimates have some useful direct corollaries.
	\begin{corollary}
		Let $\Phi$ be a differential one-form solving a Fackerell--Ipser-type equation  \eqref{eq:FI_sigma} or \eqref{eq:FI_rho} in the region $\{(u,v,\theta_1,\theta_2,\theta_3) | u\geq u_0, v\geq v_0\}$. Let $\{\tau_n\}_{n\in \mathbb{N}}$ be a real-valued sequence such that, $\forall n\in \mathbb{N}$
		\begin{enumerate}[(i)]
			\item $u_n \coloneqq u(\tau_n,R)\geq u_0$ and $v_n \coloneqq v(\tau_n,R)\geq v_0$,
			\item $u(\tau_0,R)=u_0$ and $v(\tau_0,R)=v_0$
			\item $\tau_n = q(n){2^n}$ for some $q(n) \in (0,1) \subseteq \mathbb{R}$.
		\end{enumerate}
		Define two auxiliary functions
		\begin{equation*}
			\left\{ 
			\begin{array}{ll} 
				F_1^{\Phi}(\tau)\coloneqq&\int_{\Gamma(u(\tau,R))}r|\nal\Phi|^2 dvd\Omega,\\
				F_2^{\Phi}(\tau)\coloneqq&\int_{\Gamma(u(\tau,R))}r^2|\nal\Phi|^2 dvd\Omega.\end{array}\right.
		\end{equation*}
		Then the following estimates hold true.
		\begin{enumerate}[(I)]
			\item For some number $\phi(n) \in [u_n\,,\,u_{n+1}]$ 
			\begin{align}\label{eq:DR1}
				F_1^{\Phi}(\tau_{\phi(n)})\lesssim \frac{1}{\tau_{\phi(n)}}\bigg{(} F_2^{\Phi}(\tau_0) + \mathcal{S}^{\infty}[\Phi;(u_0,v_0)] \bigg{)}.
			\end{align}
			\item $\forall n,m \in \mathbb{N}$
			\begin{align}\label{eq:DR2}
				\int_{\tau_{n}}^{\tau_{m}}\mathcal{S}^{\infty}[\Phi;(u(\tau,R),v(\tau,R))]d\tau \lesssim  F_1^{\Phi}(\tau_{n}) +  \mathcal{S}^{\infty}[\Phi;(u_n,v_n)] + \mathcal{S}^{\infty}[\grad_T\Phi;(u_n,v_n)].
			\end{align}
		\end{enumerate}
	\end{corollary}
	\begin{proof}
		{\large\textbf{(I)}} From the ($p=2$)-estimate (\ref{eq:p=2}) we can immediately deduce that:
		\begin{equation*}
			F_2^{\Phi}(\tau_n) \lesssim F_2^{\Phi}(\tau_0) + \mathcal{S}^{\infty}[\Phi;(u_0,v_0)];
		\end{equation*}
		moreover,
		\begin{equation*}
			\int_{\mathfrak{R}(u_n,u_{n+1})}r|\nal\Phi|^2 \lesssim F_2^{\Phi}(\tau_n) + \mathcal{S}^{\infty}[\Phi;(u_0,v_0)].
		\end{equation*}
		Combining these two observations and applying the mean value theorem in the $t$ variable yields the inequality (\ref{eq:DR1}).
		
		{\large\textbf{(II)}} The $(p=1)$-estimate \eqref{eq:p=1} implies
		\begin{equation*}
			\int_{\mathfrak{R}(u_{n},u_{m})} \bigg{\{}|\grad_{L}\Phi|^2 + |\grad\Phi|^2 + \frac{1}{r^2}|\Phi|^2\bigg{\}}(1-\hirami)du\,dv\,d\Omega \lesssim F_1^{\Phi}(\tau_{u_{n}}) + \mathcal{S}^{\infty}[\Phi;(u_{n},v_{n})].
		\end{equation*}
		Using the coarea formula we then control the T-energy flux \eqref{eq:TfluxU} integrated over $\Gamma(u)$
		\begin{equation}\label{eq:Region}
			\int_{u_{n}}^{u_{m}} \mathcal{S}_u^T[\Phi; (v_{n},\infty)]du \lesssim F_1^{\Phi}(\tau_{u_1}) + \mathcal{S}^{\infty}[\Phi;(u_{n},v_{n})].
		\end{equation}
		We now want to complement this estimate with an analogous one bounding the N-energy flux \eqref{eq:TfluxN} through $\Gamma(v)$. To do this, consider the region $\overline{\mathfrak{R}}(v_n,v_m)$ delimited by  $D(R),\,\Gamma(v_n),\,\Gamma(v_m)$ ad $H(v_n,u_m)$ (see figure \ref{fig:PenEnergyDecay}); integrating the bulk-energy \eqref{eq:high bulk} over this region \eqref{eq:bulkenergy} and using Proposition \ref{thm:highILED} we obtain
		\begin{align*}
			\int_{\overline{\mathfrak{R}}(v_n,v_m)}\mathcal{B}^H[\Phi](1-\hirami)du\,dv\,d\Omega &\lesssim \int_{u_n}^{\infty}\int_{v_n}^{\infty}\int_{\mathbb{S}^3}\mathcal{B}^H[\Phi](1-\hirami)du\,dv\,d\Omega  \\
			&\lesssim \mathcal{S}^{\infty}[\Phi;(u_{n},v_{n})] + \mathcal{S}^{\infty}[\grad_T\Phi;(u_{n},v_{n})]
		\end{align*}
		which implies, using the coarea formula,\footnote{Recall that $\mathcal{B}^H[\Phi]$ controls in a non-degenerate manner \textit{all} derivatives of $\Phi$; moreover, the r-weights in front of those derivatives can be ignored in the region we are considering.}
		\begin{align}\label{eq:RBegion}
			\int_{v_{n}}^{v_{m}} \mathcal{S}_v^N[\Phi; (u_{n},\infty)]dv \lesssim \mathcal{S}^{\infty}[\Phi;(u_{n},v_{n})] + \mathcal{S}^{\infty}[\grad_T\Phi;(u_{n},v_{n})].
		\end{align}
		Summing the two estimates \eqref{eq:Region} and \eqref{eq:RBegion} and doing a straightforward change of variables, we obtain
		\begin{align*}
			\int_{\tau_{n}}^{\tau_{m}}\mathcal{S}^{\infty}[\Phi;(u(\tau,R),v(\tau,R))]d\tau \lesssim \mathcal{S}^{\infty}[\Phi;(u_n,v_n)] + \mathcal{S}^{\infty}[\grad_T\Phi;(u_n,v_n)] + F_1^{\Phi}(\tau_{n}),
		\end{align*}
		which is the claim.
	\end{proof}
	We are ready to prove energy decay along the light-cones foliation.
	\begin{theorem}[\textbf{Light cones energy decay}]\label{thm:FoliationDecay}
		Let $\Phi$ be a differential one-form solving a Fackerell--Ipser-type equation \eqref{eq:FI_sigma} or \eqref{eq:FI_rho} in the region $\{(u,v,\theta_1,\theta_2,\theta_3) | u\geq u_0, v\geq v_0\}$.\\
		Assume that the following quantity, depending only on the initial data, is finite
		\begin{align}
			\| \Phi\|_{\nabla}(u_0,v_0) \coloneqq F_2^{\Phi}(t(u_0,v_0)) +\mathcal{S}^{\infty}[\Phi;(u_0,v_0)] + F_2^{\grad_T\Phi}(t(u_0,v_0))  &  \\ \nonumber +\mathcal{S}^{\infty}[\grad_T\Phi;(u_0,v_0)] + \mathcal{S}^{\infty}[\grad_T(\grad_T\Phi);(u_0,v_0)].&
		\end{align}
		Then the asymptotic energy flux (\ref{eq:TfluxINF}) decays quadratically in time, i.e. $\forall t>t(u_0,v_0)$ there exist a uniform constant $C$ independent form the initial data such that
		\begin{equation}
			\mathcal{S}^{\infty}[\Phi;(u(t,R),v(t,R))] \leq C \frac{\| \Phi\|_{\nabla}(u_0,v_0)}{t^2}
		\end{equation}
		for $R$ big enough.		
	\end{theorem}
	\begin{proof}
		Take a real-valued sequence $\{\tau_n\}_{n\in \mathbb{N}}$ as before. After fixing $R\in\mathbb{R}^+$ big enough to ensure that the previous results are valid, we introduce the shortened notation
		\begin{equation*}
			\mathcal{S}[\Phi;t] \coloneqq \mathcal{S}^{\infty}[\Phi;(u(t,R),v(t,R))].
		\end{equation*}
		We recall that in Corollary \ref{cor:energymonotonicity} we established the monotonicity of the asymptotic energy flux. Combining this result with the estimate (\ref{eq:DR2}), we get, for a generic $\tau_n$,
		\begin{align*}
			\mathcal{S}[\Phi;\tau_n] = \frac{1}{\tau_n-\tau_0} \int_{\tau_0}^{\tau_n}\mathcal{S}[\Phi;\tau_n]d\tau \lesssim \frac{1}{\tau_n} \int_{\tau_0}^{\tau_n}\mathcal{S}[\Phi;\tau]d\tau & \\
			\lesssim  \frac{ F_1^{\Phi}(\tau_{n}) +  	\mathcal{S}[\Phi;\tau_0] + \mathcal{S}[\grad_T\Phi;\tau_0]}{\tau_n};
		\end{align*}
		by commuting the Fackerell--Ipser-type equation with $\grad_T$ we obtain the same result for $\grad_T\Phi$:
		\begin{align*}
			\mathcal{S}[\grad_T\Phi;\tau_n]
			\lesssim  \frac{ F_1^{\grad_T\Phi}(\tau_{n}) +  	\mathcal{S}[\grad_T\Phi;\tau_0] + \mathcal{S}[\grad_T(\grad_T\Phi);\tau_0]}{\tau_n}.
		\end{align*}
		We now want to apply the mean value theorem to (\ref{eq:DR2}) for $(n,m) = (n,n+1)$, obtaining
		\begin{align*}
			\mathcal{S}[\Phi;\tau_{\psi(n)}] \lesssim \frac{F_1^{\Phi}(\tau_{n}) +  \mathcal{S}[\Phi;\tau_n] + \mathcal{S}[\grad_T\Phi;\tau_n]}{\tau_{\psi(n)}}
		\end{align*}
		for some $\psi(n) \in [u_n\,,\,u_{n+1}]$. Finally, we combine the two previous estimates with the bound on $F_1^{\Phi}(\tau_n)$ given by (\ref{eq:DR1}) to obtain
		\begin{align*}
			\mathcal{S}[\Phi;\tau_{\omega(n)}] \lesssim \frac{F_2^{\Phi}(\tau_0) + F_2^{\grad_T\Phi}(\tau_0) + \mathcal{S}[\Phi;\tau_0] + \mathcal{S}[\grad_T\Phi;\tau_0] + \mathcal{S}[\grad_T(\grad_T\Phi);\tau_0]}{\tau^2_{\omega(n)}}
		\end{align*}
		where again $\omega(n) \in [u_n\,,\,u_{n+1}]$. The proof is concluded by the observation that, thanks to the monotonicity of the energy flux, we can remove the restriction to the various sequences $\tau_n,\,\tau_{\phi(n)},\,...$ and obtain decay along the whole foliation.
	\end{proof}

	\begin{corollary}
		Let $\Sigma, \, \rho$ be such that $\Phi_{\Sigma}, \, \Phi_{\rho}$, as defined in (\ref{eq:FiSigmaDef}), satisfy (\ref{eq:FISigma}) in the region $\{(u,v,\theta_1,\theta_2,\theta_3) | u\geq u_0, v\geq v_0\}$. Then upon subtracting an appropriate stationary solution $\rho_{stat}$, which is entirely determined by the initial data, for any fixed pair $(u,v), \, u\geq u_0, \, v\geq v_0$ with $r(u,v)$ big enough and finite, the Maxwell components $\Sigma$ and $\rho$ satisfy the following decay estimates
		\begin{align}
			\label{eq:energyB}\|\Sigma\|^2_{L^2(\mathbb{S}^3_{u,v})} &\lesssim \frac{\| \Phi_{\Sigma}\|_{\nabla}(u_0,v_0)}{t^2},\\
			\label{eq:energyE}\|\rho\|^2_{L^2(\mathbb{S}^3_{u,v})} &\lesssim \frac{\| \Phi_{\rho}\|_{\nabla}(u_0,v_0)}{t^2}.
		\end{align}
		where $\mathbb{S}^3_{u,v}$ is the 3-sphere of radius $r(u,v)$.
	\end{corollary} 
	
	\begin{proof}
		Theorem \ref{thm:FoliationDecay} immediately grants direct control over $\|\Sigma\|_{L^2(\mathbb{S}^3)}$ and $\|\grad\rho\|_{L^2(\mathbb{S}^3)}$. For this to imply control over $\|\rho\|_{L^2(\mathbb{S}^3)}$ we first have to subtract from $\rho$ its zeroth mode solution. The zeroth mode solution corresponds to the \emph{topological electric charge} obtained integrating the dual of the Maxwell--Faraday tensor over any three sphere of fixed radius $r = r(u,v)$
		\begin{equation*}
			q_E = \frac{1}{4\pi}\int_{\mathbb{S}_{u,v}^3} *F= \frac{1}{4\pi}\int_{\mathbb{S}_{u,v}^3}\rho\; d\Omega.
		\end{equation*}
		By elementary topological arguments, the value of $q_E$ does not depend on the specific 3-sphere we choose, and hence given any initial datum $F_{(u_0,v_0)}$ it is \emph{a priori} possible to read off which stationary solution $\rho_{\textup{stat}}$ one needs to subtract in order to obtain the estimate \eqref{eq:energyE}.
	\end{proof}

	\begin{remark}
		Topological charges give rise to stationary configurations of the electromagnetic field, which we need to subtract from the dynamical solutions in order to prove decay \textit{to zero}.
		The fact that non-trivial stationary solutions exist even if we are considering the source free Maxwell equations \eqref{eq:MAXWELL} is a consequence of the fact that Schwarzschild--Tangherlini spacetimes have non-trivial topology.
		Contrary to the $(3+1)$-dimensional case \cite{GR2025}, we do not have to deal about topological magnetic charges to prove estimate \eqref{eq:energyB}; these charges would in fact result by integrating $F_{stat}$ over a $2$-sphere, which is necessarily trivial since $2$-spheres are contractible in Schwarzschild--Tangherlini spacetimes.
	\end{remark}

	\section{Energy boundedness and decay for the extremal components}\label{Sec.Energy Boundedness and Decay for the extremal components of $F$}
	In this section we use the Maxwell equations (\ref{eq:PasqAlpha})-(\ref{eq:newMaxwell}) to translate the previous energy boundedness and decay result for the middle components into one for the extremal ones. The idea is to use the Maxwell equations (combined with an elliptic estimate) to bound $\alpha$, $\ab$ and their gradients with a suitable derivative of $r^p\rho$ and $r^q\Sigma$. Then, with an appropriate choice of $p$ and $q$, we can control everything in terms of the energy fluxed we studied in the previous section.
	We recall the definitions of the re-scaled Maxwell components appearing in the energy fluxes of our main theorem
	\begin{align*}
		\Phi_{\alpha} &\coloneqq r^{\frac{3}{2}}\alpha & \Phi_{\ab} &\coloneqq r^{\frac{3}{2}}\ab & \Phi_{\rho} &\coloneqq \grad\left(r^{\frac{7}{2}}\rho\right) &  \Phi_{\Sigma} &\coloneqq r^{\frac{5}{2}}\Sigma.
	\end{align*}
	We state a preliminary lemma
	\begin{lemma}\label{le:stimepre-ellittiche}
		Let $(\alpha, \, \ab, \, \rho, \, \Sigma)$ be a solution to the Maxwell equations in the region $\{(u,v,\theta_1,\theta_2,\theta_3) | u\geq u_0, v\geq v_0\}$; then, $\forall u\geq u_0,\,v\geq v_0$ the following estimates hold true 
		\begin{align}
			\label{eq:stimadivA}\|r\di\Phi_{\alpha}\|^2_{L^2(\mathbb{S}^3_{u,v})} &\lesssim \|r\grad\left(r\di\Phi_{\alpha}\right)\|^2_{L^2(\mathbb{S}^3_{u,v})} \lesssim V_{\rho}\|\Phi_{\rho}\|^2 +  \|\grad_{L}\Phi_{\rho}\|^2_{L^2(\mathbb{S}^3_{u,v})},\\
			\label{eq:stimadivAB}\|r\di\Phi_{\ab}\|^2_{L^2(\mathbb{S}^3_{u,v})} &\lesssim \|r\grad\left(r\di\Phi_{\ab}\right)\|^2_{L^2(\mathbb{S}^3_{u,v})} \lesssim V_{\rho}\|\Phi_{\rho}\|^2 +  (1-\hirami)^{-2}\|\grad_{\UL}\Phi_{\rho}\|^2_{L^2(\mathbb{S}^3_{u,v})},\\
			\label{eq:stimarotA}\|r\rot\Phi_{\alpha}\|^2_{L^2(\mathbb{S}^3_{u,v})} &\lesssim V_{\Sigma}\|\Phi_{\Sigma}\|^2 +  \|\grad_{L}\Phi_{\Sigma}\|^2_{L^2(\mathbb{S}^3_{u,v})},\\
			\label{eq:stimarotAB}\|r\rot\Phi_{\ab}\|^2_{L^2(\mathbb{S}^3_{u,v})} &\lesssim V_{\Sigma}\|\Phi_{\Sigma}\|^2 +  (1-\hirami)^{-2}\|\grad_{\UL}\Phi_{\Sigma}\|^2_{L^2(\mathbb{S}^3_{u,v})},
		\end{align}where $\mathbb{S}^3_{u,v}$ is the 3-sphere of radius $r(u,v)$.
	\end{lemma}
	\begin{proof}
		We start from the re-scaled Maxwell equation (\ref{eq:quad.div}): if we take the gradient $r\grad$ of this equation, then using the commutation relations \ref{cor:commST} and isolating the appropriate weights in $r$ we immediately obtain the second estimate in (\ref{eq:stimadivA}). Then the first estimate follows by observing that, for a generic differential 1-form $\omega$ over the $3$-sphere, a basic Poincaré argument ensures that
		\begin{equation*}
			\|\di\omega\|^2_{L^2(\mathbb{S}^3_{u,v})} \lesssim 	\|r\grad\left(\di\omega\right)\|^2_{L^2(\mathbb{S}^3_{u,v})}.
		\end{equation*}
		In the same way, isolating the appropriate powers of $r$ in (\ref{eq:quad.curl}) immediately yields the estimate in (\ref{eq:stimarotA}).
		The $\ab$ estimates (\ref{eq:stimadivAB}), (\ref{eq:stimarotAB}) are obtained in the exact same way.
	\end{proof}

	From the Poincaré inequality \ref{le:PoincaréEX} and the elliptic estimate \ref{Prop:elliptic} we immediately deduce the following result
	\begin{corollary}
		Let $(\alpha, \, \ab, \, \rho, \, \Sigma)$ be a solution to the Maxwell equations in the region $\{(u,v,\theta_1,\theta_2,\theta_3) | u\geq u_0, v\geq v_0\}$; then, $\forall u\geq u_0,\,v\geq v_0$ the following estimates hold true
		\begin{align}
			\label{eq:stimaPhiA}\|\Phi_{\alpha}\|^2_{L^2(\mathbb{S}^3_{u,v})} \lesssim & 	\|r\grad\Phi_{\alpha}\|^2_{L^2(\mathbb{S}^3_{u,v})} \lesssim V_{\rho}\|\Phi_{\rho}\|^2 + V_{\Sigma}\|\Phi_{\Sigma}\|^2 + \|\grad_{L}\Phi_{\rho}\|^2_{L^2(\mathbb{S}^3_{u,v})} + \|\grad_{L}\Phi_{\Sigma}\|^2_{L^2(\mathbb{S}^3_{u,v})}, \\
			\label{eq:stimaPhiAB}\|\Phi_{\ab}\|^2_{L^2(\mathbb{S}^3_{u,v})} \lesssim & 	\|r\grad\Phi_{\ab}\|^2_{L^2(\mathbb{S}^3_{u,v})} \lesssim V_{\rho}\|\Phi_{\rho}\|^2 + V_{\Sigma}\|\Phi_{\Sigma}\|^2 + (1-\hirami)^{-2}\left(\|\grad_{\UL}\Phi_{\rho}\|^2_{L^2(\mathbb{S}^3_{u,v})} + \|\grad_{\UL}\Phi_{\Sigma}\|^2_{L^2(\mathbb{S}^3_{u,v})}\right).
		\end{align}
	\end{corollary}
	We can now prove the main theorem of this section, which will allow us to show how the asymptotic energy flux defined for the Fackerell--Ipser-type equations is enough to control the whole energy flux we defined for the Maxwell system.
	\begin{theorem}\label{L^2AAB}
		Let $(\alpha, \, \ab, \, \rho, \, \Sigma)$ be a solution to the Maxwell equations in the region $\{(u,v,\theta_1,\theta_2,\theta_3) | u\geq u_0, v\geq v_0\}$; then, $\forall u_1\geq u_0,\, v_1\geq v_0$ the following estimates hold true
		\begin{align} \label{eq:stimaALPHA}&\int_{v_1}^{\infty}\int_{\mathbb{S}^3(u_1,v)}|\Phi_{\alpha}|^2 + |r\grad\Phi_{\alpha}|^2 + |\grad_L\Phi_{\ab}|^2 + \frac{1}{r}|\Phi_{\ab}|^2d\Omega dv\\ \nonumber
			&\lesssim\mathcal{S}^N_{v_1}[\Phi_{\rho};(u_1,\infty)]+ \mathcal{S}^N_{v_1}[\Phi_{\Sigma};(u_1,\infty)] + \mathcal{S}^T_{u_1}[\Phi_{\rho};(v_1,\infty)]+ \mathcal{S}^T_{u_1}[\Phi_{\Sigma};(v_1,\infty)],\\
			\label{eq:stimaALPHABAR}&\int_{u_1}^{\infty}\int_{\mathbb{S}^3(u,v_1)}|\Phi_{\ab}|^2 + |r\grad\Phi_{\ab}|^2 + |\grad_{\UL}\Phi_{\alpha}|^2 + |\Phi_{\alpha}|^2d\Omega dv\\ \nonumber
			&\lesssim\mathcal{S}^N_{v_1}[\Phi_{\rho};(u_1,\infty)]+ \mathcal{S}^N_{v_1}[\Phi_{\Sigma};(u_1,\infty)] + \mathcal{S}^T_{u_1}[\Phi_{\rho};(v_1,\infty)]+ \mathcal{S}^T_{u_1}[\Phi_{\Sigma};(v_1,\infty)].
		\end{align}
	\end{theorem}	
	\begin{proof}
		We begin by observing that the previous corollary immediately grants control on $\|\Phi_{\alpha}\|_{\mathbb{S}^3(u_1,v)}, \, \|r\grad\Phi_{\alpha}\|_{\mathbb{S}^3(u_1,v)}$ integrated on the outgoing cone, and on $\|\Phi_{\ab}\|_{\mathbb{S}^3(u,v_1)}, \, \|r\grad\Phi_{\ab}\|_{\mathbb{S}^3(u,v_1)}$ integrated on the ingoing cone. To complete the proof, we re-scale the Maxwell components in the transport equations (\ref{eq:ATransST}), (\ref{eq:ABTransST}) by an appropriate power of $r$ to obtain
		\begin{align}\label{eq:transALPHA}
			(1-\hirami)^{-1}\grad_{\UL} \Phi_{\alpha} &= \frac{1}{r^2}\left[r\rot\left(\Phi_{\Sigma}\right) + \Phi_{\rho}-(1-\hirami)\Phi_{\ab}\right],\\\label{eq:transAB}
			\grad_{L} \Phi_{\ab} + 2\frac{\hirami}{r}\Phi_{\ab} &= \underbrace{\frac{1}{r^2}\left[r\rot\left(\Phi_{\Sigma}\right) - \Phi_{\rho}+\Phi_{\alpha}\right]}_{rhs}.
		\end{align}
		(\ref{eq:transAB}) is red-shifted. We contract it with $\Phi_{\ab}$, take its $L^2_{\mathbb{S}^3(u_1,v)}$-norm and integrate it on the outgoing cone; then, if we use the basic estimate for $1$-forms $(\vartheta, \omega) \lesssim \epsilon|\vartheta|^2 + \frac{1}{\epsilon}|\omega|^2$ to control the product at the right hand side, we obtain
		\begin{equation}\label{eq:rhs}
			\int_{v_1}^{v_2}\frac{1}{r} \|\Phi_{\ab}\|^2_{\mathbb{S}^3(u_1,v)} dv +  \|\Phi_{\ab}\|^2_{\mathbb{S}^3(u_1,v_2)}  \lesssim \int_{v_1}^{v_2}r |rhs|^2dv +\|\Phi_{\ab}\|^2_{\mathbb{S}^3(u_1,v_1)}.
		\end{equation}
		To conclude the proof of (\ref{eq:stimaALPHA}), we observe that
		\begin{enumerate}[(i)]
			\item in virtue of (\ref{eq:stimaPhiA}), the first term at the right-hand side in the previous equation is controlled by the fluxes $\mathcal{S}^T_{u_1}[\Phi_{\rho};(v_1,v_2)] + \mathcal{S}^T_{u_1}[\Phi_{\Sigma};(v_1,v_2)]$;
			\item the second term at the right-hand side is trivially controlled by its integral between $u_1$ and $u_2$ along the ingoing cone and hence, thanks to (\ref{eq:stimaPhiAB}), by the fluxes $\mathcal{S}^N_{v_1}[\Phi_{\rho};(u_1,u_2)]+ \mathcal{S}^N_{v_1}[\Phi_{\Sigma};(u_1,u_2)]$.
		\end{enumerate}
		Finally, we turn to the transport equation \eqref{eq:transALPHA}; this equation is not red-shifted, but thanks to the previous argument we control the $L^2_{\mathbb{S}^3(u_1,v)}$-norm of every term at the right-hand side integrated on both the outgoing and the ingoing cone.\footnote{In particular, we control the flux on the ingoing cone \textit{uniformly} in $v$, and the flux on the outgoing cone \textit{uniformly} in $u$.} By the fundamental theorem of calculus, integrating over $[u_1,\infty]$ with respect to $(1-\hirami)du$ immediately yields
		\begin{equation*}
			\|\Phi_{\alpha}\|_{\mathbb{S}^3(u,v)}^2 \lesssim \|\Phi_{\alpha}\|_{\mathbb{S}^3(\infty,v)}^2 + \int_{u}^{\infty}(1-\hirami)^{-1}\|\grad_{\UL}\Phi_{\alpha}\|_{\mathbb{S}^3(u,v)}^2(1-\hirami)du.
		\end{equation*}
		(\ref{eq:stimaALPHA}) then follows by integrating the previous estimate on the rectangle $[u_1,\infty]\times[v_1,\infty]$, and controlling the second term at the right-hand side thanks to the transport equation \eqref{eq:transALPHA}.
	\end{proof}
	As a corollary, we immediately get control over the $\mathcal{E}$-flux appearing in our main result.
	\begin{corollary}\label{cor:final}
		Let $(\alpha, \, \ab, \, \rho, \, \Sigma)$ be a solution to the Maxwell equations in the region $\{(u,v,\theta_1,\theta_2,\theta_3) | u\geq u_0, v\geq v_0\}$; then, $\forall u_1\geq u_0,\, v_1\geq v_0$ the following estimate holds true
		\begin{align}
			\mathcal{E}^{\infty}[\alpha, \ab, \rho, \Sigma;(u_1,v_1)] \lesssim \mathcal{S}^{\infty}[\Phi_{\rho};(u_1,v_1)] + \mathcal{S}^{\infty}[\Phi_{\Sigma};(u_1,v_1)].
		\end{align}
	\end{corollary}
	This concludes the proof of the main result Theorem \ref{thm:MAIN}. In particular, combining Corollary \ref{cor:final} with Corollary \ref{cor:energymonotonicity} yields the energy boundedness statement, while if we combine it with Theorem \ref{thm:FoliationDecay} we obtain the energy decay statement.

	\appendix

	\section{Results from Hodge--de Rham theory}\label{Appendix A}
	
	In this appendix, we collect the definitions and results from Hodge--de Rham theory of differential forms that we apply in the paper.

	\subsection{Basic definitions}\label{Subsec.Main definitions}
	
	Let $(\mathcal{M},g)$ be a $3$-dimensional\footnote{The definitions and results presented in this appendix apply to compact Riemannian manifolds of arbitrary dimension. Here we fix the dimension of $\mathcal{M}$ so that we can make an explicit choice of sign in the case of differential operators on our foliation $3$-spheres.} compact Riemannian manifold of non-negative Ricci curvature $Ric$. Let $\mathcal{T}(n,m)_{\mathcal{M}}$ be the space of $(n,m)$-tensor fields and $\Lambda^k(\mathcal{M})$ be the space of differential k-forms over $\mathcal{M}$. Let also $D$, $\varepsilon$ and $*$ be respectively the Levi-Civita connection, the volume form and the Hodge duality operator of $(\mathcal{M},g)$. $Ric$ will denote the Ricci curvature tensor associated with $D$. We define the following differential operators and index contractions.

	\begin{enumerate}[(i)]
		
		\item \textbf{Gradient} 
		\begin{align*}
			&D\,:\, \mathcal{T}(0,k)_{\mathcal{M}} \rightarrow \mathcal{T}(0,k+1)_{\mathcal{M}},\\ \nonumber
			&DA \,:\, (e_b,e_{a_1},...,e_{a_k}) \mapsto (D_bA)_{{a_1}\,...\,{a_k}}.
		\end{align*}
		\item \textbf{Adjoint covariant derivative} 		            
		\begin{align*}
			&D^*\,:\, \mathcal{T}(0,k)_{\mathcal{M}} \rightarrow \mathcal{T}(0,k-1)_{\mathcal{M}},\\ \nonumber
			&D^*A \,:\, (e_{a_2},...,e_{a_k}) \mapsto  -(g^{-1})^{bc}(A_{b}\Phi)_{c\,{a_2}\,...\,{a_k}}=:-\textup{div}A_{{a_2}\,...\,{a_k}}.
		\end{align*}
		\item \textbf{de Rham differential}
		\begin{align*}
			&d\,:\, \Lambda^k(\mathcal{M}) \rightarrow \Lambda^{k+1}(\mathcal{M}),\\ \nonumber
			&d\Phi \,:\, (e_b,e_{a_1},...,e_{a_k}) \mapsto (D_{[b}\Phi)_{{a_1}\,...\,{a_k}]}.
		\end{align*}
		\item \textbf{de Rham codifferential}
		\begin{align*}
			&\delta\,:\, \Lambda^k(\mathcal{M}) \rightarrow \Lambda^{k-1}(\mathcal{M}),\\ \nonumber
			&\delta\Phi \coloneqq (-1)^{k}*d*\Phi \quad(\mathrm{for} \;\; k>0), \quad \;\;\delta\Phi \coloneqq 0\quad(\mathrm{for} \;\; k=0).
		\end{align*}
		\item \textbf{Curl}
		\begin{align*}
			&\textup{curl} :\, \Lambda^1(\mathcal{M}) \rightarrow \Lambda^{1}(\mathcal{M}),\\ \nonumber
			&\textup{curl}\omega\,:\, e_a \mapsto (*(d\omega))(e_a)= \varepsilon_a^{\quad bc}(D_{b}\Phi)_c.
		\end{align*}
		\item \textbf{Hodge Laplacian} (or \textbf{Laplace--Beltrami operator})
		\begin{align*}
			&\Delta_H \,:\, \Lambda^k(\mathcal{M}) \rightarrow \Lambda^{k}(\mathcal{M}),\\ \nonumber
			&\Delta_H\Phi \coloneqq (d\delta + \delta d)\Phi.
		\end{align*}
		\item \textbf{Connection Laplacian} (or \textbf{Riemannian Laplacian})
		\begin{align*}
			&\Delta_R \coloneqq -D^*D\,:\, \mathcal{T}(0,k)_{\mathcal{M}} \rightarrow \mathcal{T}(0,k)_{\mathcal{M}},\\ \nonumber
			&\Delta_RA: (e_{a_1},...,e_{a_k}) \mapsto (g^{-1})^{bc}(\{D_{b}D_{c} - D_{D_{b}e_{c}}\}A)_{a_1,...,a_k}.
		\end{align*}
		\item \textbf{Index contractions} For $\theta,\, \omega \in \Lambda^1(\mathcal{M})$ and $A,\, B \in \mathcal{T}(0,k)_{\mathcal{M}}$
		\begin{align*}
			&A\cdot B \coloneqq (g^{-1})^{a_1,b_1}\cdot\cdot\cdot (g^{-1})^{a_n,b_n}A_{a_1...a_n}B_{b_1...b_n},\\
			&(\theta, \omega) \coloneqq \theta \cdot \omega,\\ 
			&	|A|^2 \coloneqq A \cdot A.
		\end{align*}
	\end{enumerate}

	\subsection{Fundamental identities}\label{Subsec.Fundamental results}
	
	We now state some fundamental identities in Hodge--de Rham theory. For further details, the reader may consult \cite[Ch.10]{vonWestenholz}, \cite[Ch.9]{Petersen}, and \cite{Bochner}.
	
	Given $f\in\Lambda^0(\mathcal{M})$ and $\omega\in\Lambda^1(\mathcal{M})$, the following identities hold true.
	\begin{enumerate}[(i)]
		\item \textit{Basic identities}
		\begin{align*}
			Df&=df,\\
			\delta \omega &= -\textup{div}\omega,\\
			\Delta_H f &= -\textup{div}(Df),\\
			\Delta_H \omega &= -D(\textup{div}\omega) + \textup{curl}(\textup{curl}\omega).
		\end{align*}
		\item \textit{Fundamental property of the adjoint covariant derivative}
		
		Given $\Phi\in\Lambda^k(\mathcal{M})$ and $\Psi\in\Lambda^{k+1}(\mathcal{M})$, we have
		\begin{equation}\label{eq:adjointD}
			\int_{\mathcal{M}} (D\Phi) \cdot \Psi  dV = \int_{\mathcal{M}} \Phi \cdot (D^*\Psi) \;dV.
		\end{equation}
		\item \textit{Weitzenb{\"o}ck-Lichnerowicz-Bochner identity}
		\begin{align}\label{eq:Boch0}
			\Delta_R f &= -\Delta_H f,\\ \label{eq:Boch1}
			\Delta_R \omega &= -\Delta_H \omega + Ric(\omega^{\sharp},-).
		\end{align}
		\item \textit{Fundamental properties the Hodge--de Rham operators}
		\begin{align*}
			&*\circ * = (-1)^{k(3-k)+1},\\
			&*1 =dV,\\
			&d\circ d=0,\\
			&\delta \circ \delta=0,\\
			&*\circ\delta\circ d = d\circ\delta\circ *,\\
			&\delta \circ * = (-1)^{4-k}*d,\\
			&\Delta_H = (d+\delta)^2,\\
			&d\circ\Delta_H = \Delta_H \circ d,\\
			&\delta\circ\Delta_H = \Delta_H \circ \delta,\\
			&*\circ\Delta_H = \Delta_H \circ *.
		\end{align*}
		\item One cane easily prove the following identities
		\begin{align*}
			\textup{curl} \circ D &= 0,\\
			\textup{div} \circ \textup{curl} & = 0,\\
			D(\Delta_H f) &= \Delta_H(Df),\\
			\textup{div}(\Delta_H\omega) &= \Delta_H(\textup{div}\omega).
		\end{align*}
	\end{enumerate}
	We will now state some fundamental results from Hodge theory for general dimension $n$.\footnote{See \cite[Ch.10]{vonWestenholz} for the definition in general dimension of the differential operators introduce above.}
	\begin{proposition}
		Let ($\mathcal{M}$,g) be a compact Riemannian manifold of dimension $n$ and $\omega\in\Lambda^k(\mathcal{M})$. Then,
		\begin{equation}
			\Delta\omega = 0 \iff d\omega =0\;\; \mathrm{and} \;\; \delta\omega = 0.
		\end{equation}
	\end{proposition}
	\begin{theorem}[\textbf{Hodge Theorem}]
		Let ($\mathcal{M}$,g) be a compact oriented Riemannian manifold of dimension $n$. We define the following subspaces of $\Lambda^k(\mathcal{M})$
		\begin{align*}
			d\Lambda^{k-1}(\mathcal{M}) &\coloneqq \{d\alpha\in\Lambda^k(\mathcal{M}) \mid \alpha \in \Lambda^{k-1}(\mathcal{M}) \}, \\
			\delta\Lambda^{k+1}(\mathcal{M}) &\coloneqq \{\delta\beta\in\Lambda^k(\mathcal{M}) \mid \beta \in \Lambda^{k+1}(\mathcal{M}) \}, \\
			\Delta\Lambda^{k}(\mathcal{M}) &\coloneqq \{\Delta\lambda\in\Lambda^k(\mathcal{M}) \mid \lambda \in \Lambda^{k}(\mathcal{M}) \},\\
			\mathbb{H}^k(\mathcal{M}) &\coloneqq \{\gamma\in\Lambda^{k}(\mathcal{M}) \mid \Delta\gamma=0\}.
		\end{align*}
		Then $\forall k \in [0,n]$ the following orthogonal\footnote{Here \textit{orthogonal} is intended with respect to the natural bundle inner product over $\Lambda^{k}(\mathcal{M})$, i.e. $\langle\langle \omega,\eta \rangle\rangle \coloneqq \int_{\mathcal{M}}\omega \wedge *\eta$.} direct sum decompositions holds true
		\begin{align*}
			\Lambda^k(\mathcal{M}) &= \Delta\Lambda^{k}(\mathcal{M}) \oplus \mathbb{H}^k(\mathcal{M})  \\
			&= d\delta\Lambda^{k}(\mathcal{M}) \oplus \delta d\Lambda^{k}(\mathcal{M}) \oplus \mathbb{H}^k(\mathcal{M}) \\
			&= d\Lambda^{k-1}(\mathcal{M}) \oplus \delta\Lambda^{k+1}(\mathcal{M}) \oplus \mathbb{H}^k(\mathcal{M}).
		\end{align*}
	\end{theorem}
	\begin{corollary}[\textbf{Hodge Decomposition}]
		For any $\omega \in \Lambda^{k}(\mathcal{M}) $, there exists a unique triple $\alpha \in \Lambda^{k-1}(\mathcal{M})$, $\beta \in \Lambda^{k+1}(\mathcal{M})$, $\gamma \in \mathbb{H}^{k}(\mathcal{M})$ such that
		\begin{equation}
			\omega = d\alpha + \delta\beta + \gamma.
		\end{equation}
		Equivalently, the previous decomposition can be restated as follows
		\begin{align}
			\omega &= d\psi + \Psi =\varphi + \delta \mathbb{\varPhi}
		\end{align}
		where
		\begin{itemize}
			\item $\psi\in \Lambda^{k-1}(\mathcal{M})$,
			\item $\Psi \in \Lambda^{k}(\mathcal{M})$ and $\delta\Phi = 0$,
			\item $\varphi\in\Lambda^{k}(\mathcal{M})$ and $d\varphi = 0$,
			\item $\varPhi\in\Lambda^{k+1}(\mathcal{M})$.
		\end{itemize}
	\end{corollary}
	\begin{corollary}
		Let ($\mathcal{M}$,g) be a compact Riemannian manifold of dimension $n$. Then,
		\begin{equation}
			\mathrm{dim}\{\mathbb{H}^k(\mathcal{M}) \} = b_k = \mathrm{dim}\{\mathbb{H}^{n-k}(\mathcal{M}) \} = b_{n-k} ,
		\end{equation}
		where $b_k$ is the k-th Betti number of $\mathcal{M}$.		
	\end{corollary}

	\subsection{Differential forms on the round sphere}\label{Subsec.Controlling differential forms on the round sphere}
	
	As an immediate application of the definitions and identities above, we can prove useful estimates for differential forms over the round $n$-sphere $\mathbb{S}^n$. We will be particularly interested in the case $n=3$. 
	\begin{proposition}
		There exist no non-trivial harmonic 1-forms over the round $n$-sphere $\mathbb{S}^n$ for $n>1$.
	\end{proposition}
	\begin{proof}
		The result immediately follows from the fact that, for the round $n$-sphere,
		\begin{equation*}
			\left\{ 
			\begin{array}{ll} 
				b_k(\mathbb{S}^n)=&1\quad\mathrm{for}\quad k=0,\,n\\
				b_k(\mathbb{S}^n)=&0\quad\mathrm{otherwise}.\end{array}\right.
		\end{equation*}
	\end{proof}
	\begin{proposition}[Poincaré inequality]\label{le:PoincaréEX}
		Let $\omega \in \Lambda^1(\mathbb{S}^n)$,  with $n\geq2$. Then
		\begin{equation}
			\int_{\mathbb{S}^n} |\omega|^2 \;dV \leq \int_{\mathbb{S}^n} |D \omega|^2\;dV.
		\end{equation}	
	\end{proposition}
	\begin{proof}
		When acting on a differential $k$-form, the spectrum of the Hodge Laplacian on the round sphere in dimension $n$ is bounded below by its smallest eigenvalue
		\begin{equation*}
			\lambda_0^k=\left\{ 
			\begin{array}{ll} 
				&\min \{k(n-k+1)\,,\,(n-k)(k+1)\}\quad\mathrm{for}\quad k\neq0,n\,,\\
				&n\quad\mathrm{for}\quad k=0,n.\end{array}\right.
		\end{equation*}
		To prove the estimate, it is then sufficient to apply \eqref{eq:Boch1}, contract the resulting equation with $\omega$, and integrate over the sphere. A simple integration by parts yields
		\begin{equation*}
			\int_{\mathbb{S}^n} (\Delta_R\omega,\omega)\;dV = -\int_{\mathbb{S}^n}|D\omega|^2\;dV = -\int_{\mathbb{S}^n} (\Delta_H\omega,\omega)\;dV + \int_{\mathbb{S}^n} Ric_{_{\mathbb{S}^n}}(\omega^{\sharp},\omega^{\sharp})\;dV ,
		\end{equation*}
		which implies
		\begin{equation*}
			\int_{\mathbb{S}^n}|D\omega|^2\;dV = \int_{\mathbb{S}^n} (\Delta_H\omega,\omega)\;dV - \int_{\mathbb{S}^n} |\omega|^2\;dV \geq \int_{\mathbb{S}^n} |\omega|^2\;dV,
		\end{equation*}
		where we used the fact that $\lambda_1^0 \geq 2$ for $n\geq2$.
	\end{proof}

	\begin{proposition}\label{Prop:elliptic}(Elliptic estimate)
		Let $\omega \in \Lambda^1(\mathbb{S}^3)$. Then
		\begin{equation}
			\int_{\mathbb{S}^3} |D\omega|^2\;dV \leq \int_{\mathbb{S}^3} |\textup{div}\omega|^2\;dV + \int_{\mathbb{S}^3} |\textup{curl}\omega|^2\;dV.
		\end{equation}
	\end{proposition}
	\begin{proof}
		We start by applying Hodge's decomposition formula to write
		\begin{equation*}
			\omega = d\mathfrak{o} + \mathcal{O} = D\mathfrak{o} + \mathcal{O},
		\end{equation*}
		where $\mathfrak{o}$ is a smooth function and $\mathcal{O}$ is a divergence-free $1$-form. We can then compute
		\begin{align*}
			\textup{div}\omega &= -\delta(d\mathfrak{o} + \mathcal{O}) = -\Delta_H\mathfrak{o} = \Delta_R\mathfrak{o},\\
			\textup{curl}\omega &= *d(d\mathfrak{o} + \mathcal{O}) = *d\mathcal{O} = \textup{curl}\mathcal{O}, \\
			\textup{curl}(\textup{curl}\omega) &= *d*d\mathcal{O} = \delta d\mathcal{O} + \underbrace{d\delta\mathcal{O}}_{=0} = \Delta_H\mathcal{O}.
		\end{align*}
		By the triangle inequality we have
		\begin{equation*}
			\int_{\mathbb{S}^3} |D\omega|^2\;dV \leq \int_{\mathbb{S}^3} |D(D\mathfrak{o})|^2\;dV + \int_{\mathbb{S}^3} |D\mathcal{O}|^2\;dV.
		\end{equation*}
		By using \eqref{eq:adjointD}, \eqref{eq:Boch0} and \eqref{eq:Boch1}, we obtain
		\begin{align*}
			\int_{\mathbb{S}^3} |D(D\mathfrak{o})|^2\;dV &= \int_{\mathbb{S}^3}  D(D\mathfrak{o}) \cdot D(D\mathfrak{o})\;dV = -\int_{\mathbb{S}^3}  D\mathfrak{o}\cdot\Delta_R(D\mathfrak{o})\;dV  \\
			&= \int_{\mathbb{S}^3}  D\mathfrak{o}\cdot\Delta_H(D\mathfrak{o})\;dV - \int_{\mathbb{S}^3} Ric((D\mathfrak{o})^{\sharp},(D\mathfrak{o})^{\sharp})\;dV \\
			&= \int_{\mathbb{S}^3}  D\mathfrak{o}\cdot D(\Delta_H\mathfrak{o})\;dV - \int_{\mathbb{S}^3} Ric((D\mathfrak{o})^{\sharp},(D\mathfrak{o})^{\sharp})\;dV \\
			&= -\int_{\mathbb{S}^3}  \Delta_R\mathfrak{o}\cdot\Delta_H\mathfrak{o}\;dV - \int_{\mathbb{S}^3} Ric((D\mathfrak{o})^{\sharp},(D\mathfrak{o})^{\sharp})\;dV \leq  \int_{\mathbb{S}^3} |\Delta_R\mathfrak{o}|^2\;dV = \int_{\mathbb{S}^3} |\textup{div}\omega|^2\;dV.
		\end{align*}
		Similarly,
		\begin{align*}
			\int_{\mathbb{S}^3} |D\mathcal{O}|^2\;dV &= \int_{\mathbb{S}^3}  D\mathcal{O} \cdot D\mathcal{O}\;dV = -\int_{\mathbb{S}^3}  \mathcal{O} \cdot \Delta_R\mathcal{O}\;dV  \\
			&= \int_{\mathbb{S}^3}  \mathcal{O}\cdot\Delta_H(\mathcal{O})\;dV - \int_{\mathbb{S}^3} Ric(\mathcal{O}^{\sharp},\mathcal{O}^{\sharp})\;dV  \\
			&\leq \int_{\mathbb{S}^3}  \mathcal{O}\cdot \textup{curl}(\textup{curl}\omega)\;dV = \int_{\mathbb{S}^3}  \textup{curl}\mathcal{O}\cdot \textup{curl}\omega\;dV  = \int_{\mathbb{S}^3} |\textup{curl}\omega|^2\;dV,
		\end{align*}
		where we computed\footnote{We recall that, since $D$ is metric compatible, the volume form $*1$ is parallel, i.e. $D(*1)=0$.}
		\begin{align*}
			\int_{\mathbb{S}^3} \tilde{\omega} \cdot \textup{curl}(\textup{curl}\omega)\;dV  &= 4\int_{\mathbb{S}^3}\varepsilon^{abc}\varepsilon_{cij} D_bD^i\omega^j\tilde{\omega}_a\;dV  \\
			&=-4\int_{\mathbb{S}^3}(-\varepsilon^{bac})\varepsilon_{cij} D^i\omega^jD_b\tilde{\omega}_a\;dV   \\
			&= \int_{\mathbb{S}^3}  \textup{curl}\tilde{\omega}\cdot \textup{curl}\omega\;dV.
		\end{align*}
	\end{proof}

	\section{Commutation identities}\label{Appendix B}
	
	Let $(\mathcal{M},g)$ be a $(4+1)$-dimensional, smooth, time-oriented  Lorentzian manifold. We denote by $\mathcal{N}$ a null frame of $T\mathcal{M}$ and by $\mathfrak{D}_{\mathcal{N}}$ its associated horizontal distribution.
	
	Let $f$ be a scalar function and $\vartheta$ be a differential $1$-form on the horizontal distribution $\mathfrak{D}_{\mathcal{N}}$. The commutation identities\footnote{These identities can be easily checked by the reader, for instance by following the proof of Proposition 4.55 in \cite{Benomio2025}.}
	\begin{align*}
		& [\slashed{\nabla}_3,\slashed{\nabla}]f = (\eta - \zeta)\slashed{\nabla}_3f + \underline{\xi}\slashed{\nabla}_4f - (\underline{\chi}^{\sharp_2}\cdot\slashed{\nabla}f),\\
		& [\slashed{\nabla}_4,\slashed{\nabla}]f = (\underline{\eta} + \zeta)\slashed{\nabla}_3f + \xi\slashed{\nabla}_3f - (\chi^{\sharp_2}\cdot\slashed{\nabla}f),\\
		&[\slashed{\nabla}_3,\slashed{\nabla}_4]f = \hat{\omega}\slashed{\nabla}_3f - \hat{\underline{\omega}}\slashed{\nabla}_4f + 2((\eta - \underline{\eta})\cdot \slashed{\nabla}f),
	\end{align*}
	\begin{align}
		\label{eq:swap3grad}[\slashed{\nabla}_3,\slashed{\nabla}]\vartheta = -\; & (\underline{\chi} \times (\slashed{\nabla}\vartheta)) + (\eta - \zeta)\otimes(\slashed{\nabla}_3\vartheta) + \underline{\xi}\otimes(\slashed{\nabla}_4\vartheta)  \\ \nonumber
		+\; & (\eta,\vartheta)\underline{\chi} - (\underline{\chi}\times(\vartheta\otimes\eta)) + (\underline{\xi},\vartheta)\chi - (\chi\times(\vartheta\otimes\underline{\xi}))  \\ \nonumber
		+\; & \mathcal{R}(e_3,-,-,\vartheta^{\sharp}), \\
		\label{eq:swap4grad}[\slashed{\nabla}_4,\slashed{\nabla}]\vartheta = -\; & (\chi \times (\slashed{\nabla}\vartheta)) + (\underline{\eta} + \zeta)\otimes(\slashed{\nabla}_4\vartheta) + \xi\otimes(\slashed{\nabla}_3\vartheta)  \\ \nonumber
		+\; & (\underline{\eta},\vartheta)\chi - (\chi\times(\vartheta\otimes\underline{\eta})) + (\xi,\vartheta)\underline{\chi} - (\underline{\chi}\times(\vartheta\otimes\xi))  \\ \nonumber
		+\; & \mathcal{R}(e_4,-,-,\vartheta^{\sharp}), \\ \label{eq:swap34}[\slashed{\nabla}_3,\slashed{\nabla}_4]\vartheta = \quad &\hat{\omega}(\slashed{\nabla}_3\vartheta) - \hat{\underline{\omega}}(\slashed{\nabla}_4\vartheta) + 2 ((\eta - \underline{\eta})\cdot(\slashed{\nabla}\vartheta)^{\sharp_1})  \\ \nonumber
		+\; &2(\eta,\vartheta)\underline{\eta} - 2(\underline{\eta},\vartheta)\eta + 2(\underline{\xi},\vartheta)\xi - 2(\xi,\vartheta)\underline{\xi}  \\ \nonumber
		+\; &\mathcal{R}(e_3,e_4,-,\vartheta^{\sharp})
	\end{align}
	hold. We remark that
	\begin{align*}
		\slashed{\text{tr}}([\slashed{\nabla}_X,\slashed{\nabla}]\vartheta)&=[\slashed{\nabla}_X,\slashed{\text{div}}]\vartheta, & \slashed{\varepsilon}^{\sharp_3}\cdot([\slashed{\nabla}_X,\slashed{\nabla}]\vartheta)&=[\slashed{\nabla}_X,\slashed{\text{curl}}]\vartheta
	\end{align*}
	for $X=\mathbf{e}_3,\mathbf{e}_4$.

	In particular, by identifying $(\mathcal{M},g)$ with a Myers--Perry  exterior spacetime and $\mathcal{N}$ with its algebraically special frame, we have
	\begin{align}\label{eq:commdiv}
		[\slashed{\nabla}_3,\slashed{\textup{div}}]\vartheta = &-(\underline{\chi}_{\square},\slashed{\nabla}\vartheta) - (\hat{\underline{\chi}},\slashed{\nabla}\vartheta) - \frac{1}{3}\textup{tr}\underline{\chi}\slashed{\textup{div}}\vartheta  \\ \nonumber
		&+ (\eta - \zeta,\slashed{\nabla}_3\vartheta) - (\underline{\chi}_{\square},\vartheta \otimes \eta) - (\hat{\underline{\chi}},\vartheta \otimes \eta) + \frac{2}{3}\textup{tr}\underline{\chi}(\eta,\vartheta)  \\ \nonumber
		&-\mathcal{R}^{\sharp_1}(\widetilde{e}_C,e_3,e_C,\vartheta^{\sharp}),
	\end{align}
	\begin{align*}
		[\slashed{\nabla}_4,\slashed{\textup{div}}]\vartheta = &- (\chi_{\square},\slashed{\nabla}\vartheta) - (\hat{\chi},\slashed{\nabla}\vartheta) - \frac{1}{3}\textup{tr}\chi\slashed{\textup{div}}\vartheta \\ \nonumber
		&+ (\underline{\eta} + \zeta,\slashed{\nabla}_4\vartheta) - (\chi_{\square},\vartheta \otimes \underline{\eta}) - (\hat{\chi},\vartheta \otimes \underline{\eta}) + \frac{2}{3}\textup{tr}\chi(\underline{\eta},\vartheta)  \\ \nonumber
		&- \mathcal{R}^{\sharp_1}(\widetilde{e}_C,e_4,e_C,\vartheta^{\sharp}),
	\end{align*}
	\begin{align}\label{eq:commrot}
		[\slashed{\nabla}_3,\slashed{\textup{curl}}]\vartheta = & -(^*\underline{\chi}_{\square})\slashed{\textup{div}}\vartheta+ (\slashed{\nabla}\vartheta)^{\sharp_2}\cdot(^*\underline{\chi}_{\square}) - (\hat{\underline{\chi}}\wedge_{\sg}\slashed{\nabla}\vartheta)  \\ \nonumber
		& - \frac{1}{3}\textup{tr}\underline{\chi}\slashed{\textup{curl}}\vartheta + \left(^*\left(\eta-\zeta\right)\right)^{\sharp_1}\cdot\slashed{\nabla}_3\vartheta + (\eta,\vartheta)(^*\underline{\chi}_{\square})  \\ \nonumber
		& + (^*\underline{\chi}_{\square},\eta)\vartheta -(\hat{\underline{\chi}}\wedge_{\slashed{g}} (\vartheta \otimes \eta)) - \frac{1}{3}\textup{tr}\underline{\chi}(\vartheta\wedge_{\slashed{g}}\eta)  \\ \nonumber
		& + (\vol^{\sharp_{1,2}}\cdot\mathcal{R}(e_3,-,-,\vartheta^\sharp)),
	\end{align}
	\begin{align*}
		[\slashed{\nabla}_4,\slashed{\textup{curl}}]\vartheta = & -(^*\chi_{\square})\slashed{\textup{div}}\vartheta+ (\slashed{\nabla}\vartheta)^{\sharp_2}\cdot(^*\chi_{\square}) - (\hat{\chi}\wedge_{\sg}\slashed{\nabla}\vartheta)  \\ \nonumber
		& - \frac{1}{3}\textup{tr}\chi\slashed{\textup{curl}}\vartheta + (^*(\underline{\eta}+\zeta))^{\sharp_1}\cdot\slashed{\nabla}_4\vartheta + (\underline{\eta},\vartheta)(^*\chi_{\square})  \\ \nonumber
		& + (^*\chi_{\square},\underline{\eta})\vartheta -(\hat{\underline{\chi}}\wedge_{\slashed{g}} (\vartheta \otimes \underline{\eta})) - \frac{1}{3}\textup{tr}\chi(\vartheta\wedge_{\slashed{g}}\underline{\eta})  \\ \nonumber
		& + (\vol^{\sharp_{1,2}}\cdot\mathcal{R}(e_4,-,-,\vartheta^\sharp)).
	\end{align*}
	We observe that, in the Schwarzschild--Tangherlini $a=b=0$ case, the commutation identities become
	\begin{align}			
		\left[\grad_L , \grad_{\UL}\right] & = 0, &
		\left[r\grad , \grad_{L}\right] & = 0, &
		\left[r\grad, \grad_{\UL}\right] & = 0, \label{cor:commST}
	\end{align}
	where $L,\,\UL$ are defined in Section \ref{subsec.Myers--Perry spacetimes}.

	\section{Derivation of wave equations for the Maxwell components}\label{Appendix D}
	
	In this appendix, we consider the system of Maxwell equations \eqref{eq:RMPT3A}--\eqref{eq:RMPdivS} on Myers--Perry spacetimes and derive wave-like equations for the Maxwell components.
	
	\subsection{The Schwarzschild--Tangherlini case}

	We start by defining 
	\begin{equation*}
		\tilde{\ab} \coloneqq (1-\hirami)\ab 
	\end{equation*}
	and re-writing the equations \eqref{eq:PasqAlpha}--\eqref{eq:newMaxwell} as
	\begin{align}
		\label{eq:quad.Lbar} \slashed{\nabla}_{\underline{L}}(r\alpha) + \frac{(1-\hirami)}{2}(\tilde{\ab}-\alpha) - (1-\hirami)r\left(\slashed{\textup{curl}}\Sigma + \grad\rho\right) = 0&, \\ \label{eq:quad.curl}
		\slashed{\textup{curl}}(r^2\alpha) = -\slashed{\nabla}_L(r^2\Sigma)&, \\ \label{eq:quad.div}
		\slashed{\textup{div}}(r^2\alpha) = \frac{1}{r}\slashed{\nabla}_L(r^3\rho)&,\\
		\label{eq:quadbar.L} \slashed{\nabla}_{L}(r\tilde{\ab}) + \frac{(1-\hirami)}{2}(\tilde{\ab}-\alpha) - (1-\hirami)r\left(\slashed{\textup{curl}}\Sigma - \grad\rho\right) = 0& ,\\ \label{eq:quadbar.curl}
		\slashed{\textup{curl}}(r^2\tilde{\ab}) = - \slashed{\nabla}_{\underline{L}}(r^2\Sigma)&, \\
		\slashed{\textup{div}}(r^2\tilde{\ab}) = -\frac{1}{r}\slashed{\nabla}_{\underline{L}}(r^3\rho) &,\\ \label{eq:quadbar.div}
		\slashed{\Delta}_H\Sigma =  \slashed{\textup{curl}}(\slashed{\textup{curl}}\Sigma) &.
	\end{align}
	We then compute
	\begin{align*}
		\slashed{\textup{curl}}(r^2\tilde{\ab}) - \slashed{\textup{curl}}(r^2\alpha) = -\left( \slashed{\nabla}_{\underline{L}}(r^2\Sigma) - \slashed{\nabla}_L(r^2\Sigma)\right)&,\\
		\slashed{\textup{div}}(r^2\tilde{\ab}) - \slashed{\textup{div}}(r^2\alpha) = - \frac{1}{r}\left(\slashed{\nabla}_{\underline{L}}(r^3\rho) + \slashed{\nabla}_L(r^3\rho)\right)&.
	\end{align*}
	For later convenience, we define the \emph{horizontal pseudo-wave operator}
	\begin{align*}
		&\widetilde{\slashed{\square}} \coloneq -\frac{1}{1-\hirami}\slashed{\nabla}_{\UL}\slashed{\nabla}_L - \slashed{\Delta} _H.
	\end{align*}
	By applying the commutation identities \eqref{cor:commST}, we commute equation \eqref{eq:quad.Lbar} with $r\slashed{\textup{curl}}$ and get
	\begin{align*}
		\slashed{\nabla}_{\underline{L}}(\slashed{\textup{curl}}(r^2\alpha)) + \frac{(1-\hirami)}{2r}\left(\slashed{\textup{curl}}(r^2\tilde{\ab}) - \slashed{\textup{curl}}(r^2\alpha)\right) - (1-\hirami)\slashed{\textup{curl}}(\slashed{\textup{curl}}(r^2\Sigma))&  \\ \nonumber
		=-\slashed{\nabla}_{\underline{L}}\slashed{\nabla}_L(r^2\Sigma) - \frac{(1-\hirami)}{2r}\left(\slashed{\nabla}_{\underline{L}}(r^2\Sigma) - \slashed{\nabla}_L(r^2\Sigma)\right) - (1-\hirami)\slashed{\Delta}_H(r^2\Sigma) = 0&.
	\end{align*}
	By defining
	\begin{equation*}
		\Psi \coloneq r^2\Sigma,
	\end{equation*}
	the equation above can be written as
	\begin{align}\label{eq:Psi}
		( \widetilde{\slashed{\square}} - \frac{1}{2r}(\slashed{\nabla}_{\underline{L}}-\slashed{\nabla}_L) )\Psi = ( \widetilde{\slashed{\square}} + \frac{(1-\hirami)}{r}\slashed{\nabla}_R )\Psi = 0.
	\end{align}
	Similarly, by commuting equation \eqref{eq:quad.Lbar} with $r^2\slashed{\textup{div}}$, we obtain
	\begin{align*}
		r\slashed{\nabla}_{\underline{L}}(\slashed{\textup{div}}(r^2\alpha)) + \frac{(1-\hirami)}{2}\left(\slashed{\textup{div}}(r^2\tilde{\ab}) - \slashed{\textup{div}}(r^2\alpha)\right) - (1-\hirami)\slashed{\Delta}(r^3\rho) & \\ \nonumber
		=\,r\slashed{\nabla}_{\underline{L}}(\frac{1}{r}\slashed{\nabla}_L(r^3\rho)) - \frac{(1-\hirami)}{2r}\left(\slashed{\nabla}_{\underline{L}}(r^3\rho) + \slashed{\nabla}_L(r^3\rho)\right) - (1-\hirami)\slashed{\Delta}(r^3\rho)  &\\ \nonumber
		=\,\slashed{\nabla}_{\underline{L}}\slashed{\nabla}_L(r^3\rho) + \frac{(1-\hirami)}{r}\slashed{\nabla}_L(r^3\rho) - \frac{(1-\hirami)}{2r}\left(\slashed{\nabla}_{\underline{L}}(r^3\rho) + \slashed{\nabla}_L(r^3\rho)\right) - (1-\hirami)\slashed{\Delta}(r^3\rho) &\\ =\nonumber\,\slashed{\nabla}_{\underline{L}}\slashed{\nabla}_L(r^3\rho) - \frac{(1-\hirami)}{2r}\left(\slashed{\nabla}_{\underline{L}}(r^3\rho) - \slashed{\nabla}_L(r^3\rho)\right) - (1-\hirami)\slashed{\Delta}(r^3\rho) = 0. &
	\end{align*}
	By defining
	\begin{equation*}
		\psi \coloneq r^3\rho,
	\end{equation*}
	the equation above can be written as
	\begin{align}\label{eq:psi}
		\big{\{} \widetilde{\slashed{\square}} + \frac{1}{2r}[\slashed{\nabla}_{\underline{L}}-\slashed{\nabla}_L] \big{\}}\psi = \big{\{} \widetilde{\slashed{\square}} - \frac{(1-\hirami)}{r}\slashed{\nabla}_R \big{\}}\psi = 0.
	\end{align}

	By noting that
	\begin{align*}
		\widetilde{\slashed{\square}}(f\phi) &= -\slashed{\nabla}_{3}\slashed{\nabla}_4(f\phi) - \slashed{\Delta}_H(f\phi)  \\ \nonumber
		&= -(1-\hirami)^{-1}\slashed{\nabla}_{\underline{L}}\bigg{(}(1-\hirami)f'\phi + f\slashed{\nabla}_L\phi\bigg{)} - f\slashed{\Delta}_H\phi  \\ \nonumber
		&= (1-\hirami)^{-1}\bigg{\{}\left[(1-\hirami)(1-\hirami)'f'+(1-\hirami)^2f''\right] -(1-\hirami)f'\left(\slashed{\nabla}_{\underline{L}}\phi - \slashed{\nabla}_L\phi\right) - f\slashed{\nabla}_{\underline{L}}\slashed{\nabla}_L\bigg{\}}\phi - f\slashed{\Delta}_H\phi  \\ \nonumber
		&= \bigg{[}2\frac{\hirami}{r}f' + (1-\hirami)f''\bigg{]}\phi\frac{f}{f} - f'\{\slashed{\nabla}_{\underline{L}} - \slashed{\nabla}_L\}\phi - (1-\hirami)^{-1}f\slashed{\nabla}_{\UL}\slashed{\nabla}_L\phi - f\slashed{\Delta}_H\phi  \\ \nonumber
		&= \frac{1}{f}\bigg{[}2\frac{\hirami}{r}f' + (1-\hirami)f''\bigg{]}(f\phi)+ f\widetilde{\slashed{\square}}\phi - f'\{\slashed{\nabla}_{\underline{L}} - \slashed{\nabla}_L\}\phi \quad,
	\end{align*}
	for any radial function $f(r)$ and horizontal $1$-form $\phi$ (with $f^{\prime}=\partial_r f$), and hence
	\begin{equation*}
		\frac{1}{f}\bigg{\{}\widetilde{\slashed{\square}} - \frac{1}{f}\bigg{[}2\frac{\hirami}{r}f' + (1-\hirami)f''\bigg{]}\bigg{\}}(f\phi) = \bigg{\{}\widetilde{\slashed{\square}} + 2\frac{f'}{f}(1-\hirami)\slashed{\nabla}_R\bigg{\}}\phi,
	\end{equation*}
	we apply the Weitzenb{\"o}ck-Lichnerowicz-Bochner identities \eqref{eq:Boch0}--\eqref{eq:Boch1} to rescale the equations \eqref{eq:Psi}--\eqref{eq:psi} to obtain\footnote{The curvature term in the identity \eqref{eq:Boch1} yields $\slashed{Ric}_A(\omega^{\sharp},\cdot) = \frac{2}{r^2}\omega_A.$.}
	\begin{align}
		\label{eq:FISigmaD} ( -\grad_3\grad_4 + \slashed{\Delta}_R - V_{\Sigma} )\Phi_{\Sigma} &= 0, & \Phi_{\Sigma} &\coloneqq r^{\frac{5}{2}}\Sigma,\\
		\label{eq:firhoD} ( -\grad_3\grad_4 + \slashed{\Delta}_R - \widetilde{V_{\rho}} )\phi_{\rho} &= 0, & \phi_{\rho} &\coloneqq r^{\frac{5}{2}}\rho,
	\end{align}
	where we defined
	\begin{align*}
		V_{\Sigma} &\coloneqq \frac{7+5\hirami}{4r^2}, & \widetilde{V_{\rho}} &\coloneqq \frac{3+\hirami}{4r^2}.
	\end{align*}
	Finally, by commuting equation \eqref{eq:firhoD} with $r\grad$, we obtain
	\begin{align}
		\label{eq:FIrhoD} ( -\grad_3\grad_4 + \slashed{\Delta}_R - V_{\rho}  ) \Phi_{\rho} &= 0, & \Phi_{\rho} &\coloneqq \grad\left(r^{\frac{7}{2}}\rho\right),
	\end{align} 
	where
	\begin{equation*}
		V_{\rho} \coloneqq \frac{11+\hirami}{4r^2}.
	\end{equation*}

	\subsection{The Myers--Perry case}\label{Subsec.The Myers--Perry case}

	By applying the commutation identity \eqref{eq:commdiv}, we commute equation \eqref{eq:RMPT3A} with $\di$ and get	
	\begin{align}
		\mathbb{M}^{-\frac{1}{3}}\left\{\wo + \left[\frac{2}{3}\left(\tcb\grad_4 + \tc\grad_3 \right) - \left(\eta + \eb\right)\cdot\grad\right]\right\}\mathfrak{r}&   \\ \nonumber
		=\left(^*\cs,\grad_3\mathfrak{s}\right) + \frac{1}{3}\left(7\eta - 3\eb , \rot\mathfrak{s}\right) + (\cbh,\grad\mathfrak{a}) - (\ch,\grad\underline{\mathfrak{a}})&  \\ \nonumber
		+ \left(\Lambda_{\mathfrak{r}},\mathfrak{s}\right) + \left(\Gamma_{\mathfrak{r}},\mathfrak{a}\right) + \left(H_{\mathfrak{r}},\underline{\mathfrak{a}}\right)&,
	\end{align}
	where $\wo$ is the horizontal wave operator defined in \eqref{eq:mixedwaveoperatorFRAME} and $\Lambda_{\mathfrak{r}},\,	\Gamma_{\mathfrak{r}}$ and $H_{\mathfrak{r}}$ are horizontal $1$-forms defined as
	\begin{align*}
		\Lambda_{\mathfrak{r}} \coloneqq &\grad_3\prescript{*}{}{}{\cs} - \frac{2}{3} \rot(4\eta - \eb) - \frac{2}{9} \prescript{*}{}{}{ (4\eta-\eb)}^{\sharp_2}\cdot(\eta+\eb) +\frac{1}{6}\tcb ^*\cs - \frac{1}{6}\tc^*\cbs, \\
		\Gamma_{\mathfrak{r}} \coloneqq & \di\cbs  - \frac{1}{6}\grad\tcb- \frac{1}{3}\grad_3(\eta + \eb) - \frac{1}{3}\cbs^{\sharp_2}\cdot\left(4\eta+\eb\right) + \cbh^{\sharp}\cdot\eta - \frac{1}{9}\tcb\left(7\eta+\eb\right) + \mathcal{R}^{\sharp_1}(\Tilde{e}^C,e_3.e_C,\cdot), \\
		H_{\mathfrak{r}} \coloneqq & -\di\ch +\frac{1}{6}\grad\tc - \frac{1}{3} \ch^{\sharp}\cdot(\eta+\eb) +\frac{1}{6}\tc(\eta+\eb)
	\end{align*}
	and depending only on the background connection coefficients (and their derivatives). We note that, to derive the equation above, we repeatedly used the Maxwell equations to exchange first-order terms in $\mathfrak{a},\,\mathfrak{\ab}$ with zeroth-order terms. Similarly, by applying the commutation identity \eqref{eq:commrot}, we commute equation \eqref{eq:RMPT3A} with $\rot$ and get
	\begin{align}
		\wo \mathfrak{s}+ \frac{1}{3}\left(\tcb\grad_4 + \tc\grad_3 \right)\mathfrak{s} + \frac{2}{3}\left[\left(\eta - \eb\right)\cdot\grad\right]\mathfrak{s} - \frac{1}{3}(\eta+\underline{\eta})\wedge_{\slashed{g}}\rot\mathfrak{s} - (\cs-\ch)\grad_3\mathfrak{s} &   \\ \nonumber
		- \frac{2}{3}(\grad\mathfrak{s})^{\sharp_2}\cdot(\eta+\underline{\eta}) + P_1^{\sharp_2}\cdot\mathfrak{s} - \frac{2}{3}(\grad(4\eta-\eb))^{\sharp_1}\mathfrak{s} + P_2\mathfrak{s} - \frac{1}{2}\mathcal{R}(e_3,e_4,-,\mathfrak{s}^{\sharp}) - \mathcal{W}(\mathfrak{s})&\\ \nonumber
		=	-\mathbb{M}^{-\frac{1}{3}}\left[2(^*\cs)\grad_3\mathfrak{r} + (\eta - \eb)\wedge_{\slashed{g}}(\grad r)\right] & \\ \nonumber
		- 5(\grad
		\mathfrak{a})^{\sharp_2}(\prescript{*}{}{}{\cbs}) - \left[(\prescript{*}{}{}{\cbs})\cdot\grad\right]\mathfrak{a} - \cbh \wedge_{\slashed{g}}(\grad\mathfrak{a})&  \\ \nonumber
		+ 6(\grad
		\underline{\mathfrak{a}})^{\sharp_2}(\prescript{*}{}{}{\cs}) + (\grad\underline{\mathfrak{a}}) \wedge_{\slashed{g}} \ch \\ \nonumber
		+ \mathbb{M}^{-\frac{1}{3}}\mathfrak{r}\Lambda_{\mathfrak{s}} + \Gamma_{\mathfrak{s}1}^{\sharp_2}\cdot\mathfrak{a} + \Gamma_{\mathfrak{s}2}\wedge_{\slashed{g}}\mathfrak{a} + (^*\cbs,\eta)\mathfrak{a} + \vol^{\sharp_{1,2}}\cdot\mathcal{R}(e_3,-,-,\mathfrak{a}^\sharp) +H_{\mathfrak{s}1}^{\sharp_2}\cdot\mathfrak{\ab} + H_{\mathfrak{s}2}\wedge_{\slashed{g}}\mathfrak{\ab}, &
	\end{align}
	where we defined
	\begin{align*}
		P_1 \coloneqq &-\grad_3(\cs-\ch) - \frac{2}{3}\grad(\eta + \eb) - \frac{1}{6}\tcb(\cs-\ch) - \frac{1}{3}\left[(8\eta+\eb)\otimes\eta + (5\eta - 2\eb)\otimes\eb\right]  - \frac{1}{6}\tc(\cbs-\cbh),\\
		P_2 \coloneqq & \frac{2}{3}\left[\di(4\eta-\eb) + (\eta + \eb, \eta)\right], \\
		\Lambda_{\mathfrak{s}} \coloneqq &-2\grad_3(\prescript{*}{}{}{\cs}) +\frac{1}{3}\tcb\prescript{*}{}{}{\cs} + \rot(\eta-\eb) - \frac{1}{3}\tc \prescript{*}{}{}{\cbs}, \\
		\Gamma_{\mathfrak{s}1} \coloneqq & -\frac{1}{3}\grad_3(^*(\eta + \eb)) - \rot\cbs - 6\grad(^*\cbs) + \frac{1}{3}(^*(\eta+\eb)\times \cbs) - ((^*\eta)\times\cbh) + (^*\cbs)\otimes \eta - 4(4\eta - \eb )\otimes (^*\cbs),\\
		\Gamma_{\mathfrak{s}2} \coloneqq & \frac{1}{6}\grad(\tcb) + \frac{1}{3}\tcb\left(\frac{4}{3}\eta+\eb\right),\\
		H_{\mathfrak{s}1} \coloneqq &  6\grad(^*\cs) + \rot\cs - \frac{1}{3}(^*(\eta+\eb)\times \cs) + 4(4\eta - \eb )\otimes (^*\cs),\\
		H_{\mathfrak{s}2} \coloneqq &-\frac{1}{6}\left[\grad\tc + (\eta + \eb)\right],& \\
		\mathcal{W} \coloneqq &\slashed{\Delta} - (-\slashed{\Delta}_{H}).
	\end{align*}

	\section{Proofs of energy identities from Section \ref{Sec.Energy Boundedness and Decay for middle components of $F$}}\label{Appendix E}

	In this appendix, we prove the energy identities \eqref{id:energycons}--\eqref{id:redshift} and Lemma \ref{le:trapping} appearing in Section \ref{Sec.Energy Boundedness and Decay for middle components of $F$}.
	
	\subsection{Proof of identity \eqref{id:energycons}}

	Let
	\begin{align*}
		A:=\quad \grad_{\UL}(|\grad_L\Phi|^2 +|\grad_{\UL}\Phi|^2+ 2\frac{1-\hirami}{r^2}|r\grad\Phi|^2 + 2V|\Phi|^2)&  \\
		=2(\grad_L\Phi\, , \, \grad_{\UL}\grad_L\Phi) + 2(\grad_{\UL}\Phi \, , \, \grad_{\UL}\grad_{\UL}\Phi) + \UL(2\frac{1-\hirami}{r^2})|r\grad\Phi|&^2 \\
		+ 4\frac{1-\hirami}{r^2}\,(r\grad\Phi)\cdot(\grad_{\UL}(r\grad\Phi) )+ 2\UL(V)|\Phi|^2 + 4V(\Phi\,,\,\grad_{\UL}\Phi)&,
	\end{align*}
	\begin{align*}
		B:= \quad \grad_{L}(|\grad_L\Phi|^2 +|\grad_{\UL}\Phi|^2+ 2\frac{1-\hirami}{r^2}|r\grad\Phi|^2 + 2V|\Phi|^2) & \\
		=2(\grad_L\Phi \, ,\, \grad_{L}\grad_L\Phi) + 2(\grad_{\UL}\Phi \, , \, \grad_{L}\grad_{\UL}\Phi) + L(2\frac{1-\hirami}{r^2})|r\grad\Phi| & ^2\\
		+ 4\frac{1-\hirami}{r^2}\,(r\grad\Phi)\cdot(\grad_{L}(r\grad\Phi) )+ 2L(V)|\Phi|^2 + 4V(\Phi\,,\,\grad_{L}\Phi) &,
	\end{align*}
	\begin{align*}
		C:= \quad (\grad_{\UL}-\grad_L)(|\grad_L\Phi|^2 -|\grad_{\UL}\Phi|^2)= 2(\grad_{L}\Phi \, , \, \grad_{\UL}\grad_{L}\Phi) - 2(\grad_{L}\Phi \, , \, \grad_{L}\grad_{L}\Phi)   & \\
		- 2(\grad_{\UL}\Phi \, , \, \grad_{\UL}\grad_{\UL}\Phi)  + 2(\grad_{\UL}\Phi \, , \, \grad_{L}\grad_{\UL}\Phi) &.
	\end{align*}
	The left-hand side of equation \eqref{id:energycons} can be written as
	\begin{align*}
		A + B + C = 4(\grad_L\Phi \, , \, \{\grad_{\UL}\grad_L + V\}\Phi)  + 4\frac{1-\hirami}{r^2}(r\grad\Phi)\cdot( \grad_L(r\grad\Phi)) & \\
		+ 4(\grad_{\UL}\Phi \, , \, \{\grad_{L}\grad_{\UL} + V\}\Phi)  + 4\frac{1-\hirami}{r^2}(r\grad\Phi)\cdot( \grad_{\UL}(r\grad\Phi))& .
	\end{align*}
	We integrate by parts the angular terms to obtain
	\begin{align*}
		\int_{\mathbb{S}^3}(r\grad\Phi)\cdot( \grad_{L}(r\grad\Phi)) &= \int_{\mathbb{S}^3}r^2(\grad\Phi )\cdot(  \grad(\grad_L\Phi)) = \int_{\mathbb{S}^3} -r^2 (\grad_L\Phi \, , \, \slashed{\Delta}\Phi) ,\\
		\int_{\mathbb{S}^3}(r\grad\Phi)\cdot( \grad_{\UL}(r\grad\Phi)) &= \int_{\mathbb{S}^3}r^2(\grad\Phi)\cdot(  \grad(\grad_{\UL}\Phi)) = \int_{\mathbb{S}^3} -r^2 (\grad_{\UL}\Phi \, , \, \slashed{\Delta}\Phi)
	\end{align*}
	and write the left-hand side of equation \eqref{id:energycons} as
	\begin{align*}
		\int_{\mathbb{S}^3}A + B + C = \int_{\mathbb{S}^3}4(\grad_L\Phi \, , \, \{\grad_{\UL}\grad_L  -  (1-\hirami) \slashed{\Delta} + V\}\Phi) & \\
		+ \int_{\mathbb{S}^3}4(\grad_{\UL}\Phi \, , \, \{\grad_{L}\grad_{\UL} -   (1-\hirami) \slashed{\Delta} + V\}\Phi) &,
	\end{align*}
	which vanishes whenever $\Phi$ is a solution of the Fackerell--Ipser-type equation \eqref{eq:FI}.

	\subsection{Proof of identity \eqref{id:degILED1}}

	Let
	\begin{align*}
		A:= & \quad 	(\grad_{\UL}+\grad_L) \bigg{(}f(|\grad_L\Phi|^2 -|\grad_{\UL}\Phi|^2)\bigg{)},\\ \nonumber
		B:= & \quad 	(\grad_{\UL}-\grad_L)\bigg{(}f(|\grad_L\Phi|^2 +|\grad_{\UL}\Phi|^2)\bigg{)},\\ \nonumber
		C:= & \quad (\grad_{\UL}-\grad_L)\bigg{(}f(2\frac{1-\hirami}{r^2}|r\grad\Phi|^2 + 2V|\Phi|^2)\bigg{)},
	\end{align*}
	whose sum equals the right-hand side of equation \eqref{id:degILED1}. The terms
	\begin{align*}
		a :=& \quad 	f(\grad_{\UL}+\grad_L) (|\grad_L\Phi|^2 -|\grad_{\UL}\Phi|^2),\\ \nonumber
		b :=& \quad 	f(\grad_{\UL}-\grad_L)(|\grad_L\Phi|^2 +|\grad_{\UL}\Phi|^2),\\ \nonumber
		c :=& \quad 2f\frac{1-\hirami}{r^2}(\grad_{\UL}-\grad_L)|r\grad\Phi|^2 + 2fV(\grad_{\UL}-\grad_L)|\Phi|^2\\ \nonumber
	\end{align*}
	are such that
	\begin{align*}
		a + b& =  2f(\grad_{L}\Phi \, , \, \grad_{\UL}\grad_{L}\Phi) -  2f(\grad_{\UL}\Phi \, , \, \grad_{L}\grad_{\UL}\Phi)
	\end{align*}
	and
	\begin{align*}
		\int_{\mathbb{S}^3}c = \int_{\mathbb{S}^3}4f\frac{1-\hirami}{r^2}\,(r\grad\Phi)\cdot(\grad_{\UL}(r\grad\Phi) ) + 4fV(\Phi\,,\,\grad_{\UL}\Phi) & \\ \nonumber  -\int_{\mathbb{S}^3}4f\frac{1-\hirami}{r^2}\,(r\grad\Phi)\cdot(\grad_{L}(r\grad\Phi) ) - 4fV(\Phi\,,\,\grad_{L}\Phi) & \\ \nonumber
		= -\int_{\mathbb{S}^3}4f\frac{1-\hirami}{r^2}\,(\grad_{\UL}\Phi\,,\,r^2\slashed{\Delta}\Phi)  - 4fV(\Phi\,,\,\grad_{\UL}\Phi) & \\ \nonumber  + \int_{\mathbb{S}^3}4f\frac{1-\hirami}{r^2}\,(\grad_{L}\Phi\,,\,r^2\slashed{\Delta}\Phi)  + 4fV(\Phi\,,\,\grad_{L}\Phi)&.
	\end{align*}
	It follows that, for solutions to a Fackerell--Ipser-type equation \eqref{eq:FI}, we have 
	\begin{align*}
		\int_{\mathbb{S}^3}A + B + C = -\int_{\mathbb{S}^3}4f(\grad_L\Phi \, , \, \{\grad_{\UL}\grad_L  -  (1-\hirami) \slashed{\Delta} + V\}\Phi)  &\\
		+\int_{\mathbb{S}^3} 4f(\grad_{\UL}\Phi \, , \, \{\grad_{L}\grad_{\UL} -   (1-\hirami) \slashed{\Delta} + V\}\Phi) & = 0.
	\end{align*}

	\subsection{Proof of identity \eqref{id:degILED2}}

	By computing the integrand of the first term on the left-hand side of \eqref{id:degILED2}, we obtain
	\begin{align*}
		\{\grad_{\UL}+\grad_{L}\}(f'\Phi\,,\,\{\grad_{\UL}+\grad_{L}\}\Phi) = \nonumber
		f'|\grad_{\UL}\Phi+\grad_{L}\Phi|&^2 \\ +(f'\Phi\,,\,\{\grad_{\UL}\grad_{\UL} + \grad_{L}\grad_{\UL} + \grad_{\UL}\grad_{L} + \grad_{L}\grad_{L}\}\Phi)& .
	\end{align*}
	The integrand of the second term on the left-hand side of \eqref{id:degILED2} gives
	\begin{align*}
		-\{\grad_{\UL}-\grad_{L}\}\bigg{(}(f'\Phi\,,\,\{\grad_{\UL}-\grad_{L}\}\Phi) + f''|\Phi|^2\bigg{)} = -f'|\grad_{\UL}\Phi-\grad_{L}\Phi|&^2  \\ \nonumber
		- (f'\Phi\,,\,\{\grad_{\UL}\grad_{\UL} - \grad_{L}\grad_{\UL} - \grad_{\UL}\grad_{L} + \grad_{L}\grad_{L}\}\Phi)+2f''(\Phi,\{\grad_{\UL}-\grad_{L}\}\Phi) &\\ \nonumber
		+2f'''|\Phi|^2-f''(2\Phi,\{\grad_{\UL}-\grad_{L}\}\Phi) &.
	\end{align*}
	Their sum then yields
	\begin{align*}
		\mathrm{L.H.S.} = 4f'(\grad_{\UL}\Phi\,,\,\grad_{L}\Phi) + (f'\Phi\,,\,2\grad_{\UL}\grad_{L}\Phi + 2\grad_{L}\grad_{\UL}\Phi) + 2f'''|\Phi|^2.
	\end{align*}
	We conclude the proof by observing that, since $\Phi$ solves a  Fackerell--Ipser-type equation \eqref{eq:FI}, then
	\begin{align*}
		\int_{\mathbb{S}^3}(f'\Phi\,,\,2\grad_{\UL}\grad_{L}\Phi + 2\grad_{L}\grad_{\UL}\Phi) &=\int_{\mathbb{S}^3}4(f'\Phi\,,\,(1-\hirami)\slashed{\Delta}\Phi - V\Phi) \\
		&= \nonumber -\int_{\mathbb{S}^3}4f'\bigg{(}\frac{1-\hirami}{r^2}|r^2\grad\Phi|^2+V|\Phi|^2\bigg{)}.
	\end{align*}

	\subsection{Proof of identity \eqref{id:redshift}}
	
	To prove the equation \eqref{id:redshift}, it suffices to show that
	\begin{equation*}
		\int_{\mathbb{S}^3}f(r)\grad_L\{|\grad_{\UL}\Phi|^2\} + \frac{1-\hirami}{r^2}f(r)\grad_{\UL}\bigg{\{}|r\grad\Phi|^2\bigg{\}} +  V(r)f(r)\grad_{\UL}\{|\Phi|^2\} = 0,
	\end{equation*}
	which follows by integrating by parts
	\begin{align*}
		\int_{\mathbb{S}^3}f(r)\grad_L\{|\grad_{\UL}\Phi|^2\} + \frac{1-\hirami}{r^2}f(r)\grad_{\UL}\bigg{\{}|r\grad\Phi|^2\bigg{\}} +  V(r)f(r)\grad_{\UL}\{|\Phi|^2\}&  \\ 
		=\int_{\mathbb{S}^3} 2f(r)[(\grad_{\UL}\Phi,\grad_{L}\grad_{\UL}\Phi) - (1-\hirami)(\grad_{\UL}\Phi,\slashed{\Delta}\Phi) + V(r)(\grad_{L}\Phi,\Phi)&  \\ 
		= \int_{\mathbb{S}^3} 2f(r)(\grad_{\UL}\Phi\,,\	\{\grad_{\underline{L}}\grad_L - (1-\hirami)\slashed{\Delta} + V\}\Phi)& = 0.
	\end{align*}

	\subsection{Proof of Lemma \ref{le:trapping}}

	We compute
	\begin{align*}
		f'=4 \mu (1-\hirami)\frac{1}{r^3}&,\\
		f''=-4\mu (1-\hirami)\frac{3-5\hirami}{r^4}&,\\
		f'''=16 \mu (1-\hirami)\frac{3-12\hirami+10\hirami^2}{r^3}&\\
		-4f(\frac{1-\hirami}{r^2})' = 8\frac{(1-2\hirami)^2}{r^3}&,
	\end{align*}
	which immediately imply the inequalities \eqref{eq:f1}--\eqref{eq:f3}. To prove inequality \eqref{eq:f4}, we use the explicit expressions $V=(1-\hirami)V_{\rho},\,(1-\hirami)V_{\Sigma}$ and compute
	\begin{align*}
		\mathbf{V_{\rho} \bigg{)}}\quad \frac{-2f\bigg{(}\frac{1-\hirami}{r^2} + V\bigg{)}' - f'''}{1-\hirami} &= (1-\hirami)\frac{15 - 91\hirami + 154\hirami^2}{r^3},\\
		\mathbf{V}_{\Sigma}\mathbf{\bigg{)}}\quad \frac{-2f\bigg{(}\frac{1-\hirami}{r^2} + V\bigg{)}' - f'''}{1-\hirami} &= (1-\hirami)\frac{11 - 71\hirami + 130\hirami^2}{r^3},
	\end{align*}
	from which inequality \eqref{eq:f4} becomes manifest.

	\bibliographystyle{alpha} 
	\bibliography{bibliography}

\end{document}